\documentclass[9pt,twocolumn]{extarticle}

\usepackage[utf8]{inputenc}
\usepackage[T1]{fontenc}
\usepackage{amsmath,amssymb}
\usepackage[tt=false,type1=true]{libertine}
\usepackage[varqu,scaled=0.98]{zi4}
\usepackage[libertine]{newtxmath}
\usepackage{microtype}
\usepackage[letterpaper,margin=0.72in,columnsep=0.26in]{geometry}
\usepackage{titlesec}
\usepackage{booktabs}
\usepackage{array}
\usepackage{multirow}
\usepackage{graphicx}
\usepackage{tikz}
\usetikzlibrary{positioning,arrows.meta,fit,backgrounds,calc,shapes.geometric,decorations.pathreplacing}
\usepackage{placeins}
\usepackage{xcolor}
\usepackage{listings}
\usepackage{enumitem}
\usepackage{caption}
\usepackage[hidelinks]{hyperref}
\hypersetup{
  pdftitle={Fast Kernels Are Not Fast Pipelines: The Kernel Adoption Problem in
            Small-Batch Inference, and a Verified Structural Composition Layer for
            On-Device and Physical AI},
  pdfauthor={Liang Su},
  pdfsubject={Machine learning systems; inference optimization; kernel adoption},
  pdfkeywords={kernel adoption, structural composition, small-batch inference,
               on-device inference, physical AI, vision-language-action policies,
               quantization, CUDA graphs, PyTorch, Hugging Face Kernels},
  pdfcreator={},
  pdfproducer={}
}

\definecolor{kw}{rgb}{0.10,0.25,0.55}
\definecolor{cm}{rgb}{0.30,0.45,0.30}
\newcolumntype{L}[1]{>{\raggedright\arraybackslash}p{#1}}
\newcommand{\code}[1]{\texttt{#1}}
\titlespacing*{\section}{0pt}{1.5ex plus .3ex minus .2ex}{0.7ex plus .1ex}
\titlespacing*{\subsection}{0pt}{1.2ex plus .3ex minus .2ex}{0.5ex plus .1ex}
\titlespacing*{\paragraph}{0pt}{0.9ex plus .2ex}{0.8em}
\title{\textbf{Fast Kernels Are Not Fast Pipelines}\\[3pt]
\large The Kernel Adoption Problem in Small-Batch Inference,\\[1pt]
\large and a Verified Structural Composition Layer for On-Device and Physical AI}

\author{Liang Su\\
\small \texttt{7thuniversels@gmail.com}\\[2pt]
\small\url{https://github.com/flashrt-project/FlashRT}}

\date{}

\begin{document}
\maketitle

\begin{abstract}
Hugging Face Kernels has made optimized kernels substantially easier to package,
version, distribute, and load across hardware-specific
implementations~\cite{hfkernels}. This work builds directly on that distribution
substrate. FlashRT contributes a growing family of high-performance kernels across
precisions and hardware targets, many of which realize the same higher-level model
structures. Yet making an individual kernel available does not determine where it
should be placed in an existing model, how it should compose with adjacent kernels
and persistent state, or whether its local speedup survives at the pipeline level.
Our domain is inference that is not throughput-bound --- robot control loops,
on-device and embodied pipelines, batch sizes fixed by the application rather
than by a scheduler --- where per-step fixed costs are a first-order term. In
this regime kernels matter a great deal, and yet which kernel wins differs by
architecture, by the precision and calibration strategy that architecture makes
affordable, and by its bandwidth-to-compute ratio; extracting peak performance
for one model on one device has therefore tended to mean a hand-built pipeline,
and hand-built pipelines are expensive to maintain and do not migrate. Hugging
Face Kernels made those variants packageable and resolvable per hardware. This
paper is a first attempt at the other half: deciding, per device and per host
and with verification, which variant to activate, where its boundary lies, and
whether it survives end to end.

We measure that gap directly: with the \emph{same} kernels, weights and
calibration, per-operator substitution of an FP8 feed-forward kernel is net
negative against the unmodified host at every measured row count, while composing
those kernels into one structural region is $1.65$--$2.07\times$ faster than the
per-operator form and $1.10$--$1.37\times$ faster than \code{torch.compile}; and on
a hybrid 27B host, adding a strictly faster per-projection FP4 kernel to a
$48.0$~tok/s pipeline produced $25.4$~tok/s --- \emph{slower}, with bit-identical
output tokens. We give a taxonomy of the ways this happens, each with a measured
instance: boundary conversion, launch amplification, graph breakage, recompile
storms, Amdahl share, microbenchmarks run in a condition the deployment never
sees, and bindings that need capacity rather than speed.

We identify this gap as the \emph{kernel-adoption problem} and introduce
\textbf{FlashRT Structures}, a verified structural composition layer for
heterogeneous PyTorch model hosts. A structure describes a semantic computation
region or execution schedule independently of its host binding and its kernel
provider. Structures are discovered automatically in unmodified hosts or bound
explicitly, and are activated only after conformance, fidelity, and end-to-end
profitability checks. Attachment is transactional and reversible, and runtime
guards with fallback records preserve accountability after deployment --- which
matters because falling back to the host is numerically exact and therefore
invisible to any parity check.

We evaluate across eleven checkpoints and seven independently developed host
ecosystems --- \code{transformers}, \code{diffusers}, \code{lerobot},
\code{openpi}, NVIDIA's Isaac-GR00T, and the vLLM and SGLang serving engines --- covering language,
vision--language, vision--language--action, video-diffusion and world-model
pipelines, on two GPU architectures. Structural composition retains substantially
more of the underlying kernel gains than isolated operator replacement, delivering
$1.5\times$ to $3.6\times$ end to end over the strongest baseline we can reproduce
for each model library. Attached \emph{inside} a serving engine's own compiled and
graph-captured decode path it gives a further $1.2\times$--$2.1\times$ at single
stream, including $2.10\times$ on a Jetson-class SM110a device, and it makes three
checkpoint/host pairs executable that their own stack cannot run on the target
device. The same structural implementations are reused across hosts that share no
integration route, and one host family absorbed an entire recipe with zero
adaptation. These results suggest that kernel distribution and kernel adoption
are distinct systems problems: distribution determines what a host can load, while
structural composition determines what it should activate, compose, and trust.
\end{abstract}

\section{Introduction}
\label{sec:intro}

This project began with a simple engineering question. Hugging Face Kernels had
made optimized kernels individually publishable and loadable through a systematic
distribution mechanism~\cite{hfkernels}. FlashRT, meanwhile, had accumulated many
high-performance kernels spanning precisions and hardware targets, and several of
them implemented the same higher-level model structure despite differing
substantially in their low-level implementation. What would it take for an
arbitrary model host to consume them correctly --- and to retain their local
speedups end to end?

The first answer was disappointing: loading a kernel was easy; placing it
profitably was not.

A concrete instance, which is also our running example. A Blackwell-class NVFP4
GEMV kernel is measurably faster than the BF16 projection it would replace:
$1.36$--$2.07\times$ in isolation, against a fixed-order reference. It is
packaged, versioned, and one call away. We bound it into the projections of a
hybrid 27B language host running at $48.0$~tok/s. The output tokens did not change
--- same-token agreement $1.0$ against the untreated arm. The pipeline ran at
$25.4$~tok/s. Nothing was broken: the host was launch-bound, each quantized
projection added one launch per call, and the bandwidth saved by the faster kernel
was paid back twice over in dispatch. The kernel was fast. The pipeline was not.

This gap is widest exactly where inference is not throughput-bound: robot control
loops, local and on-device assistants, embodied and world-model pipelines, and
consumer or Jetson-class silicon at batch sizes fixed by the application rather
than by a scheduler. In that regime a step is a short sequence of small
operations, so per-operator fixed costs --- launches, boundary conversions,
intermediates landing in HBM --- are a large fraction of the step, and a kernel's
local win survives or dies on how it is composed. It is also the regime with the
least vendor tuning behind it (\S\ref{sec:limitations}). Those workloads are where
this paper's measurements live.

It is also the regime in which the winning kernel is least portable. Which
implementation is fastest depends on the architecture, on the precision and
calibration strategy that architecture makes affordable, and on its
bandwidth-to-compute ratio --- so a pipeline tuned for one model on one device
tends to be hand-built, and hand-built pipelines are costly to keep alive and do
not migrate. \S\ref{sec:eval-vla} measures this on two robot policies: one
explicit recipe, unchanged, resolves to FP4 chains on an SM110a module and to
FP8 regions on SM120, because the gates that admit a variant are measurements
taken on the device in front of them. The variant is a property of the hardware
more than of the model. We do not claim to have removed the cost of that axis;
what we report is an attempt to let one description absorb it, and an account of
how far that got.

\begin{figure*}[!t]
\centering
\begin{tikzpicture}[x=1cm,y=1cm,font=\footnotesize]
\def\sc{0.62}   
\def\bw{1.15}
\foreach \g in {1,2,3,4,5,6}{
  \draw[gray!25] (-0.15,\g*\sc) -- (11.6,\g*\sc);
  \node[gray!60,font=\scriptsize,anchor=east] at (-0.20,\g*\sc) {$\g\times$};
}
\draw[gray!80,dashed,thick] (-0.15,1*\sc) -- (11.6,1*\sc);
\node[gray!75,font=\scriptsize,anchor=west] at (11.65,1*\sc) {no change};
\draw[gray!70] (-0.15,0) -- (11.6,0);
\fill[gray!45]  (1.20-\bw/2,0) rectangle (1.20+\bw/2,1.36*\sc);
\fill[gray!28]  (1.20-\bw/2,1.36*\sc) rectangle (1.20+\bw/2,2.07*\sc);
\node[font=\scriptsize,anchor=south] at (1.20,2.07*\sc+0.05) {$1.36$--$2.07\times$};
\fill[red!55]   (4.00-\bw/2,0) rectangle (4.00+\bw/2,0.53*\sc);
\node[font=\scriptsize,anchor=south] at (4.00,0.53*\sc+0.05) {$0.53\times$};
\fill[blue!55]  (6.80-\bw/2,0) rectangle (6.80+\bw/2,1.96*\sc);
\node[font=\scriptsize,anchor=south] at (6.80,1.96*\sc+0.05) {$1.96\times$};
\fill[blue!72]  (9.60-\bw/2,0) rectangle (9.60+\bw/2,2.93*\sc);
\fill[blue!28]  (9.60-\bw/2,2.93*\sc) rectangle (9.60+\bw/2,6.15*\sc);
\node[font=\scriptsize,anchor=south] at (9.60,6.15*\sc+0.05) {$6.15\times$};
\node[font=\scriptsize,anchor=west] at (9.60+\bw/2+0.06,2.93*\sc) {$2.93\times$};
\node[align=center,font=\scriptsize,anchor=north,text width=2.7cm] at (1.20,-0.10)
  {\textbf{the kernel alone}\\ NVFP4 GEMV against the BF16 projection it replaces};
\node[align=center,font=\scriptsize,anchor=north,text width=2.7cm] at (4.00,-0.10)
  {\textbf{installed per operator}\\ same kernel, dropped in at each projection};
\node[align=center,font=\scriptsize,anchor=north,text width=2.7cm] at (6.80,-0.10)
  {\textbf{installed as a structure}\\ the recurrent block named and bound as one region};
\node[align=center,font=\scriptsize,anchor=north,text width=2.9cm] at (9.60,-0.10)
  {\textbf{whole model}\\ every structure $+$ the decode schedule\\ (pale: $+$ speculative)};
\foreach \a/\b in {1.20/4.00, 4.00/6.80, 6.80/9.60}{
  \draw[-{Latex[length=2mm]},black!45,thick] (\a+\bw/2+0.12,4.45) -- (\b-\bw/2-0.12,4.45);}
\node[font=\scriptsize,black!55,anchor=south] at (2.60,4.53) {put it in a pipeline};
\node[font=\scriptsize,black!55,anchor=south] at (5.40,4.53) {redraw the boundary};
\node[font=\scriptsize,black!55,anchor=south] at (8.20,4.53) {compose the rest};
\end{tikzpicture}
\caption{\textbf{Distribution is not adoption.} One kernel, one host
(Qwen3.6-27B on an RTX~5090), four ways of installing it. Measured on its own the
NVFP4 GEMV is $1.36$--$2.07\times$ the BF16 projection it replaces. Dropped into
the host projection by projection it produces $0.53\times$ end-to-end throughput
with bit-identical output tokens --- the host is launch-bound, and each quantized
projection adds a launch. Bound instead as one structure --- the recurrent block
with its convolution, gating and normalization inside a single region --- the same
arithmetic gives $1.96\times$. Composing every structure with the decode schedule
gives $2.93\times$, and $6.15\times$ with the checkpoint's speculative head. The
kernel never changed; only where its boundary was drawn.}
\label{fig:cascade}
\end{figure*}
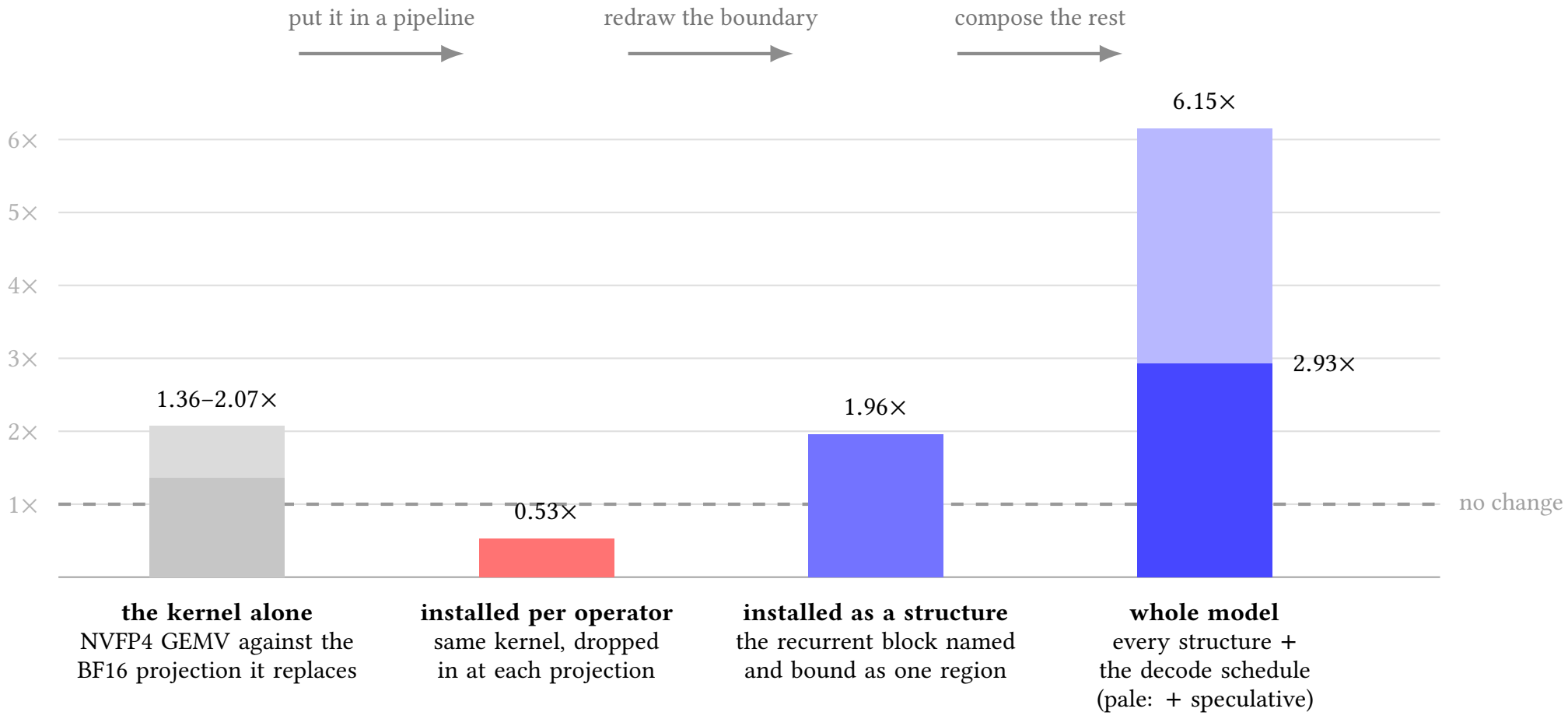

\paragraph{The adoption gap.} Existing hosts rarely expose exactly the boundary
expected by an optimized implementation. A profitable replacement may span several
operators, persistent state, calibration, control flow, or multiple decoding steps.
Even when each constituent kernel is faster in isolation, additional conversions,
synchronization, dispatch, or incompatible scheduling can erase the gain at the
pipeline level. This is the systems-level instance of a familiar problem: cost
indicators do not track one another, and reporting the one that is easiest to
measure is how efficiency claims go wrong~\cite{efficiencymisnomer}. ``Kernel time
in isolation'' is exactly such an indicator, and \S\ref{sec:study-taxonomy}
catalogues the ways it decouples from end-to-end latency. The gap is not a
rounding error: in one shipped host we measure $62\%$ of the step lying
\emph{between} the kernels, which puts a hard ceiling on any kernel's net gain
however fast that kernel is (\S\ref{sec:study-taxonomy}). The bottleneck is
shifting: producing and distributing a kernel no
longer guarantees that existing model hosts can consume it profitably.

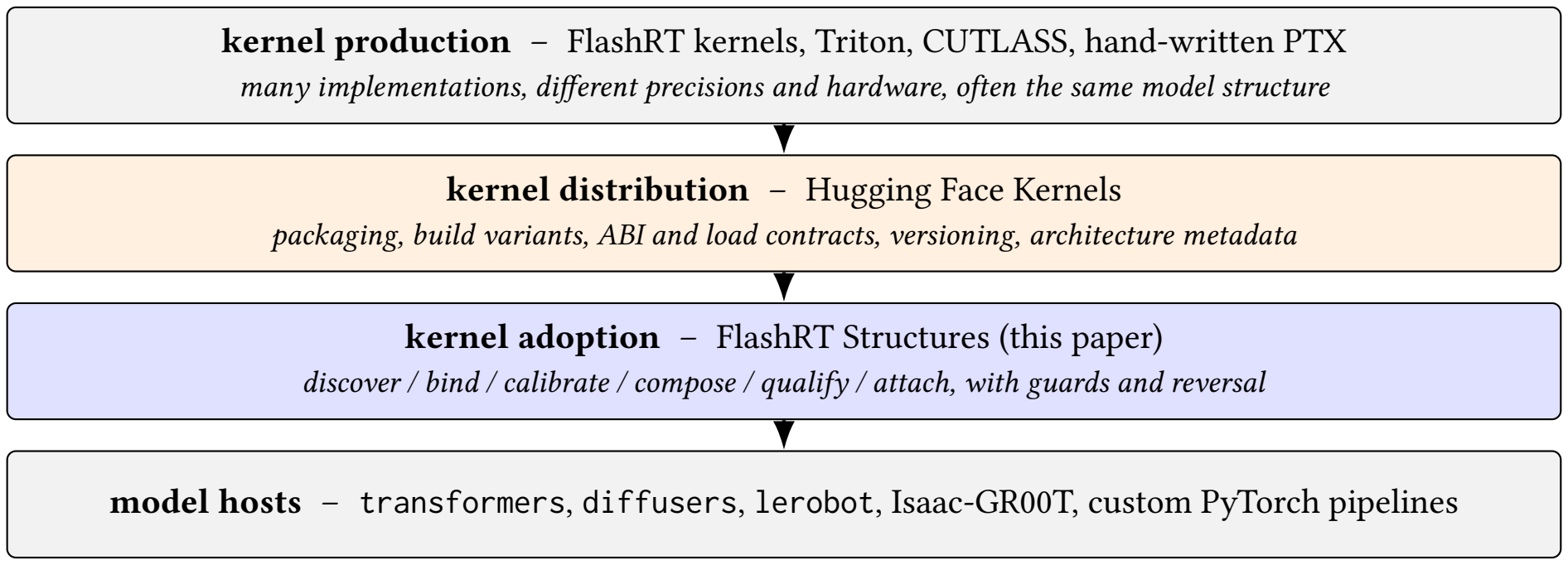
\begin{figure*}[t]
\centering
\begin{tikzpicture}[font=\small,node distance=2.4mm]
\tikzstyle{box}=[draw,rounded corners=2pt,align=center,inner sep=4.5pt,minimum height=8.5mm,minimum width=12.4cm]
\node[box,fill=gray!10] (prod) {\textbf{kernel production} \;--\; FlashRT kernels, Triton, CUTLASS, hand-written PTX\\[1pt]
\footnotesize \emph{many implementations, different precisions and hardware, often the same model structure}};
\node[box,fill=orange!12,below=of prod] (dist) {\textbf{kernel distribution} \;--\; Hugging Face Kernels\\[1pt]
\footnotesize \emph{packaging, build variants, ABI and load contracts, versioning, architecture metadata}};
\node[box,fill=blue!12,below=of dist] (adopt) {\textbf{kernel adoption} \;--\; FlashRT Structures (this paper)\\[1pt]
\footnotesize \emph{discover / bind / calibrate / compose / qualify / attach, with guards and reversal}};
\node[box,fill=gray!10,below=of adopt] (host) {\textbf{model hosts} \;--\; \code{transformers}, \code{diffusers}, \code{lerobot}, Isaac-GR00T, custom PyTorch pipelines};
\draw[-{Latex},thick] (prod) -- (dist);
\draw[-{Latex},thick] (dist) -- (adopt);
\draw[-{Latex},thick] (adopt) -- (host);
\node[right=1mm of prod.south east,font=\scriptsize,anchor=west] {};
\end{tikzpicture}
\caption{Production, distribution and adoption are distinct problems with distinct
owners. Hugging Face Kernels standardizes the \emph{delivery} unit; FlashRT
Structures standardizes the \emph{adoption} unit.}
\label{fig:stack}
\end{figure*}

\paragraph{Three layers, three problems.} We find it useful to separate the stack
explicitly (Figure~\ref{fig:stack}). \emph{Kernel production} asks how to implement
a fast operator; \emph{kernel distribution} asks how to package, version, describe
hardware constraints for, and deliver it; \emph{kernel adoption} asks where in an
existing host it belongs, how it composes with neighbours and with persistent
state, and whether the result is profitable end to end. The three are complementary
rather than competing. Without kernel producers, a distribution substrate has
little high-value content to carry. Without a distribution substrate, managing
build, version and hardware variants for one kernel family is expensive. Without an
adoption layer, a distributed kernel is merely \emph{callable}, which is not the
same as being correctly, stably and profitably used.

The observation that motivates the abstraction is this: \textbf{the optimal
adoption unit is often larger than an operator but smaller than an entire model.}
It is a gated feed-forward block with its norm; a set of sibling projections that
share one input; a conditional-modulation chain feeding attention; a recurrent
state update with its convolution and gating; a whole decode step. Operator-level
substitution is too small to pay for a representation change, and whole-model
replacement asks the user to give up their host.

\paragraph{What makes this portable across hosts.} The mechanism is narrow and
worth stating up front: \textbf{judging a region requires only boundary access, and
every host we have bound exposes it} --- tensors in a torch module tree, buffer pointers
in a native pipeline, ports in a serving contract. Conformance can therefore be
certified across hosts \emph{without a shared executable representation}.
Structures are closer to a conformance specification than to a shared executable
graph~\cite{onnx}; with independent consumers and providers the abstraction could
evolve toward a POSIX-like contract~\cite{posix} for optimized AI pipeline
structures, but this paper evaluates PyTorch hosts only and makes no such claim
yet.

\paragraph{What adoption has to decide.} Stated once, so the rest of the paper
can refer back to it: given an unmodified host, a semantic region of its dataflow,
and a set of hardware-specific providers for that region, adoption must bind a
provider only when three separate questions are answered. \textbf{Conformance}:
does the provider fit the region's contract --- shapes, dtypes, layout, and the
state the region owns --- exactly? \textbf{Fidelity}: does its output stay inside a
declared band against the host's own numerics, on data from the workload?
\textbf{Profitability}: is the assembled model faster in the execution form it will
actually be deployed in? The three are independent, they fail for different
reasons, and a layer that checks fewer than three is the reason a fast kernel
becomes a slow pipeline. \S\ref{sec:design-gate} gives them their operational
definitions.

\paragraph{Contributions.}
\begin{enumerate}[leftmargin=1.4em,itemsep=3pt]
\item \textbf{We formulate kernel adoption as a systems problem} distinct from
kernel implementation and distribution, and show why operator-local acceleration
often fails to translate into end-to-end pipeline gains (\S\ref{sec:study}).

\item \textbf{We introduce structures} as semantic computation regions or execution
schedules, separating host-independent specifications, host-specific bindings, and
hardware-specific kernel providers (\S\ref{sec:design}).

\item \textbf{We design an adoption protocol} comprising discovery or explicit
binding, compatibility checks, calibration, conformance and fidelity qualification,
end-to-end profitability measurement, transactional attachment, runtime guards, and
reversible fallback (\S\ref{sec:design-gate}--\S\ref{sec:design-ledger},
Figure~\ref{fig:lifecycle}).

\item \textbf{We demonstrate structural reuse across independently developed
PyTorch hosts} --- \code{transformers}, \code{diffusers}, \code{lerobot} and
Isaac-GR00T pipelines --- and quantify both performance gains and adoption
overheads (\S\ref{sec:eval}).
\end{enumerate}

Our implementation builds on Hugging Face Kernels as its distribution substrate,
which allows independently packaged FlashRT providers to participate in the same
structural adoption protocol without the adoption layer maintaining its own build
or capability database.

\paragraph{What we do not claim.} We do not claim to replace serving engines such
as vLLM~\cite{paged2023} or SGLang~\cite{sglang2024}, and we make no claim in their
own regime of continuous batching at high concurrency. What
\S\ref{sec:eval-serving} shows is different and narrower: the layer attaches
\emph{inside} those engines, keeps their scheduler, memory planner and graph
capture, and improves their decode form at small batch. Our domain is single
stream to single-digit concurrency; \S\ref{sec:limitations} reports the measured
curve across batches 1, 4, 8 and 16, where batch 16 is included to locate the
crossover rather than because it is a deployment target.

On hardware, the claim has two halves and they should not be conflated. What the
\emph{mechanism} reaches is what the kernel packages reach: Hugging Face Kernels
already carries per-architecture build variants behind one package name, and a
structure that names such a package inherits that reach without knowing which
architecture it will land on. What \emph{this paper reports} is narrower: the
qualified cells where we hold complete receipts, which at this version are
RTX~5090 (SM120) and Jetson AGX~Thor (SM110a). The two architectures do not cover
the same host matrix, and any cell without a receipt is reported as \code{unknown}
rather than as supported (\S\ref{sec:eval-hw}). Training, multi-GPU sharding and
continuous batching are out of scope (\S\ref{sec:limitations}).

\section{The Adoption Gap: A Measurement Study}
\label{sec:study}

This section is a measurement study with one controlled variable: \emph{how the
same kernels are composed}. Weights, calibration data, scales, GPU and software
stack are held fixed throughout. All measurements are on one RTX~5090 (SM120),
\code{torch~2.11.0+cu128}; receipts are named in each caption.

\subsection{Per-operator substitution is net negative}
\label{sec:study-perop}

Table~\ref{tab:perop} is the core experiment. The region is one decoder
feed-forward block of a $\pi_{0.5}$ VLA policy~\cite{pi0_2024} (RMSNorm, gate/up
projections, gated activation, down projection); the kernel is one published FP8
SwiGLU package; the calibration is a static per-tensor fit from real LIBERO
activations. Four arms: the host in eager mode, the host under
\code{torch.compile}, the \emph{same} FP8 kernels applied per operator with
quantize/dequantize at each operator boundary, and the same kernels composed as one
structural region with the boundary conversions internalized.

\begin{table*}[!t]
\centering
\caption{Same kernels, same scales, only the composition varies. One decoder FFN
(layer 8, $D{=}1024$, $F{=}4096$), real activations, RTX~5090. Time in
microseconds; cosine against the BF16 host. Per-operator substitution loses to the
unmodified eager host at every row count; the composed region beats
\code{torch.compile} at every row count. }
\label{tab:perop}
\small
\begin{tabular}{@{}rrrrrrr@{}}
\toprule
& \multicolumn{2}{c}{host} & \multicolumn{2}{c}{FP8 per-op} &
\multicolumn{2}{c}{FP8 region} \\
\cmidrule(lr){2-3}\cmidrule(lr){4-5}\cmidrule(lr){6-7}
$M$ & eager ($\mu$s) & compiled ($\mu$s) & $\mu$s & cos & $\mu$s & cos \\
\midrule
10  & 27.88 & 40.52 & 74.97 & 0.99962 & 36.83 & 0.99960 \\
50  & 30.91 & 41.98 & 71.50 & 0.99959 & 34.48 & 0.99957 \\
512 & 88.13 & 84.13 & 101.58 & 0.99956 & 61.57 & 0.99954 \\
\midrule
\multicolumn{7}{@{}l@{}}{\emph{derived}: region vs.\ per-op $=2.04\times$,
$2.07\times$, $1.65\times$; region vs.\ compiled $=1.10\times$, $1.22\times$,
$1.37\times$} \\
\bottomrule
\end{tabular}
\end{table*}

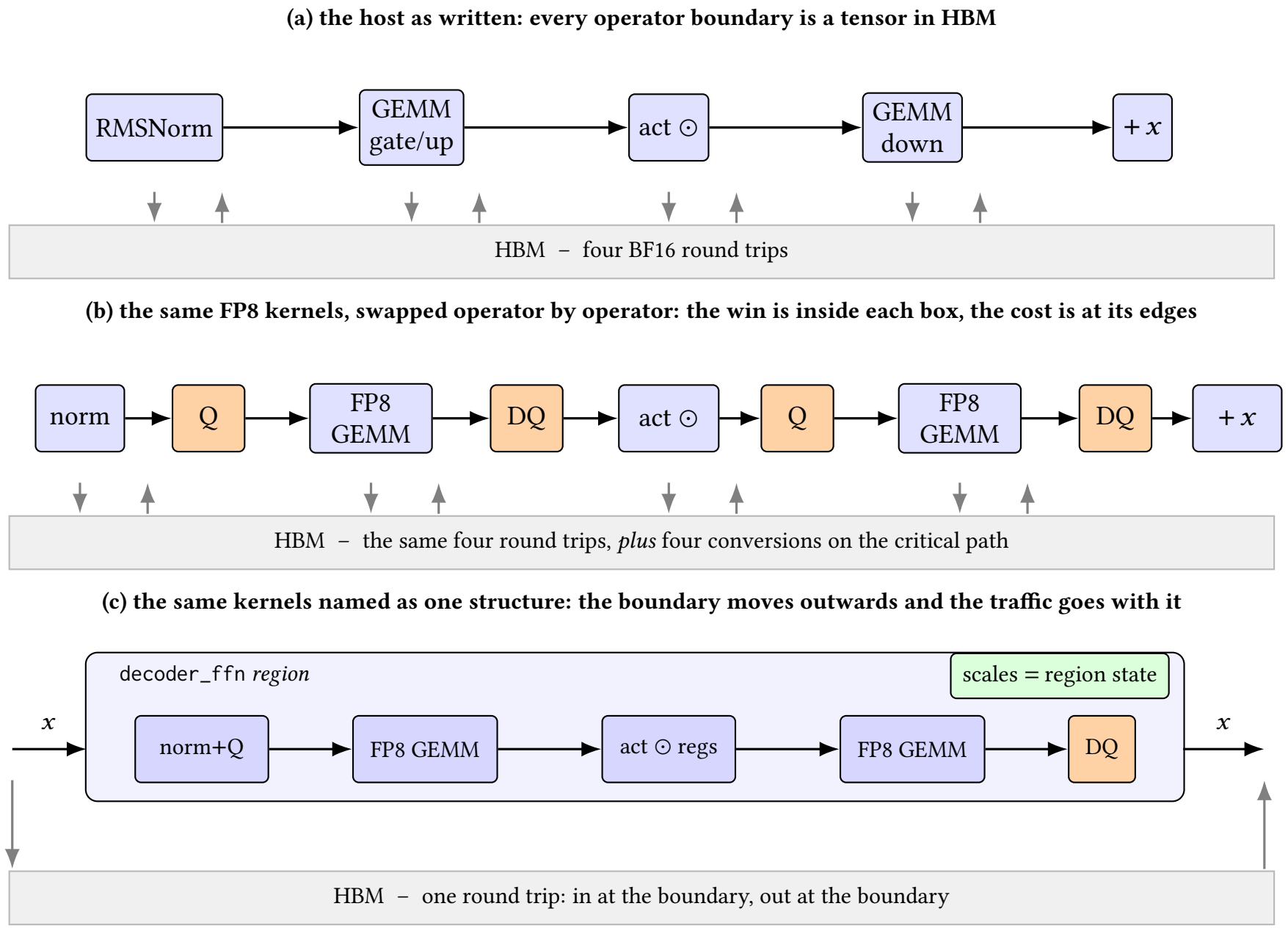
\begin{figure*}[!t]
\centering
\begin{tikzpicture}[x=1.22cm,y=1cm,font=\footnotesize,
  op/.style={draw,rounded corners=1.5pt,fill=blue!12,minimum height=6mm,inner sep=2.5pt,align=center},
  cv/.style={draw,rounded corners=1.5pt,fill=orange!35,minimum height=6mm,minimum width=6.5mm,inner sep=1.5pt,align=center},
  hbm/.style={draw=gray!55,fill=gray!12,minimum height=4.8mm,inner sep=2pt},
  tr/.style={-{Latex[length=1.8mm]},black!50,semithick},
  fl/.style={-{Latex[length=1.8mm]},semithick}]

\node[font=\scriptsize\bfseries,anchor=south] at (4.75,6.78) {(a) the host as written: every operator boundary is a tensor in HBM};
\node[op] (a1) at (1.15,6.02) {RMSNorm};
\node[op] (a2) at (3.05,6.02) {GEMM\\gate/up};
\node[op] (a3) at (4.95,6.02) {act $\odot$};
\node[op] (a4) at (6.75,6.02) {GEMM\\down};
\node[op] (a5) at (8.45,6.02) {$+\,x$};
\foreach \i/\j in {a1/a2,a2/a3,a3/a4,a4/a5}{\draw[fl] (\i) -- (\j);}
\node[hbm,minimum width=11.4cm] at (4.75,4.90) {\scriptsize HBM \;--\; four BF16 round trips};
\foreach \x in {1.15,3.05,4.95,6.75}{
  \draw[tr] (\x,5.44) -- (\x,5.16); \draw[tr] (\x+0.5,5.16) -- (\x+0.5,5.44);}

\node[font=\scriptsize\bfseries,anchor=south] at (4.75,4.14) {(b) the same FP8 kernels, swapped operator by operator: the win is inside each box, the cost is at its edges};
\node[op,minimum width=8mm] (b1) at (0.60,3.40) {norm};
\node[cv] (bq1) at (1.55,3.40) {Q};
\node[op,minimum width=11mm] (b2) at (2.75,3.40) {FP8\\GEMM};
\node[cv] (bd1) at (3.90,3.40) {DQ};
\node[op,minimum width=9mm] (b3) at (4.95,3.40) {act $\odot$};
\node[cv] (bq2) at (5.90,3.40) {Q};
\node[op,minimum width=11mm] (b4) at (7.10,3.40) {FP8\\GEMM};
\node[cv] (bd2) at (8.25,3.40) {DQ};
\node[op,minimum width=8mm] (b5) at (9.15,3.40) {$+\,x$};
\foreach \i/\j in {b1/bq1,bq1/b2,b2/bd1,bd1/b3,b3/bq2,bq2/b4,b4/bd2,bd2/b5}{\draw[fl] (\i) -- (\j);}
\node[hbm,minimum width=11.4cm] at (4.75,2.28) {\scriptsize HBM \;--\; the same four round trips, \emph{plus} four conversions on the critical path};
\foreach \x in {0.60,2.75,4.95,7.10}{
  \draw[tr] (\x,2.82) -- (\x,2.54); \draw[tr] (\x+0.5,2.54) -- (\x+0.5,2.82);}

\node[font=\scriptsize\bfseries,anchor=south] at (4.75,1.52) {(c) the same kernels named as one structure: the boundary moves outwards and the traffic goes with it};
\node[draw,rounded corners=3pt,fill=blue!5,minimum width=9.9cm,minimum height=1.34cm] (reg) at (4.70,0.62) {};
\node[font=\scriptsize\itshape,anchor=west] at (0.80,1.08) {\code{decoder\_ffn} region};
\node[draw,rounded corners=1.5pt,fill=green!14,font=\scriptsize,anchor=east] at (8.65,1.08) {scales $=$ region state};
\node[op,font=\scriptsize,minimum width=12mm,fill=blue!16] (c1) at (1.50,0.42) {norm$+$Q};
\node[op,font=\scriptsize,minimum width=13mm,fill=blue!16] (c2) at (3.15,0.42) {FP8 GEMM};
\node[op,font=\scriptsize,minimum width=12mm,fill=blue!16] (c3) at (4.95,0.42) {act $\odot$ regs};
\node[op,font=\scriptsize,minimum width=13mm,fill=blue!16] (c4) at (6.75,0.42) {FP8 GEMM};
\node[cv,font=\scriptsize,minimum width=6mm] (c5) at (8.15,0.42) {DQ};
\foreach \i/\j in {c1/c2,c2/c3,c3/c4,c4/c5}{\draw[fl] (\i) -- (\j);}
\draw[fl] (0.10,0.42) -- (0.65,0.42);
\node[font=\scriptsize,anchor=south] at (0.37,0.49) {$x$};
\draw[fl] (8.75,0.42) -- (9.35,0.42);
\node[font=\scriptsize,anchor=south] at (9.05,0.49) {$x$};
\node[hbm,minimum width=11.4cm] at (4.75,-0.92) {\scriptsize HBM \;--\; one round trip: in at the boundary, out at the boundary};
\draw[tr] (0.10,0.14) -- (0.10,-0.66); \draw[tr] (9.35,-0.66) -- (9.35,0.14);
\end{tikzpicture}
\caption{\textbf{Why a faster kernel does not make a faster pipeline.} All three
rows compute the same decoder feed-forward block with the same weights, and rows
(b) and (c) call the \emph{same} FP8 kernels. (a) The host writes every operator's
result to HBM because that is what an operator boundary is. (b) Swapping the
kernels operator by operator keeps all of that traffic and adds a quantize before
and a dequantize after each GEMM: the kernel is faster inside its box, and the box
now has two more edges. (c) Naming the whole block as a structure moves the
boundary outwards --- the conversions collapse to one at the entry and one at the
exit, the intermediates stay in registers and shared memory, and the calibration
state belongs to the region rather than to any one operator. Table~\ref{tab:perop}
is this figure measured. At $M{=}512$, (b) runs at $0.87\times$ the eager host and
$0.83\times$ the compiled host, while (c) runs at $1.43\times$ eager and
$1.37\times$ compiled. At $M{=}10$ the boundary term dominates completely: (b)
collapses to $0.37\times$ eager, and (c) --- the same kernels, one boundary ---
recovers to $1.10\times$ the compiled host.}
\label{fig:boundary}
\end{figure*}

Three readings, in order of importance.

\emph{Per-operator adoption of this kernel is not slightly worse, it is
substantially worse}: $2.7\times$ \emph{slower} than doing nothing at $M{=}10$. The kernel
is not at fault --- the same kernel in the composed region is the fastest arm at
$M{=}512$ and beats the compiler everywhere. What per-operator substitution pays
for is the boundary: a quantize before each GEMM and a dequantize after it, with
the intermediate landing in HBM in between.

\emph{The crossover is real, and it is on the wrong side of every generative
workload.} The per-operator penalty shrinks as $M$ grows (from $2.7\times$ to
$1.15\times$ between $M{=}10$ and $M{=}512$) because the GEMM's own time grows
linearly while the boundary cost per row stays roughly constant. Extrapolating,
per-operator substitution turns profitable somewhere above the largest row count
here. But the row counts that matter for the hosts in this paper are on the other
side: LLM decode is $M{=}1$, a VLA action chunk is $M{=}10$--$17$, a denoise step
batches one latent. \emph{Small-$M$ is not a corner case of generative inference;
it is the case.}

\emph{The compiler is the floor, and it must be measured rather than assumed.}
\code{torch.compile}'s max-autotune~\cite{pytorch2} is free and it is the right
baseline to compare against --- note that it is \emph{slower} than eager at
$M{=}10$ and $M{=}50$ here. The composed region wins over it by
$1.10$--$1.37\times$, and that margin is what a representation change buys after
the compiler has taken every fusion it can prove.

\subsection{When existing integration mechanisms suffice, and when they do not}
\label{sec:study-when}

PyTorch hosts already offer several integration points: module-level kernel
substitution (\code{kernelize}), model-level quantization configuration
(\code{quantization\_config}, TorchAO~\cite{torchao},
bitsandbytes~\cite{bitsandbytes}, PT2E~\cite{pt2equant}), attention implementation
selection, diffusion attention processors, and pipeline-level quantization
configuration~\cite{diffusersquant,sdnq}. These work well, and where they suffice
we use them rather than adding a layer.

The distinction is not whether an optimization has state --- quantization flows
plainly carry weight transforms, scales and calibration. It is \emph{where that
state lives and how far the optimization reaches}:

\begin{quote}
Existing integration mechanisms work well when the replacement can preserve the
host-visible module boundary and keep any additional state locally owned by the
replacement. Structural adoption becomes necessary when optimization state or
execution semantics must be coordinated across multiple adjacent modules, pipeline
stages, or invocation steps.
\end{quote}

Concretely, the cases in this paper that need more than a module-local replacement
are: a producer that must emit under the scale its consumer was bound for (so the
two modules are one adoption unit); a conditional-modulation chain whose output
feeds three sibling projections; a recurrent state boundary whose convolution,
gating and normalization are separate host modules; and a decode step whose gain
comes from making the whole step one captured graph, which is not a module at all.

\subsection{One region is not a pipeline}
\label{sec:study-onefamily}

The same receipt contains the end-to-end consequence, and it is sobering. Applying
this one structure family across the whole policy moves the request from
$74.72$~ms to $73.73$~ms: $1.013\times$. The per-operator arm gives $1.006\times$.
A $1.4\times$ region-level win became $1.3\%$ end to end, because one family of
seams is a small share of the pipeline and everything else --- vision tower, packed
attention, the denoise loop's dispatch --- is untouched.

This is the second half of the paper's title. A structure that wins locally is a
necessary condition, not a sufficient one; the end-to-end win comes from
\emph{assembling} regions with schedule-level structure over them, and it must be
judged in the final execution form (\S\ref{sec:design-gate}).

\subsection{The schedule lever, isolated}
\label{sec:study-schedule}

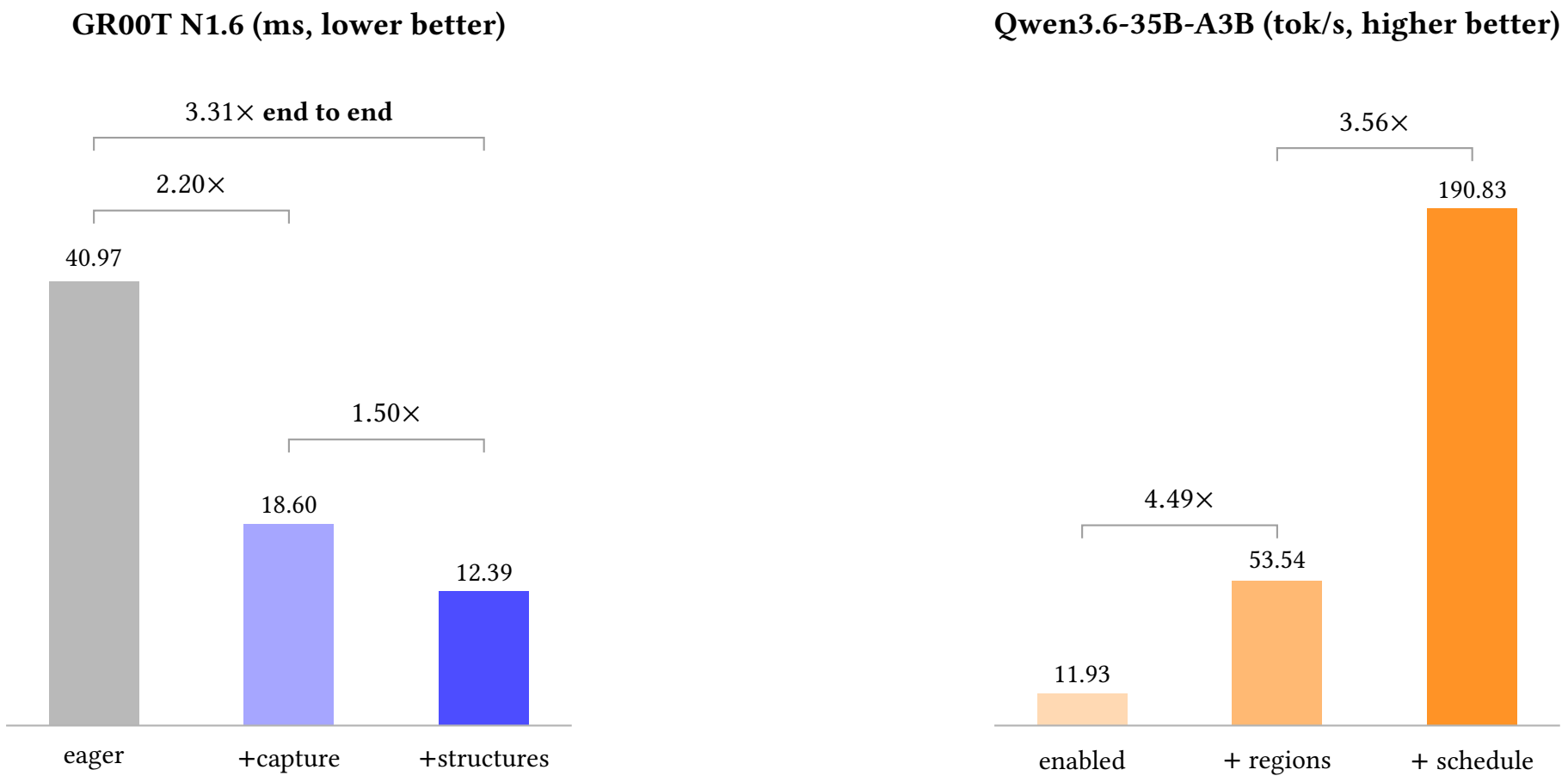
\begin{figure*}[!t]
\centering
\begin{tikzpicture}[x=1.5cm,y=1cm,font=\small]
\def\barw{0.46}
\def\lbrk#1#2#3#4{%
  \draw[gray!75] (#1,#3) -- (#1,#3+0.10) -- (#2,#3+0.10) -- (#2,#3);
  \node[font=\scriptsize\bfseries,anchor=south] at ({(#1+#2)/2},#3+0.12) {#4};}
\foreach \x/\v/\col in {0/40.97/gray!55, 1/18.60/blue!35, 2/12.39/blue!70}{
  \fill[\col] (\x-\barw/2,0) rectangle (\x+\barw/2,\v/12);}
\draw[gray!60] (-0.45,0) -- (2.45,0);
\node[font=\scriptsize] at (0,3.60) {40.97};
\node[font=\scriptsize] at (1,1.70) {18.60};
\node[font=\scriptsize] at (2,1.18) {12.39};
\node[font=\scriptsize,anchor=north] at (0,-0.08) {eager};
\node[font=\scriptsize,anchor=north] at (1,-0.08) {$+$capture};
\node[font=\scriptsize,anchor=north] at (2,-0.08) {$+$structures};
\lbrk{0}{1}{3.86}{$2.20\times$}
\lbrk{1}{2}{2.10}{$1.50\times$}
\lbrk{0}{2}{4.42}{$3.31\times$ end to end}
\node[font=\footnotesize\bfseries,anchor=south] at (1,5.15) {GR00T N1.6 (ms, lower better)};
\begin{scope}[xshift=7.6cm]
\foreach \x/\v/\col in {0/11.93/orange!30, 1/53.54/orange!55, 2/190.83/orange!85}{
  \fill[\col] (\x-\barw/2,0) rectangle (\x+\barw/2,\v/48);}
\draw[gray!60] (-0.45,0) -- (2.45,0);
\node[font=\scriptsize] at (0,0.40) {11.93};
\node[font=\scriptsize] at (1,1.28) {53.54};
\node[font=\scriptsize] at (2,4.12) {190.83};
\node[font=\scriptsize,anchor=north] at (0,-0.08) {enabled};
\node[font=\scriptsize,anchor=north] at (1,-0.08) {$+$ regions};
\node[font=\scriptsize,anchor=north] at (2,-0.08) {$+$ schedule};
\lbrk{0}{1}{1.44}{$4.49\times$}
\lbrk{1}{2}{4.34}{$3.56\times$}
\node[font=\footnotesize\bfseries,anchor=south] at (1,5.15) {Qwen3.6-35B-A3B (tok/s, higher better)};
\end{scope}
\end{tikzpicture}
\caption{The composition ladder on two hosts. Left: GR00T~N1.6 in NVIDIA's own
stack; capture and structures are separable levers that multiply. Right:
Qwen3.6-35B-A3B, whose BF16 weights (67~GB) do not fit the device at all, so its
first rung is enablement rather than a baseline any existing stack provides
(\S\ref{sec:eval-enable}); the last rung takes the \emph{identical} treated model
from the host's own \code{generate} to the schedule structure.}
\label{fig:ladder}
\end{figure*}

Figure~\ref{fig:ladder} decomposes two hosts whose ladders we can measure end to
end. On GR00T~N1.6~\cite{groot}, running in NVIDIA's own Isaac-GR00T stack, the
official eager forward is $40.97$~ms; capturing the stock host as one CUDA
graph~\cite{cudagraphs} gives $18.60$~ms; binding structures inside that captured
form gives $12.39$~ms. Schedule and region are $2.20\times$ and $1.50\times$
respectively, and they multiply.

The cleanest isolation of the schedule lever comes from the mixture-of-experts
hosts, where both arms run the \emph{identical treated model} --- FP4 expert banks,
fused gated-delta layers, all swaps bound --- and differ only in who drives the
decode loop. Under the host's own \code{generate}, Qwen3.6-35B-A3B measures
$53.54$~tok/s; under \code{structures.decode\_loop}, which builds a static hybrid
cache, compiles the step, and captures the whole step as one graph, the same model
measures $190.83$~tok/s: $3.56\times$ from schedule alone, with no kernel changed.

\subsection{A taxonomy of adoption failures}
\label{sec:study-taxonomy}

The per-operator result of \S\ref{sec:study-perop} is one failure mode; it is not
the only one, and quantization is not the only thing that triggers them.
Table~\ref{tab:taxonomy} collects the modes we have measured, each with the
instance that produced it. Two properties are common to all of them. None is a
defect in the kernel --- in every row the kernel is faster at what it does. And
none is visible from the kernel's own benchmark, which is why a distribution
substrate cannot detect them and why the adoption step needs its own measurement.

\begin{table*}[!t]
\centering
\caption{How a faster kernel fails to become a faster pipeline. $\star$ = machine
receipt, $\circ$ = engineering log. Every row was produced by a kernel that was
faster in isolation.}
\label{tab:taxonomy}
\footnotesize
\setlength{\tabcolsep}{4pt}
\begin{tabular}{@{}L{2.55cm}L{4.5cm}L{4.4cm}L{3.5cm}@{}}
\toprule
Mode & How it happens & Measured instance & Result \\
\midrule
\textbf{Boundary conversion} & a quantize/dequantize pair appears at every
operator edge, and the intermediate goes back to HBM &
decoder FFN, the same FP8 kernels applied per operator$^{\star}$ &
$0.37\times$ eager at $M{=}10$, $0.87\times$ at $M{=}512$ \\
\addlinespace[2pt]
\textbf{Launch amplification} & each swapped seat adds a launch, on a host whose
step is already dispatch-bound &
Qwen3.6-27B, FP4 on the gated-delta projections$^{\star}$ &
$48.0 \rightarrow 25.4$ tok/s ($0.53\times$), output tokens identical \\
\addlinespace[2pt]
\textbf{Graph breakage} & a Python branch or counter inside the seam is frozen at
trace time, and the seam quietly runs on the host &
Thor, band dispatch by Python branch inside vLLM~0.26$^{\star}$;
a call counter inside a wrapper$^{\circ}$ &
$53.4$ vs $65.8$ tok/s; and $1.625\times \rightarrow 0.84\times$ until an
\code{is\_compiling()} guard was added \\
\addlinespace[2pt]
\textbf{Recompile storm} & the swap changes shapes or cache structure, so the
compiler re-enters every step &
SGLang \code{enable\_torch\_compile} on SM120$^{\star}$;
whole-model compile of a hybrid host$^{\circ}$ &
$25.5$ vs $66.0$ tok/s; and $36$ s per step, abandoned \\
\addlinespace[2pt]
\textbf{Amdahl share} & the structure is correct and faster, and owns too little
of the step to matter &
one FFN family across a whole policy$^{\star}$; the gated-delta domain on
Thor$^{\star}$ &
$1.013\times$ end to end; $1.7$ ms of a $12.2$ ms step --- the surgery was
cancelled by its own preflight \\
\addlinespace[2pt]
\textbf{Misleading micro\-benchmark} & the standalone sweep runs in a condition the
deployment never sees &
per-shape GEMV sweep with 44.6 MB of weights resident in a 96 MB L2$^{\circ}$ &
an apparent $1.19$ ms saving collapses to $0.15$ ms once replicas are rotated to
force streaming \\
\addlinespace[2pt]
\textbf{Capacity, not speed} & the binding needs more memory than it frees, in the
order it runs &
27B FP8 inside SGLang, relief taken after the whole batch$^{\star}$ &
53 of 224 seats bind; 512 MB rolling groups seat all 224 \\
\bottomrule
\end{tabular}
\end{table*}

\begin{figure*}[!t]
\centering
\begin{tikzpicture}[x=1cm,y=1cm,font=\footnotesize]
\def\sc{2.9}
\def\bh{0.26}
\foreach \g in {0.5,1.0,1.5,2.0}{\draw[gray!18] (\g*\sc,-0.32) -- (\g*\sc,4.86);}
\foreach \g/\lab in {0.5/{$0.5\times$},1.0/{$1.0\times$},1.5/{$1.5\times$},2.0/{$2.0\times$}}{
  \node[gray!55,font=\scriptsize,anchor=south] at (\g*\sc,4.88) {\lab};}
\draw[gray!80,thick,dashed] (1.0*\sc,-0.32) -- (1.0*\sc,4.86);
\node[font=\scriptsize\bfseries,anchor=south] at (1.05*\sc,5.30) {Whole-path speedup after kernel adoption};
\node[gray!70,font=\scriptsize,anchor=north] at (1.0*\sc,-0.36) {$1.0\times$ = unchanged};
\draw[gray!45,dashed] (-5.4,0.72) -- (2.15*\sc,0.72);
\node[gray!70,font=\scriptsize\itshape,anchor=east] at (-0.40,5.04) {integration fails};
\node[gray!70,font=\scriptsize\itshape,anchor=east] at (-0.40,0.50) {nothing fails --- the share is too small};
\foreach \y/\v/\w/\name/\note in {
  4.40/0.87/1.43/{boundary conversion}/{FP8 per operator vs.\ one region},
  3.28/0.53/0/{launch amplification}/{FP4 per projection, dispatch-bound step},
  2.16/1.37/1.69/{graph breakage}/{Python branch vs.\ custom op},
  1.04/0.39/0/{recompile storm}/{engine compile path over a working form},
  -0.16/1.01/1.43/{Amdahl share}/{one structure family across a whole policy}}{
  \ifdim\w pt>0pt\relax
    \fill[gray!48] (0,\y+\bh+0.06) rectangle (\w*\sc,\y+2*\bh+0.06);
    \node[font=\scriptsize,anchor=west,gray!60] at (\w*\sc+0.07,\y+1.5*\bh+0.06) {$\w\times$};
  \fi
  \fill[red!52] (0,\y) rectangle (\v*\sc,\y+\bh);
  \node[font=\scriptsize\bfseries,anchor=west,red!65] at (\v*\sc+0.07,\y+\bh/2) {$\v\times$};
  \node[font=\scriptsize\bfseries,anchor=east] at (-0.40,\y+\bh+0.14) {\name};
  \node[font=\scriptsize,anchor=east,gray!60] at (-0.40,\y-0.10) {\note};}
\fill[red!52] (-5.4,-0.62) rectangle (-5.17,-0.46);
\node[anchor=west,font=\scriptsize] at (-5.12,-0.54) {installed the obvious way};
\fill[gray!48] (-5.4,-0.92) rectangle (-5.17,-0.76);
\node[anchor=west,font=\scriptsize] at (-5.12,-0.84) {installed as a structure};
\end{tikzpicture}
\caption{\textbf{Five distinct ways a faster kernel fails to become a faster
system.} Every bar is the speedup of the \emph{whole path} after the kernel was
installed --- not the kernel's own speed --- measured against the host arm it was
added to. Red is the obvious installation; grey, where we have the matched
measurement, is the same change installed as a structure. In the top four rows the integration is what fails, and each fails by a different
mechanism, so each needs a different repair --- the launch-amplification row has no
grey bar because the kernel it installed is $1.36$--$2.07\times$ on its own and was
never re-installed structurally on that arm, and the recompile row has none
because there the repair is simply not to compile. The last row is the one that should worry a reader
most: nothing went wrong there at all --- the region is genuinely $1.43\times$ at
the layer it replaces --- and the pipeline still moved by $1\%$, because that
layer is a small share of the step. The remaining two rows of
Table~\ref{tab:taxonomy} are not throughput ratios (a microbenchmark that
overstated its own saving by $8\times$; a binding that seated 53 of 224 sites)
and stay in the table.}
\label{fig:modes}
\end{figure*}
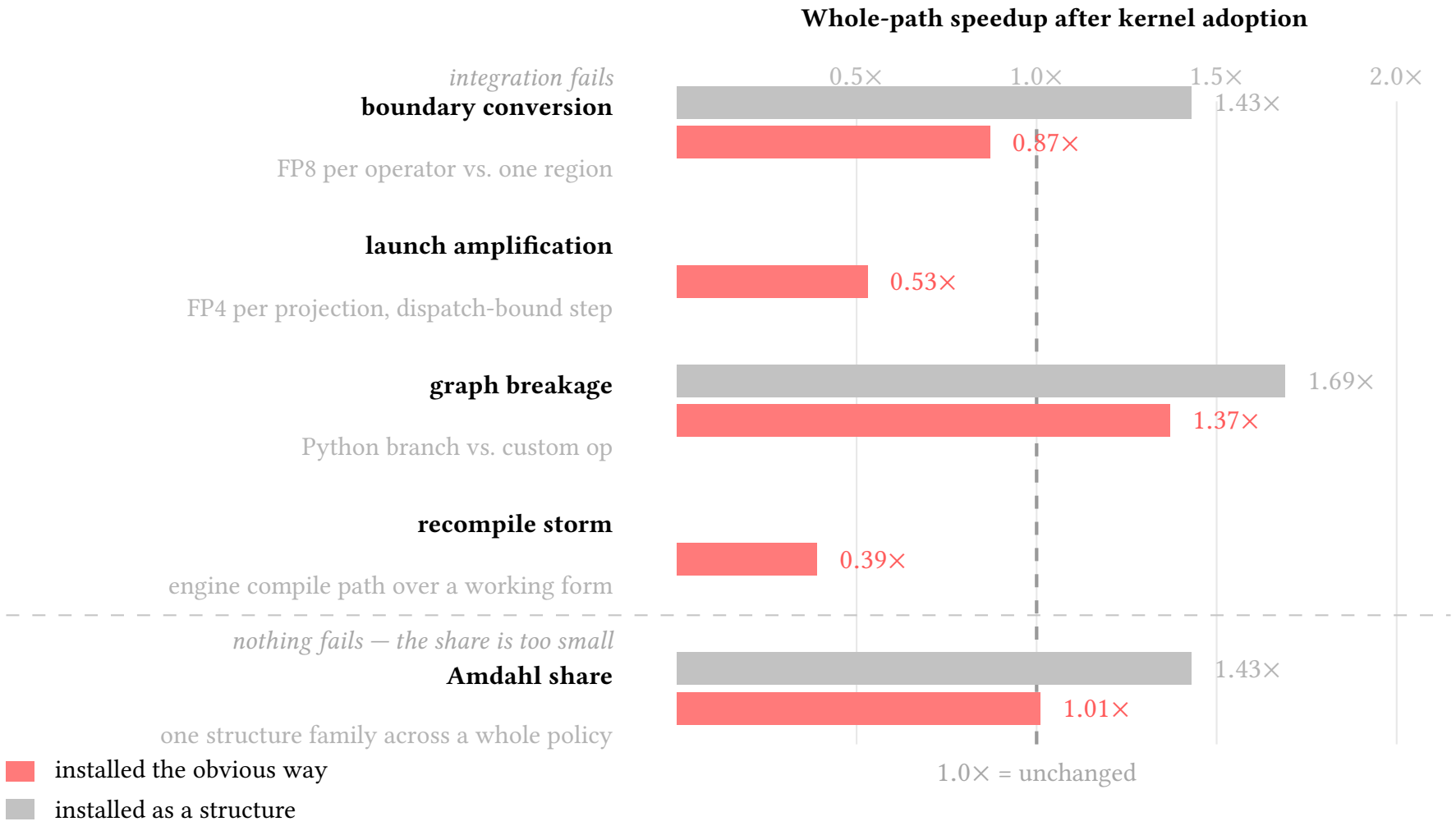

\begin{figure*}[!t]
\centering
\begin{tikzpicture}[x=1cm,y=1cm,font=\scriptsize,
  capg/.style={draw,rounded corners=2pt,fill=blue!10,minimum height=8mm,align=center,inner sep=3pt},
  hostm/.style={draw,rounded corners=2pt,fill=gray!14,minimum height=8mm,align=center,inner sep=3pt},
  brk/.style={draw=red!65,dashed,rounded corners=2pt,fill=red!7,minimum height=8mm,align=center,inner sep=3pt},
  fl/.style={-{Latex[length=1.8mm]},semithick}]
\node[font=\scriptsize\bfseries,anchor=east] at (1.20,2.55) {intended};
\node[capg,minimum width=2.0cm] (i1) at (2.45,2.55) {captured graph};
\node[capg,minimum width=2.4cm,fill=blue!22] (i2) at (5.15,2.55) {the structure's seat};
\node[capg,minimum width=2.0cm] (i3) at (7.85,2.55) {captured graph};
\draw[fl] (i1) -- (i2); \draw[fl] (i2) -- (i3);
\node[anchor=west,font=\scriptsize] at (9.05,2.55) {$69.8$ tok/s};
\node[font=\scriptsize\bfseries,anchor=east] at (1.20,1.05) {what happened};
\node[capg,minimum width=2.0cm] (b1) at (2.45,1.05) {captured graph};
\node[brk,minimum width=2.4cm] (b2) at (5.15,1.05) {Python branch,\\ frozen at trace time};
\node[capg,minimum width=2.0cm] (b3) at (7.85,1.05) {captured graph};
\draw[fl] (b1) -- (b2); \draw[fl] (b2) -- (b3);
\node[hostm,minimum width=2.3cm] (bh) at (5.05,-0.45) {the host module};
\draw[fl,red!65] (b2) -- (bh);
\node[anchor=west,font=\scriptsize] at (9.05,1.05) {$53.4$ tok/s};
\node[anchor=west,font=\scriptsize,align=left,red!70] at (6.35,-0.45) {the host module runs on every call ---\\ output tokens identical to the untreated arm};
\end{tikzpicture}
\caption{\textbf{The failure a parity check cannot see.} A band dispatch written as
a Python branch is specialised at trace time and stops routing to the structure;
the seat runs the retained host module on every decode call.}
\label{fig:graphbreak}
\end{figure*}
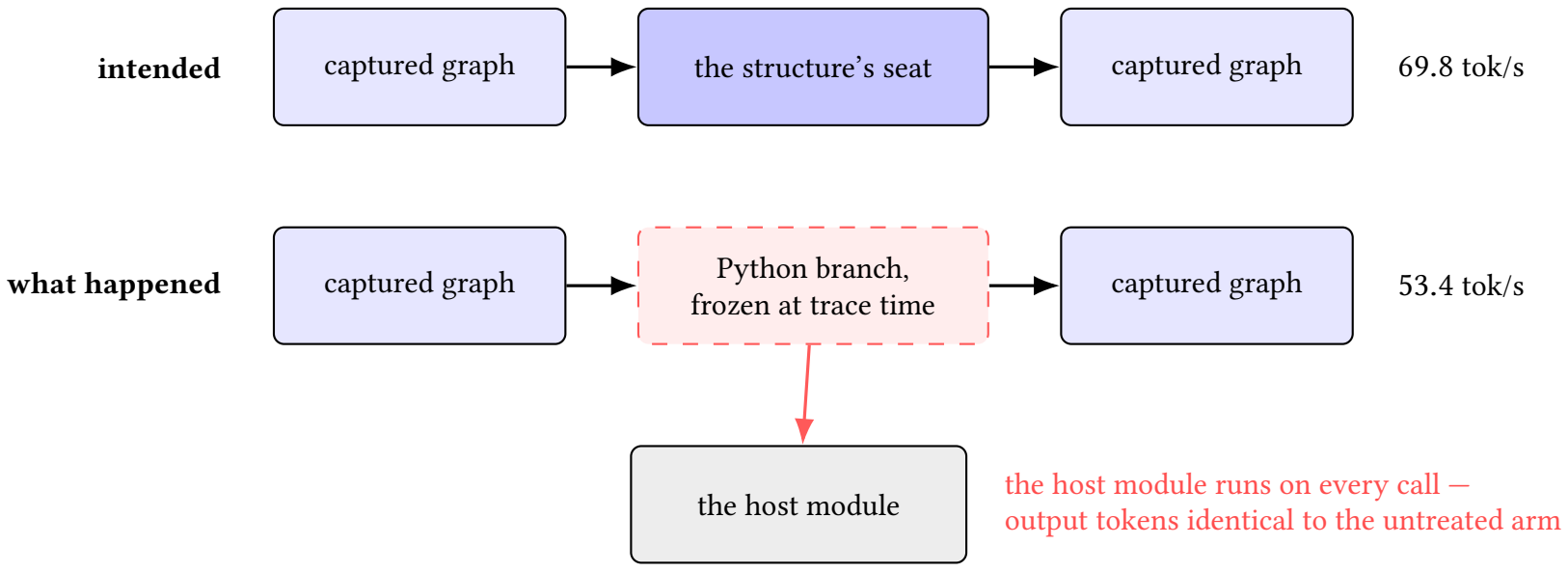

\paragraph{Graph breakage deserves its own picture, because it is invisible.}
Figure~\ref{fig:graphbreak} is the Thor case. The seam was written to dispatch on
row count --- decode rows go to the structure, prefill rows to the host --- as an
ordinary Python branch. The engine compiles with guard evaluation disabled, so the
branch was specialised at trace time on the large-$T$ example and \emph{froze}
there: at decode the seam took the host path on every call. Throughput was
$53.4$~tok/s against $65.8$ for the same seats behind an opaque custom operator
and $69.8$ with the seam always on. The forensic detail is the one that matters
for this paper: the treated arm's output tokens were \emph{identical} to the
untreated arm's, because running on the host is numerically exact. Parity could
not see it, the tests could not see it, and the only two things that could were
the ledger and a throughput number that was lower than it should have been. The
rule that came out of it --- inside a compiling host, the only reliable carrier for
band dispatch is an opaque custom operator --- is now in the adapter contract.

\paragraph{The Amdahl row, measured.} The share a structure competes for is not a
guess. On the GR00T host in its shipped eager form, a $39.9$~ms tick contains
$15.1$~ms of kernel time; the remaining $24.8$~ms is the GPU idle between $5065$
launches, and the entire feed-forward family is $7.2$~ms of the $15.1$. That is
the arithmetic behind the row: a kernel measured $2.58\times$ faster alone and
$1.82\times$ once bound as a region moved the whole model by $0.995\times$, and our
own net-win gate refused it. It is worth stating the bound this implies, because
it is the motivation for everything that follows. With $24.8$ of $39.9$~ms living
\emph{between} kernels, no set of kernels --- however fast, even free --- can take
this form below $24.8$~ms: a $1.61\times$ ceiling that no kernel budget can buy
through. The adoption layer's first job is to move that ceiling, not the kernels
under it. The refusal was correct, and the arithmetic is not a
property of the kernel --- putting the same host in one captured graph
(\S\ref{sec:study-schedule}, stock \code{torch.compile} and CUDA
Graphs~\cite{cudagraphs}, no contribution of ours) leaves a step that is
essentially all kernel time, and the same region families are then worth
$1.56\times$ rather than $-0.5\%$. An adoption layer therefore cannot decide
whether a region is worth binding without knowing the execution form it will land
in, which is why qualification in this paper is declared against the final form
(\S\ref{sec:design-gate}) rather than against the host as found.

\paragraph{The preflight that cancelled its own surgery.} The Amdahl row is worth
one sentence more, because it is the mode most likely to waste months. On Thor we
had mapped the interception points for the host's gated-delta kernels and were
ready to replace them. Measuring first: the host's recurrent decode kernel is
$29.6~\mu$s per call over 30 layers and its causal convolution $27.7~\mu$s, so the
entire domain is $1.7$~ms of a $12.2$~ms step. A perfect kernel there buys tenths
of a millisecond. The interception map was kept in case a future engine version
regresses those kernels, and the work was cancelled --- by measurement, before it
was done.

\paragraph{Hand-built graphs are not automatically better than the compiler.}
On the Wan2.2 video host, replacing the compiled step with a hand-captured CUDA
graph over the same structural chain measured \emph{slower} than compile plus
capture: the hand-built graph removes dispatch, a small term here, but forgoes the
compiler's elementwise fusion, a larger one.\footnote{Measured in the same campaign
and recorded in the project's engineering log; this particular pair is not in the
machine receipt set, so it is stated qualitatively and appears in no table.} The
composition layer must therefore be able to sit \emph{under} the compiler rather
than replace it.

\subsection{Where the time actually goes}
\label{sec:study-budget}

\begin{figure*}[!t]
\centering
\begin{tikzpicture}[x=1cm,y=1cm,font=\footnotesize]
\def\sc{0.335}
\def\h{0.72}
\definecolor{cmpA}{RGB}{54,96,160}
\definecolor{cmpB}{RGB}{92,140,196}
\definecolor{cmpC}{RGB}{146,182,222}
\definecolor{ifc}{RGB}{206,68,58}
\def\yA{1.68}
\fill[cmpA] (0,\yA) rectangle (17.229*\sc,\yA+\h);
\fill[cmpB] (17.229*\sc,\yA) rectangle (21.060*\sc,\yA+\h);
\fill[cmpC] (21.060*\sc,\yA) rectangle (22.077*\sc,\yA+\h);
\fill[ifc]  (22.077*\sc,\yA) rectangle (39.326*\sc,\yA+\h);
\draw[gray!55] (0,\yA) rectangle (39.326*\sc,\yA+\h);
\node[white,font=\scriptsize] at (8.6*\sc,\yA+\h/2) {$17.23$};
\node[white,font=\scriptsize\bfseries] at (30.7*\sc,\yA+\h/2) {$17.25$ ms \;/\; $11\,260$};
\node[font=\scriptsize,anchor=east,align=right] at (-0.18,\yA+\h/2)
  {\textbf{per-seam}\\ 353 seams, 0 refused};
\node[font=\scriptsize,anchor=west] at (39.326*\sc+0.18,\yA+\h/2)
  {$39.33$ ms \;/\; $14\,207$};
\def\yB{0.44}
\fill[cmpA] (0,\yB) rectangle (17.666*\sc,\yB+\h);
\fill[cmpB] (17.666*\sc,\yB) rectangle (21.497*\sc,\yB+\h);
\fill[cmpC] (21.497*\sc,\yB) rectangle (22.514*\sc,\yB+\h);
\fill[ifc]  (22.514*\sc,\yB) rectangle (30.487*\sc,\yB+\h);
\draw[gray!55] (0,\yB) rectangle (30.487*\sc,\yB+\h);
\node[white,font=\scriptsize] at (8.8*\sc,\yB+\h/2) {$17.67$};
\node[white,font=\scriptsize\bfseries] at (26.5*\sc,\yB+\h/2) {$7.97$ \;/\; $4860$};
\node[font=\scriptsize,anchor=east,align=right] at (-0.18,\yB+\h/2)
  {\textbf{$+$ one block boundary}\\ 317 seams, same kernels};
\node[font=\scriptsize,anchor=west] at (30.487*\sc+0.18,\yB+\h/2)
  {\textbf{$30.49$ ms} \;/\; $7807$};
\def\yL{-0.30}
\foreach \i/\col/\lab in {0/cmpA/{FP8 regions},1/cmpB/{BF16 GEMM},2/cmpC/{attention},3/ifc/{work between the kernels}}{
  \fill[\col] (\i*3.05,\yL) rectangle (\i*3.05+0.30,\yL+0.26);
  \node[font=\scriptsize,anchor=west] at (\i*3.05+0.38,\yL+0.13) {\lab};}
\draw[gray!70] (22.077*\sc,\yA) -- (22.514*\sc,\yB+\h);
\draw[gray!70] (39.326*\sc,\yA) -- (30.487*\sc,\yB+\h);
\node[font=\scriptsize\bfseries,ifc,anchor=south west,align=left] at (0,\yA+\h+0.08)
  {Same kernels, same launch counts in \emph{both} bars: attention $306$, GEMM $515$, FP8 regions $2126$.\\
   Moving one boundary removes $8.84$~ms and $6400$ launches from between them.};
\node[font=\scriptsize,anchor=north west,gray!85,align=left] at (0,\yL-0.14)
  {where the $8.84$~ms went --- host RMSNorm folds into the producer:
   \code{mean}/\code{rsqrt} $407{\to}47$, \code{pow} $777{\to}67$\\
   the step lookup both norms share: \code{index\_select} $370{\to}20$, \code{argmax} $370{\to}20$\\
   the host's residual add: \code{add\_} $814{\to}94$; cancelling transposes: \code{copy} $2049{\to}969$\\
   \emph{paid back} --- the gated-residual kernel finally does real work: $0 \to 0.94$~ms};
\end{tikzpicture}
\caption{\textbf{The same kernels, called the same number of times, with one
boundary moved.} $\pi_{0.5}$ in the LeRobot host, one RTX 5090, complete
\code{sample\_actions} tick, \emph{no compiler and no graph capture in either
arm}. Both arms bind the identical catalog of FP8 region kernels with identical
calibration; the lower arm additionally names the transformer block as one
boundary, so the region structures are composed inside it instead of each being
its own seam. Every compute bucket runs the same kernels the same number of times
--- attention $306$ launches, GEMM $515$, FP8 regions $2126$ --- and attention and
GEMM are identical in time as well. This is not a kernel substitution. What
changes is the work \emph{between} the kernels: $17.25 \rightarrow 7.97$~ms,
$11\,260 \rightarrow 4860$ launches. The FP8 bucket is the one compute bucket that
moves, and it moves \emph{up} by $0.44$~ms, because inside the block one of its
kernels stops being used as a no-op. The saving is not a fusion trick; it is that a
boundary drawn one level up can see the dataflow that the seams could not: the
residual the producer's kernel already computes, the conditioning lookup both norms
share, and the layout each side was converting correctly and separately.}
\label{fig:budget}
\end{figure*}
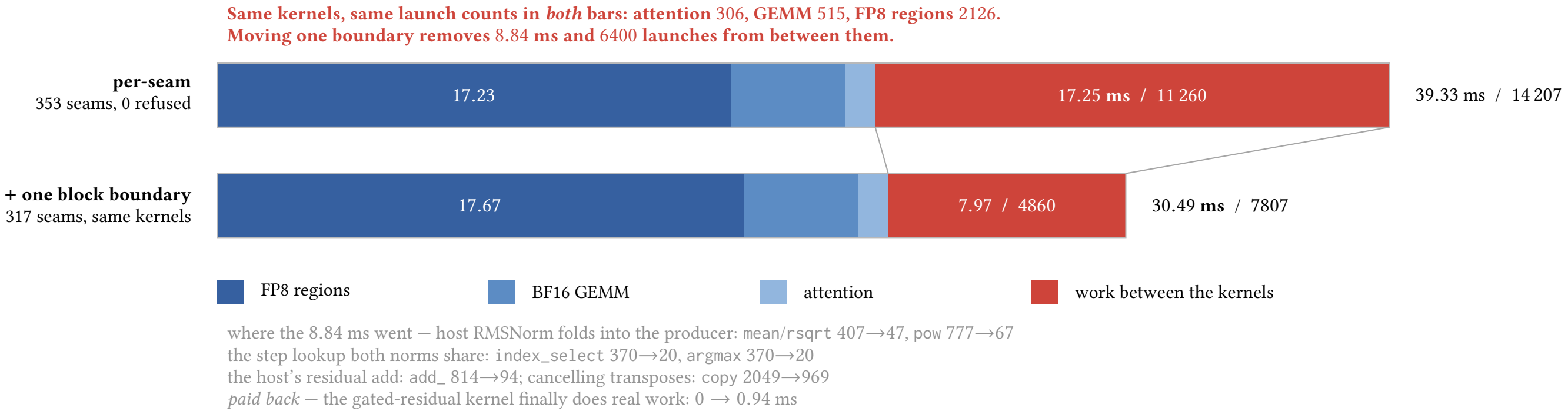

The failure modes above are qualitative until one takes a step apart.
Figure~\ref{fig:budget} is the controlled version of the paper's title. A
$\pi_{0.5}$ policy runs in the LeRobot host with the full catalog of FP8 region
structures bound: $353$ seams, nothing refused, every one of them a kernel that
qualified against the host it replaced. By the ecosystem's usual standard this
pipeline is finished --- every available kernel is adopted and each is faster than
what it replaced. The second arm changes exactly one thing: it names the
transformer block as a structure, so the same region structures are composed
inside one boundary rather than bound as separate seams. No kernel is added,
removed, or replaced, no calibration changes, and neither arm is compiled or
captured.

The compute is held still by construction, and the measurement confirms it.
Attention: $1.017$~ms over $306$ launches in both arms. BF16 GEMM: $3.831$~ms over
$515$ launches in both arms. The FP8 region kernels: $2126$ launches in both arms,
$17.23$ against $17.67$~ms --- the one compute bucket that moves, and it moves
\emph{up}. What moves down is everything around them: $17.25 \rightarrow 7.97$~ms
and $11\,260 \rightarrow 4860$ launches, for a total of $39.33 \rightarrow
30.49$~ms of GPU time at unchanged parity ($0.999952 \rightarrow 0.999950$).

That $8.84$~ms had four sources, and none of them is a redundant operation that
somebody forgot to delete.

\emph{The residual.} The Hub's gated adaptive-norm kernel already computes
$r + x \odot g$ before it normalizes. Bound at the norm's boundary it cannot
reach the residual, so it must be handed a zeroed buffer and a unit gate and used
as a plain norm --- and the host still performs its own residual add
($814$ launches) and its own RMSNorm ($407$ mean, $407$ rsqrt, $777$ pow). Given
the block, the same kernel does the work it was written to do. This is the one
place where the treated arm pays: the gated-residual kernel goes from $0$ to
$0.94$~ms because it is finally computing something.

\emph{The shared lookup.} Both norms in a block read the same conditioning
stream at the same denoise step. Bound separately, each resolves the step index
for itself: $370$ \code{index\_select} launches and $370$ \code{argmax}
launches per tick become $20$ and $20$.

\emph{The layout.} The host transposes $q/k/v$ to $(B,H,S,D)$ because that is
what eager attention wants; our packed attention core transposes back to
$(B,S,H,D)$ because that is what its kernel wants. Both conversions are correct
and each is the right thing for the component that performs it. Together they are
a no-op, paid per projection per layer per denoise step. This is the general
lesson and it is worth stating plainly: \emph{glue is usually not a redundant
action, it is the price of two individually correct components whose interface
nobody owns.} Before calling something glue, ask who wrote the contract between
the two sides.

\emph{And the boundary has to be whole.} Folding the residual alone, leaving
attention with the host's module, measures $-0.037$~ms --- neutral. The savings
(the FFN's own quantize, the residual glue before it, the shared locator) are
exactly cancelled by the costs (the second producer's kernel now runs, its
conditioning is materialized twice). The win appears only when the boundary also
covers the attention sublayer and the cancelling transposes go with it. Half a
boundary buys nothing, which is why the adoption unit is a declared structure with
qualification rules rather than a peephole.

The same boundary decides more than time. Chaining the adaptive-norm producer
into the FFN's FP8 entry \emph{without} the block gives a tick cosine of $0.2437$
with an empty fallback ledger: every shape and dtype is inside the contract, so
nothing reports a problem --- the producer emits FP8 and only a caller that owns
the block is the one that consumes it. Gated at the block boundary the same chain
measures $0.99971$. A boundary is not an optimization; it is where a contract can
be stated at all.

Two consequences for the design. \emph{First}, the optimal adoption unit is
larger than an operator and smaller than a model, and \emph{which} size is optimal
is a measured property of the host, not a constant: at the seam these kernels were
individually correct and individually faster, and $17.25$~ms of the step was the
cost of them not being able to see each other. \emph{Second}, this is why the
adoption layer must be able to express a boundary at more than one level and to
judge each level on its own account. In the compiled and captured production form
of this same host, the same boundary change is worth $-1.189$~ms of a $26.6$~ms
tick with the interface bucket falling $2.393 \rightarrow 1.469$~ms over
$2424 \rightarrow 1054$ launches: the compiler removes much of this glue, and what
survives compilation is still worth more than any kernel swap available on that
host.$^{\circ}$

\emph{A caution}: overhead attribution is itself a measurement, and we got one wrong.
An earlier profile of the same host showed a $24.07$~ms step inside a $29$~ms
token, and we attributed the $\approx 5$~ms difference ($17\%$) to Python glue in
the generation loop --- a plausible story with an obvious fix. Writing a
hand-rolled greedy loop to remove that glue produced $36.91$~tok/s against
$36.96$ for the original: a dead heat, tokens identical. The gap was not loop
glue at all; it was the calibration context's cache length changing the step's own
work. We report this because a paper that argues overheads decide the outcome
should show that its own overhead attributions are measured rather than reasoned,
and that the discipline occasionally costs its authors a favourite hypothesis.

\subsection{Design requirements}
\label{sec:study-req}

\begin{description}[leftmargin=2.4em,itemsep=1pt]
\item[R1] The adoption unit must be a region with movable boundaries and a
schedule loop above it, not an operator (\S\ref{sec:study-perop},
\S\ref{sec:study-schedule}).
\item[R2] Profit must be decided by paired measurement against the host's
\emph{production} form, in the final execution form, including boundary cost
(\S\ref{sec:study-onefamily}, \S\ref{sec:study-taxonomy}).
\item[R3] Representation and calibration state must be portable across providers
and hosts --- which means naming positions and weight slots framework-neutrally ---
and negotiable between adjacent units (\S\ref{sec:study-when}).
\item[R4] Falling back to the host is numerically exact, so it must be
\emph{accounted}, not merely allowed.
\item[R5] Hardware and shape eligibility must be a measured cell, never a runtime
search.
\end{description}

\section{Design: Structures}
\label{sec:design}

\subsection{A structure is a specification with an oracle}
\label{sec:design-spec}

A structure is one semantic computation region or execution schedule, versioned,
declared in \code{catalog/<name>/structure.yaml} with four parts: a
\textbf{boundary} (tensors in and out, in symbolic dimensions, with
\code{dtype: "@binding"} deferring dtype to the host on purpose); \textbf{weight
slots} (framework-neutral names and dims, not checkpoint keys);
\textbf{calibration points} (what must be observed, named by position in
\emph{this structure's own} dataflow); and \textbf{gates} (the metrics and the
latency rule that qualify an implementation). Alongside it sits a
\textbf{reference}: the plainest possible PyTorch implementation of the same
region, which the qualification harness uses as ground truth and which never runs
on a hot path.

\begin{figure*}[t]
\begin{lstlisting}[basicstyle=\ttfamily\scriptsize]
structure: decoder_ffn            # catalog/decoder_ffn/structure.yaml
version: 1
reference: {entrypoint: decoder_ffn_ref}
boundary:
  symbolic_dims: [M, D, F]
  inputs:  [{name: x, dims: [M,D], dtype: "@binding"},          # dtype deferred to the host
            {name: cond_scale, dims: [M,D], optional: true}, ...]
  outputs: [{name: x, dims: [M,D], dtype: "@binding"}]
weights: [{slot: w_norm, dims: [D]}, {slot: w_gate, dims: [D,F]},
          {slot: w_up, dims: [D,F]}, {slot: w_down, dims: [F,D]}]
variants: {activation: [gelu, silu], conditioning: [none, ada_ln], ...}
calibration:
  points: [x_after_norm, act_after_mul]     # positions, not statistics
gates:
  parity:  {metrics: [cosine, max_abs, p99_abs], data: real_distribution}
  latency: {baselines: [torch_compile, unfused_chain, vendor],
            rule: net_positive_including_boundary, per_shape: true}

# catalog/decoder_ffn/reference.py -- the qualification oracle, never on a hot path
def decoder_ffn_ref(x, w_norm, w_gate, w_up, w_down, *, activation="gelu", ...):
    h = x.float(); h = h * torch.rsqrt(h.pow(2).mean(-1, keepdim=True) + eps)
    h = h * (1.0 + w_norm.float()) if norm_weight_mode == "offset" else h * w_norm.float()
    ...                                       # AdaLN scale/shift under the ada_ln variant
    hidden = act(h.to(x.dtype) @ w_gate) * (h.to(x.dtype) @ w_up)
    return x + hidden @ w_down
\end{lstlisting}
\caption{The \code{decoder\_ffn} specification (abridged) and its reference. The
specification is what is shared across hosts and providers; the reference is what
makes it judgeable. A structure with no reference cannot qualify anything, so it
is not a structure.}
\label{lst:spec}
\end{figure*}

We describe this as ``a question and a marking scheme, not an answer''. The host's
own module is one answer; a hand-written native pipeline segment is another; a
composition of Hub kernels is a third. The specification judges all three
identically, and an independently written provider can sit the same exam.

\subsection{Three layers, split by rate of change}
\label{sec:design-layers}

\begin{table*}[t]
\centering
\caption{The three layers, and what each one fixes. The split is by rate of change: a new hardware target touches only the third row, a new host family only the second.}
\label{tab:layers}

\footnotesize
\begin{tabular}{@{}L{5.4cm}L{3.4cm}L{4.9cm}@{}}
\toprule
Layer & Fixes & Changes \\
\midrule
\code{catalog/<name>/structure.yaml} & positions, slots, gates & almost never (a change is a version bump) \\
\code{bindings/<host>.yaml} & where they sit on this host & once per host family \\
\code{impls/<name>/<provider>.py} & what to execute, in what bytes & with every new format or target \\
\bottomrule
\end{tabular}
\end{table*}

The split is by \emph{what varies at what rate}, and it is load-bearing rather than
tidy. Take \code{decoder\_ffn}'s point \code{act\_after\_mul}. The \emph{position}
--- the gated activation --- means the same thing in a GGML graph as in a torch
module tree, so it belongs in the specification. \emph{Where} it sits is per host
(the input of \code{...layers.\{i\}.mlp.down\_proj} on a transformers-shaped host),
so it belongs in the binding. \emph{What to measure there} is per provider: a
per-tensor amax for FP8, a per-column second moment for an importance-matrix flow,
a per-block statistic for a $k$-quant, or nothing at all for a format that
quantizes activations dynamically --- so it belongs in the implementation. Put the
statistic in the specification and every new format forces a schema change; put the
position in the implementation and the same dataflow knowledge is rewritten once
per provider and drifts.

Calibration artefacts are keyed by slot name and bound to a checkpoint fingerprint,
which is what makes them portable: scales fitted through one provider serve another
provider of the same structure on the same checkpoint (R3).

\subsection{Discovery, binding, and refusal}
\label{sec:design-discovery}

Seams are found structurally --- by weight shape, slot signature and host
capability --- or bound explicitly by the user at a named module. Where a host's
shape is not a static module pattern (fused attention dispatchers, hybrid recurrent
slots, diffusion attention processors), a \emph{host-family adapter} qualifies the
site by capability; there are nine such adapters, 96--295 lines each. The adapter
contract requires that a site an adapter cannot fully qualify is \textbf{refused
with a reason} rather than partially applied.

The current implementation does not require host source rewriting or a shared
whole-model graph representation; discovery reads the host's own module structure
and observed shapes. This is a property of the present design rather than a
prohibition --- a future frontend that recognizes patterns in a captured graph
could supply the same binding information --- but it is why an unmodified
\code{transformers} model and NVIDIA's Isaac-GR00T stack are served by the same
catalog today.

Refusal is a first-class output. On GR00T~N1.7, one attach reports $353$ candidate
seams, $284$ swaps, $36$ observed and $93$ refused, with the refusals grouped by
cause: $61$ norms refused because \emph{the host already runs this norm at compute
dtype} (there is nothing to win), and $32$ projections refused because
\emph{$41{\times}1536{\times}1536$ is below the bias form's measured work band}.
Both are correct answers, and both are legible in the report.

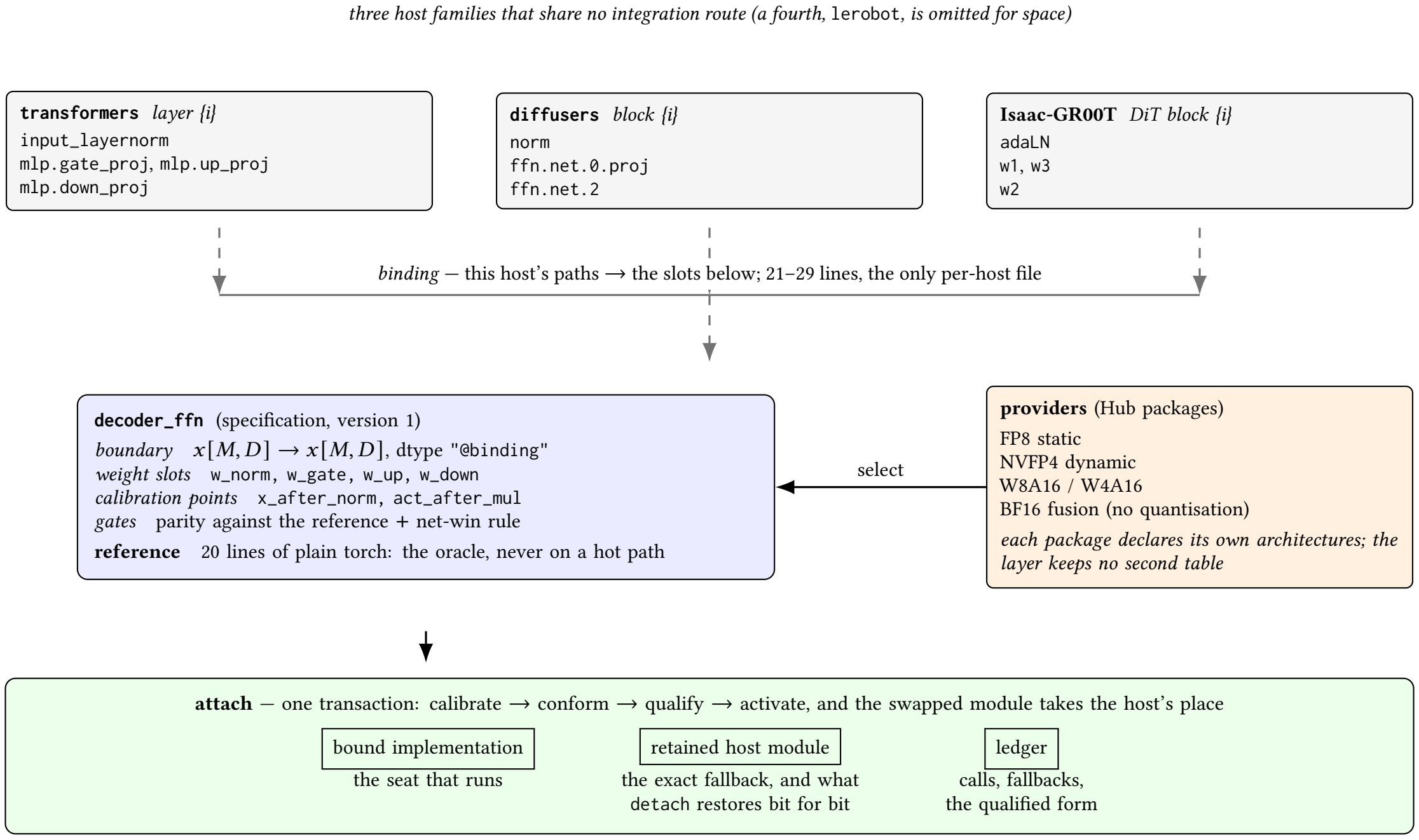
\begin{figure*}[!t]
\centering
\begin{tikzpicture}[x=1cm,y=1cm,font=\scriptsize,
  host/.style={draw,rounded corners=2pt,fill=gray!8,align=left,inner sep=4pt,text width=4.15cm},
  spec/.style={draw,rounded corners=3pt,fill=blue!8,align=left,inner sep=5pt,text width=6.9cm},
  prov/.style={draw,rounded corners=2pt,fill=orange!12,align=left,inner sep=4pt,text width=4.15cm},
  res/.style={draw,rounded corners=3pt,fill=green!8,align=center,inner sep=5pt,text width=14.3cm},
  bind/.style={-{Latex[length=2mm]},dashed,black!55,semithick},
  fl/.style={-{Latex[length=2mm]},semithick}]

\node[host] (h1) at (2.45,7.05) {\textbf{\code{transformers}} \;\emph{layer \{i\}}\\[1pt]
  \code{input\_layernorm}\\ \code{mlp.gate\_proj}, \code{mlp.up\_proj}\\ \code{mlp.down\_proj}};
\node[host] (h2) at (7.55,7.05) {\textbf{\code{diffusers}} \;\emph{block \{i\}}\\[1pt]
  \code{norm}\\ \code{ffn.net.0.proj}\\ \code{ffn.net.2}};
\node[host] (h3) at (12.65,7.05) {\textbf{Isaac-GR00T} \;\emph{DiT block \{i\}}\\[1pt]
  \code{adaLN}\\ \code{w1}, \code{w3}\\ \code{w2}};
\node[font=\scriptsize\itshape,anchor=south] at (7.55,8.25) {three host families that share no integration route (a fourth, \code{lerobot}, is omitted for space)};

\foreach \x in {2.45,7.55,12.65}{\draw[bind] (\x,6.25) -- (\x,5.55);}
\draw[black!55,semithick] (2.45,5.55) -- (12.65,5.55);
\node[font=\scriptsize,anchor=south,fill=white,inner sep=1.5pt] at (7.55,5.60)
  {\emph{binding} --- this host's paths $\rightarrow$ the slots below; 21--29 lines, the only per-host file};
\draw[bind] (7.55,5.55) -- (7.55,4.85);

\node[spec] (sp) at (4.60,3.55) {\textbf{\code{decoder\_ffn}} \;(specification, version 1)\\[2pt]
  \emph{boundary}\quad $x[M,D] \rightarrow x[M,D]$, dtype \code{"@binding"}\\
  \emph{weight slots}\quad \code{w\_norm, w\_gate, w\_up, w\_down}\\
  \emph{calibration points}\quad \code{x\_after\_norm, act\_after\_mul}\\
  \emph{gates}\quad parity against the reference $+$ net-win rule\\[2pt]
  \textbf{reference}\quad 20 lines of plain torch: the oracle, never on a hot path};
\node[prov] (pv) at (12.65,3.55) {\textbf{providers} (Hub packages)\\[2pt]
  FP8 static\\ NVFP4 dynamic\\ W8A16 / W4A16\\ BF16 fusion (no quantisation)\\[2pt]
  \emph{each package declares its own architectures; the layer keeps no second table}};
\draw[fl] (pv.west) -- node[above,font=\scriptsize]{select} (sp.east);

\node[res] (rs) at (7.55,0.75) {\textbf{attach} --- one transaction: calibrate $\rightarrow$ conform $\rightarrow$ qualify $\rightarrow$ activate,
  and the swapped module takes the host's place\\[3pt]
  \begin{tabular}{@{}c@{\hskip 9mm}c@{\hskip 9mm}c@{}}
  \fbox{bound implementation} & \fbox{retained host module} & \fbox{ledger} \\[1pt]
  the seat that runs & the exact fallback, and what & calls, fallbacks, \\
   & \code{detach} restores bit for bit & the qualified form \\
  \end{tabular}};
\draw[fl] (4.60,2.05) -- (4.60,1.72);
\end{tikzpicture}
\caption{\textbf{One structure, three hosts that share no integration route.}
The
same specification is located on each host by a small binding that maps that
host's own module paths onto framework-neutral weight slots and calibration
positions --- the only per-host artefact, and the only thing that changes when a
host is added. Which provider executes it is a separate decision, taken from the
kernel packages' own architecture and precision metadata, so a new hardware target
adds a provider rather than editing the specification or the binding. Attachment
is one transaction: the bound implementation takes the seat, the host module is
retained as the exact fallback (and is what \code{detach} restores, bit for bit),
and the ledger records what actually ran.}
\label{fig:attach}
\end{figure*}

\subsection{Precision is a declaration; bytes belong to the provider}
\label{sec:design-scheme}

A quantization scheme is two methods. \code{statistics} declares what each
calibration point needs (statistic and granularity: per-tensor, per-channel,
per-16-block; \code{None} is legal and means the format quantizes that point
dynamically). \code{decide} turns reduced statistics into per-seam outcomes: bind
with these values, or keep the host at host precision --- the latter being a
first-class decision recorded with its reason, not a failure. Scale-factor layouts,
sub-normal handling, packing and kernel choice live in the provider, which is what
lets one decision serve several kernels. The registered profiles are \code{auto}
(resolves by device capability), \code{fp8\_static}, \code{bf16\_structural},
\code{w8a16\_decode}, \code{w4a16\_decode}, \code{w4a4\_decode} and \code{none};
\code{none} is an explicit choice under which fusion structures still attach.

Quantization happens at attach time from the host's own weights: the checkpoint
loads at host precision, weight scales and packed formats are derived at bind, and
activation statistics come from running the host's own forward. Nothing is
destroyed --- the original module is retained and detach restores it bit-exactly. A
checkpoint that arrives \emph{already} packed uses a second door,
\code{adopt\_prequantized}, which unpacks through the format's own
compressor~\cite{compressedtensors} and converts once at load time, recording the
per-layer conversion error.

\subsection{Qualification: conformance, fidelity, and profit}
\label{sec:design-gate}

We separate two questions that are often conflated.

\paragraph{Semantic conformance} is what can be required exactly: shape, dtype,
device, layout, the state transition a stateful structure performs, the return
convention, and --- for structures that only re-partition execution without
changing arithmetic --- bit-exactness against the host. A captured schedule that
merely reorders execution must be bit-identical to the eager form or it is refused;
speculative decoding is exact by construction because the verify pass recomputes
every draft token, so its conformance test is token identity.

\paragraph{Approximation fidelity} is what a low-precision provider can only be
\emph{qualified} for, never proven: cosine and max-abs against the reference for
value outputs, teacher-forced token agreement for distribution outputs, and
task-level metrics where available (\S\ref{sec:eval-levels}). Bands are per output
kind --- value outputs \code{pass} at cosine $\ge 0.999$ and \code{warn} from
$0.995$; distribution outputs \code{pass} at token agreement $\ge 0.95$ and
\code{warn} from $0.85$ --- and \textbf{no band refuses on its own}. A four-bit
deployment belongs in the bottom band \emph{by intent}, so a low band warns with
the number and the calibration method attached; \code{floors=\{...\}} is how a
caller turns a number into a hard requirement, which is the only place such a
number can honestly come from. We therefore never describe a quantized attachment
as ``verified correct''; it is \emph{verified for interface and state-transition
conformance, and qualified for output fidelity under the deployment's policy}.

\paragraph{Profitability} is measured, not inferred: paired alternating timing
against the host's production form (compiled, static-cache, or captured --- whichever
the deployment uses), with a baseline re-time and a drift budget, including all
boundary conversion cost. A unit is a structure, except that a negotiated FP8 chain
(where the producer emits under the scale the consumer was bound for) is one unit;
the union is re-checked before commit, and a whole-host refusal leaves nothing
behind. An eager per-family gate is preflight evidence, not permission to prune a
plan that will be captured or compiled: both arms are assembled in the deployment
form, then decided once.

\subsection{The ledger, and why fidelity checks cannot replace it}
\label{sec:design-ledger}

Every bound structure declares the executable form it was calibrated for: device,
input dtype, width, and either an exact row count or the row capacity its buffers
were preallocated for. Called outside that form, the seam runs the retained host
module and records that it did.

This is the mechanism we would keep if we could keep only one. \textbf{Falling back
is numerically exact.} A seam that reverted on every call produces bit-identical
output; a parity check cannot see it, a green test suite cannot see it, and the
only symptom is a speedup that is not there. Ledger entries per seam (calls,
fallbacks, last reason, form) are therefore asserted by every measurement in this
paper. The first fallback per seam warns; $32$ consecutive fallbacks restore the
host module permanently rather than leaving a claim standing that the seam no
longer meets. Counts are eager-only --- inside a compiled or captured region the
kernel runs without re-entering Python, which is also why the check costs nothing
there.

Refused rather than approximated: training mode, device or dtype migration while
attached, \code{load\_state\_dict} into packed weights, and a second thread entering
one seam.

\subsection{Composition: structures below, schedule above}
\label{sec:design-compose}

Four doors, all producing the same kind of plan and receipt:

\begin{lstlisting}
plan  = structures.attach(model, forward)       # discover -> calibrate -> qualify -> activate
plan  = structures.auto_swaps(model, forward)   # build only; the caller owns qualification
mod   = structures.get("decoder_ffn").bind(module, calibration=[x])   # one site, explicit
stage = structures.capture(hot, windows={...})  # graph boundary; export as a runtime
\end{lstlisting}

Above them sits a family of \emph{schedule} structures. \code{decode\_loop} builds
the whole-step decode form over whatever swaps are attached: a duck-typed static
hybrid cache (it implements the surface the layers touch rather than importing the
host's cache class), the decoder stack found by its slots, argmax and the position
increment in-graph, and the step optionally compiled before capture. Its second
member is speculative decoding against a checkpoint's own multi-token-prediction
head~\cite{specdecode2023,medusa2024}, admitted because it is exact by construction
and expressible as an explicit schedule; acceptance length is its tuning target.

Region boundaries are \emph{not} execution boundaries: after capture they disappear
inside the graph, which is what keeps ``fuse a region, then cut it open again'' from
happening. Composition is multiplicative in practice --- on the Qwen3-VL host a W8
decode band and \code{decode\_loop} compose to $2.56\times$
(\S\ref{sec:eval-ladder}).

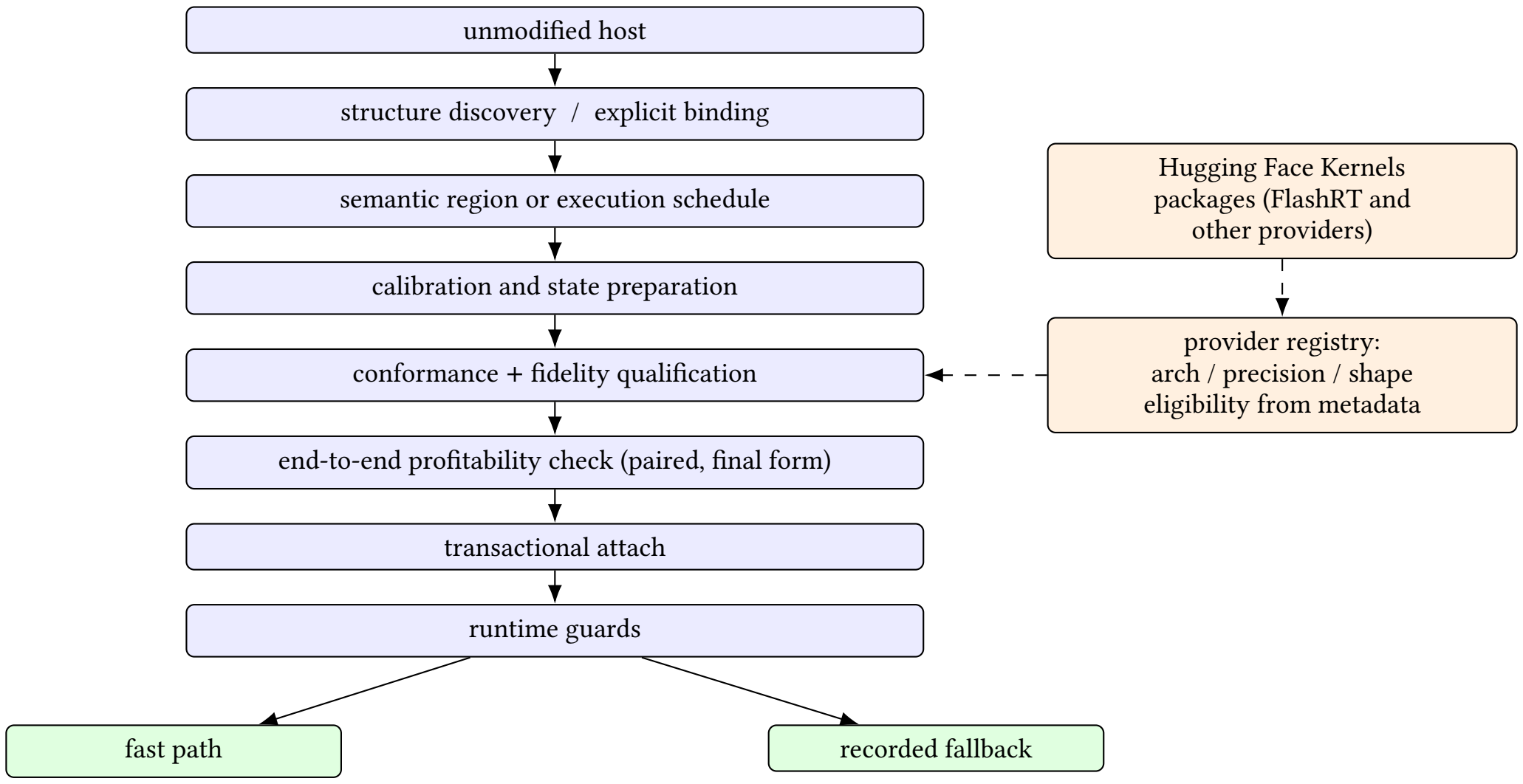
\begin{figure*}[t]
\centering
\begin{tikzpicture}[font=\footnotesize,node distance=3.0mm,
  st/.style={draw,rounded corners=2pt,align=center,inner sep=3.4pt,minimum width=6.6cm,fill=blue!8},
  ex/.style={draw,rounded corners=2pt,align=center,inner sep=3.4pt,minimum width=4.2cm,fill=orange!12},
  term/.style={draw,rounded corners=2pt,align=center,inner sep=3.4pt,minimum width=3.0cm,fill=green!12}]
\node[st] (h) {unmodified host};
\node[st,below=of h] (d) {structure discovery \;/\; explicit binding};
\node[st,below=of d] (r) {semantic region or execution schedule};
\node[st,below=of r] (c) {calibration and state preparation};
\node[st,below=of c] (q) {conformance $+$ fidelity qualification};
\node[st,below=of q] (p) {end-to-end profitability check (paired, final form)};
\node[st,below=of p] (a) {transactional attach};
\node[st,below=of a] (g) {runtime guards};
\node[term,below left=6mm and -1.4cm of g] (fast) {fast path};
\node[term,below right=6mm and -1.4cm of g] (fb) {recorded fallback};
\node[ex,right=1.1cm of r] (pk) {Hugging Face Kernels\\packages (FlashRT and\\other providers)};
\node[ex,right=1.1cm of q] (reg) {provider registry:\\arch / precision / shape\\eligibility from metadata};
\foreach \a/\b in {h/d,d/r,r/c,c/q,q/p,p/a,a/g}{\draw[-{Latex}] (\a) -- (\b);}
\draw[-{Latex}] (g) -- (fast); \draw[-{Latex}] (g) -- (fb);
\draw[-{Latex},dashed] (pk) -- (reg);
\draw[-{Latex},dashed] (reg) -- (q);
\end{tikzpicture}
\caption{The adoption lifecycle. Hugging Face Kernels supplies the providers;
Structures decides where they belong, what state they need, whether they conform,
whether they pay, and what happens when the form they were qualified for no longer
holds.}
\label{fig:lifecycle}
\end{figure*}

\subsection{Using it}
\label{sec:design-usage}

Adoption is three calls on an unmodified host. The following is the shipped recipe
for the Qwen3-VL row of Table~\ref{tab:main}, in full:

\begin{figure*}[t]
\begin{lstlisting}
import torch
from transformers import AutoModelForImageTextToText
from flash_rt import structures
from flash_rt.structures.swap import attach

model = AutoModelForImageTextToText.from_pretrained(
    "Qwen/Qwen3-VL-8B-Instruct", dtype=torch.bfloat16).to("cuda").eval()

def calibration():                        # one real forward of the host, that is all
    with torch.no_grad():
        model(**inputs)

plan = structures.auto_swaps(             # discover -> calibrate -> select provider -> bind
    model, calibration,
    structures=("decoder_ffn", "linear_proj"),
    scheme="w8a16_decode")                # precision is a named scheme, not a kernel choice

print(structures.explain(plan))           # bound / routed / kept-at-host / refused, with reasons
handle = attach(model, plan.swaps, observe=plan.observed, revert=plan.revert)

loop = structures.decode_loop(model, max_len=512)      # the schedule structure
out  = loop.generate(input_ids, max_new_tokens=64)

handle.summary()["clean"]                 # did every seam actually run on the fast path
handle.detach()                           # bit-exact restoration of the original model
\end{lstlisting}
\caption{Adoption on an unmodified host, in full: the shipped recipe behind the
Qwen3-VL row of Table~\ref{tab:main}.}
\label{lst:usage}
\end{figure*}

\code{structures.attach(model, forward)} is the same flow with qualification and
activation included; \code{auto\_swaps} builds the plan and leaves the judgement to
the caller. The qualification path is what \code{attach} adds
(Figure~\ref{fig:lifecycle}):

\begin{figure*}[t]
\begin{lstlisting}[basicstyle=\ttfamily\scriptsize,mathescape=true]
function ATTACH(host, run_once, scheme, floors):
    sites  $\leftarrow$ DISCOVER(host)              # by weight shape, slot signature, host capability
    units  $\leftarrow$ GROUP(sites)                # a unit = one structure, or a negotiated producer->consumer chain
    stats  $\leftarrow$ OBSERVE(host, run_once, points(units))   # host's own forward; max within a sample,
                                          # percentile across samples; one float per point
    plan   $\leftarrow$ {}
    for unit in units:
        d $\leftarrow$ scheme.decide(unit, stats)    # bind with these values | keep host precision (recorded, with reason)
        if d.keeps_host:            record(unit, d.reason); continue
        impl $\leftarrow$ SELECT_PROVIDER(unit, d, device)   # arch / precision / shape eligibility from package metadata
        if impl is None:            record(unit, "no qualified provider"); continue
        bound $\leftarrow$ impl.bind(unit.weights, d.params) # pack weights, derive scales, preallocate buffers
        if not CONFORMS(bound, unit.reference, unit.boundary):   # L1: shape/dtype/layout/state transition
                                    refuse(unit, "conformance"); continue
        plan[unit] $\leftarrow$ bound

    treated $\leftarrow$ ASSEMBLE(host, plan)        # + schedule structure, compile, capture: the DEPLOYMENT form
    fid  $\leftarrow$ FIDELITY(treated, host, held_out,  metric = metric_of(output_kind(host)))   # L2
    t_h, t_t $\leftarrow$ PAIRED_ALTERNATING(host, treated)      # baseline re-timed each round, drift budget
    if fid < floors or t_t $\geq$ t_h:
        DETACH_ALL(); return REFUSED(reason, fid, t_h, t_t)      # nothing is left behind

    INSTALL(plan); ARM_GUARDS(plan)
    return PLAN(receipt = {fid, t_h, t_t, ledger, env_lock, provider versions, spec digests})

function GUARDED_CALL(seam, x):           # eager path only; inside a captured graph this is not re-entered
    if form(x) $\neq$ seam.qualified_form:
        seam.ledger.fallback(reason = form_mismatch(x))
        return seam.host_module(x)        # numerically exact, which is why it must be counted
    return seam.impl(x)
\end{lstlisting}
\caption{What \code{attach} adds over \code{auto\_swaps}: the qualification path.}
\label{lst:attach}
\end{figure*}

Two properties of this procedure carry most of the paper's argument. The
profitability decision is taken once, on \code{treated} --- the assembled,
compiled, captured form --- rather than per seam in eager mode, because
\S\ref{sec:study-onefamily} showed a per-family verdict does not predict the
assembled one. And \code{GUARDED\_CALL}'s fallback branch is numerically exact, so
the ledger entry it writes is the only trace it leaves.

\section{Providers, Portability, and Release Qualification}
\label{sec:release}

\paragraph{One specification, many providers.} A structure's specification is
independent of the kernels that realize it, so the same specification admits
several providers:

\begin{itemize}[leftmargin=1.3em,itemsep=0pt,topsep=2pt]
\item NVIDIA FP8 provider --- Hub package, \code{sm89} / \code{sm120} builds
\item NVIDIA NVFP4 provider --- Hub package, \code{sm120}
\item weight-only INT8 / NVFP4 providers --- decode band
\item host-precision fusion provider --- no quantization
\item \emph{future}: ROCm provider, CPU provider, GGML consumer
\end{itemize}

Hardware-specific variants are packaged and distributed through Hugging Face
Kernels; Structures selects and qualifies a compatible provider under the same
semantic specification.

\paragraph{Hardware support is not declared in the adoption layer.} Each kernel
package ships the architectures it was built for in its own metadata; the shared
loader reads that declaration and refuses a device outside it, naming the package
and both architecture strings, \emph{before} binding. The structures layer keeps no
second table. The loader interprets the CUDA architecture notation rather than
string matching: a plain cubin serves the same major compute family at or above its
minor capability, generic \code{+PTX} serves equal or higher capabilities, and an
architecture-specific \code{a} target serves only its exact capability.

\paragraph{What is invariant across architectures.} The cut topology, the
qualification semantics, the calibration discipline and the assembly mechanism.
What varies: the internal composition (which kernels, which quantization format,
which host form), the tuned configuration, and the boundary dtype. This project's
own VLA pipelines already exist in an RTX form and a Jetson-class Thor form whose
cut topology corresponds function for function while the fill differs (FP8+INT8
fused kernels versus captured torch graphs and FP16/FP4 loops).

\paragraph{Release qualification, and what distribution may do.} Performance
evidence is valid only for the cell it measured: structure name and version, host
binding and checkpoint family, provider form and package version, architecture and
device class, precision and layout, phase and shape band, runtime versions, and
calibration method. Each cell is in one of three states ---
\code{supported\_correct} (conformance and lifecycle pass, no performance claim),
\code{certified\_fast} (meets the net-win gate in that cell), \code{unknown}. The
rule that keeps this honest is that \emph{\code{unknown} is not treated as probably
fast}: distribution either refuses it or keeps the host path under an explicit
caller policy. A production import or model load does not benchmark combinations,
search configurations, or infer performance from the current machine (R5).

\paragraph{Receipts carry their environment.} Every qualification record embeds an
environment lock: the versions of the packages that affect dispatch, the Python and
CUDA versions, the device name, and a sha256 over the full installed set. A record
whose lock does not match the machine reading it is a named finding, not a silent
pass (\S\ref{sec:eval-trust}).

\section{Implementation}
\label{sec:impl}

The layer is a pure-Python subpackage of FlashRT with a one-way dependency: the
runtime and the provider export path import it, and it never imports them.

\begin{table*}[t]
\centering
\caption{Implementation size. Kernels come from published Hub packages; the layer contains no inline device code.}
\label{tab:impl}

\footnotesize
\setlength{\tabcolsep}{5pt}
\begin{tabular}{@{}L{5.6cm}L{2.6cm}L{5.4cm}@{}}
\toprule
Component & Size & Note \\
\midrule
catalog specifications & 19 & 16 region structures with references, 3 schedule families \\
catalog (yaml + references) & 1{,}742 lines & the host- and provider-independent part \\
implementations & 52 modules, 24 families & one per (structure, provider form) \\
host bindings & 27 files & region 21--29 lines; pipeline 93--131 \\
host-family adapters & 13 & 96--295 lines each \\
core (discover, autobuild, qualify, guard, swap) & 6{,}576 lines & \\
implementations $+$ adapters & 9{,}167 lines & \\
CPU contract tests & $\sim$176 & runtime contract, schemes, registry, capability \\
\bottomrule
\end{tabular}
\end{table*}

Kernels come from published Hub packages; the layer contains no inline device code,
and a missing operator is filled by publishing a kernel package rather than by
writing one here.

\section{Evaluation}
\label{sec:eval}

The evaluation answers three questions, in this order. \textbf{Q1: does adoption
pay end to end?} --- \S\ref{sec:eval-vla} and \S\ref{sec:eval-e2e}, against each
host's own eager and production forms. \textbf{Q2: does one specification survive
being moved?} --- across hosts (\S\ref{sec:eval-vla}, \S\ref{sec:eval-reuse}),
across model classes (\S\ref{sec:eval-classes}), and into runtimes that own their
own graph (\S\ref{sec:eval-serving}). \textbf{Q3: does the machinery decide
correctly when it should not bind?} --- the refusals and the fault injections of
\S\ref{sec:eval-trust}. Everything below is scoped to cells that carry a receipt;
where a cell does not, we say so rather than interpolating.

\subsection{What we evaluate, and how it is counted}
\label{sec:eval-what}

We evaluate \textbf{eleven checkpoints} across \textbf{ten host model classes}
belonging to \textbf{five independently developed model libraries}
(\code{transformers}~\cite{transformers2020}; \code{diffusers}~\cite{diffusers},
including NVIDIA's \code{cosmos-framework} package~\cite{cosmos} that vendors its
own diffusers-derived pipeline; \code{lerobot}~\cite{lerobot}; \code{openpi},
which ports the same policy independently; and NVIDIA's Isaac-GR00T stack, which
shares no integration route with the others), spanning five workload classes: vision--language--action policies, video
diffusion, world models, vision--language models, and dense and hybrid
mixture-of-experts language models. \S\ref{sec:eval-serving} adds \textbf{two
serving engines} --- vLLM and SGLang --- as hosts in their own right, each with its
own model implementation, memory planner and graph capture, bringing the host
ecosystem count to seven. Measurements span \textbf{two GPU architectures}: RTX~5090
(SM120) and Jetson AGX Thor (SM110a).

Every quantitative result marked $\star$ is linked to a machine-readable receipt
containing the workload, the environment lock, the selected provider, the
qualification outcome, and the measured performance; the mapping from a result to
its receipt file ships with the artifact. Results marked $\circ$ come from the
engineering log and are identified as such wherever they appear. Unless a row says
otherwise, measurements are on
RTX~5090 (SM120) with \code{torch~2.11.0+cu128}; the Jetson Thor cells
(\S\ref{sec:eval-serving}) are SM110a with \code{torch~2.11.0+cu130}, and further
architecture cells enter the same tables as they qualify. Every speedup asserts a
clean ledger (zero fallbacks)
and, where the host's own output is reproducible, a bit-exact null check of the
untreated arm before attaching. Two results discussed qualitatively in the text
(\S\ref{sec:study-taxonomy}, and the 27B whole-step and speculative forms) are not
in the receipt set and therefore appear in no table.

\paragraph{What this snapshot is, and is not.} These numbers describe the
structures layer at the version this paper reports, and two parts of that version
are still in flight. \emph{Kernel coverage}: the FlashRT kernel set is still being
packaged into Hub kernel packages, so a structure sometimes binds the best
\emph{published} provider rather than the best implementation that exists --- that
is packaging work in progress, not a property of the distribution substrate and
not a statement about the kernels' quality: a Hub package delivers the same
kernel our native pipeline calls, and its runtime is the same in both forms.
\emph{Structural generality}: several
regions currently qualify only the host shapes we have already bound, so a seam
that could be covered is sometimes left at host precision and counted as such.
Both are engineering-stage gaps, and together they are the honest explanation for
the remaining distance between the structural form and our own hand-written native
pipelines on the hosts where the native path is still ahead --- the distance is in
coverage, not in mechanism. As coverage completes we expect the two to converge,
with one residual difference that is architectural rather than incidental: the
native path configures kernels through raw pointers with no Python on the launch
path, so what is left at the end is launch latency, not kernel or structural
quality. Where the structural form already exceeds the native line (Qwen3-8B and
Qwen3.6-27B, \S\ref{sec:eval-e2e}) it does so because it keeps the whole loop in
one compiled and captured form, which is a composition property rather than a
kernel one.

\subsection{VLA policies: the small-batch case, end to end}
\label{sec:eval-vla}

\begin{figure*}[!t]
\centering
\begin{tikzpicture}[x=1cm,y=1cm,font=\footnotesize]
\begin{scope}[xshift=0.00cm,yshift=0.00cm]
\draw[gray!20] (0.10,0.745) -- (7.55,0.745);
\node[gray!55,font=\scriptsize,anchor=east,inner sep=1.2pt] at (0.06,0.745) {10};
\draw[gray!20] (0.10,1.490) -- (7.55,1.490);
\node[gray!55,font=\scriptsize,anchor=east,inner sep=1.2pt] at (0.06,1.490) {20};
\draw[gray!20] (0.10,2.235) -- (7.55,2.235);
\node[gray!55,font=\scriptsize,anchor=east,inner sep=1.2pt] at (0.06,2.235) {30};
\draw[gray!20] (0.10,2.980) -- (7.55,2.980);
\node[gray!55,font=\scriptsize,anchor=east,inner sep=1.2pt] at (0.06,2.980) {40};
\fill[gray!55] (0.245,0) rectangle (0.745,3.147);
\node[font=\tiny,anchor=south,inner sep=1.0pt] at (0.495,3.147) {42.24};
\fill[gray!55] (0.815,0) rectangle (1.315,3.381);
\node[font=\tiny,anchor=south,inner sep=1.0pt] at (1.065,3.381) {45.38};
\node[font=\scriptsize,anchor=north,inner sep=2pt] at (0.780,-0.08) {eager};
\fill[gray!35] (1.845,0) rectangle (2.345,2.203);
\node[font=\tiny,anchor=south,inner sep=1.0pt] at (2.095,2.203) {29.57};
\fill[gray!35] (2.415,0) rectangle (2.915,2.531);
\node[font=\tiny,anchor=south,inner sep=1.0pt] at (2.665,2.531) {33.97};
\node[font=\scriptsize\bfseries,anchor=south] at (2.380,2.791) {$1.3$--$1.4\times$};
\node[font=\scriptsize,anchor=north,inner sep=2pt] at (2.380,-0.08) {compile};
\fill[blue!34] (3.445,0) rectangle (3.945,0.971);
\node[font=\tiny\bfseries,anchor=south,inner sep=1.0pt] at (3.695,0.971) {13.04};
\fill[blue!34] (4.015,0) rectangle (4.515,1.126);
\node[font=\tiny\bfseries,anchor=south,inner sep=1.0pt] at (4.265,1.126) {15.11};
\node[font=\scriptsize\bfseries,anchor=south] at (3.980,1.386) {$3.0$--$3.2\times$};
\node[font=\scriptsize\bfseries,anchor=north,inner sep=2pt] at (3.980,-0.08) {auto};
\fill[blue!68] (5.045,0) rectangle (5.545,0.940);
\node[font=\tiny\bfseries,anchor=south,inner sep=1.0pt] at (5.295,0.940) {12.62};
\fill[blue!68] (5.615,0) rectangle (6.115,1.065);
\node[font=\tiny\bfseries,anchor=south,inner sep=1.0pt] at (5.865,1.065) {14.3};
\node[font=\scriptsize\bfseries,anchor=south] at (5.580,1.325) {$3.2$--$3.3\times$};
\node[font=\scriptsize\bfseries,anchor=north,inner sep=2pt] at (5.580,-0.08) {explicit};
\fill[red!40] (6.645,0) rectangle (7.145,0.773);
\node[font=\tiny\bfseries,anchor=south,inner sep=1.0pt] at (6.895,0.773) {10.37};
\fill[red!40] (7.215,0) rectangle (7.715,0.968);
\node[font=\tiny\bfseries,anchor=south,inner sep=1.0pt] at (7.465,0.968) {13};
\node[font=\scriptsize\bfseries,anchor=south] at (7.180,1.228) {$3.5$--$4.1\times$};
\node[font=\scriptsize\bfseries,anchor=north,inner sep=2pt] at (7.180,-0.08) {native};
\draw[gray!65] (0.10,0) -- (7.55,0);
\node[font=\footnotesize\bfseries,anchor=south] at (3.8,4.00) {GR00T N1.7 $\cdot$ RTX 5090 \;\scriptsize(1, 2 cameras)};
\node[gray!70,font=\scriptsize,rotate=90] at (-0.30,1.69) {ms};
\end{scope}
\begin{scope}[xshift=8.60cm,yshift=0.00cm]
\draw[gray!20] (0.10,0.774) -- (7.55,0.774);
\node[gray!55,font=\scriptsize,anchor=east,inner sep=1.2pt] at (0.06,0.774) {30};
\draw[gray!20] (0.10,1.548) -- (7.55,1.548);
\node[gray!55,font=\scriptsize,anchor=east,inner sep=1.2pt] at (0.06,1.548) {60};
\draw[gray!20] (0.10,2.322) -- (7.55,2.322);
\node[gray!55,font=\scriptsize,anchor=east,inner sep=1.2pt] at (0.06,2.322) {90};
\draw[gray!20] (0.10,3.096) -- (7.55,3.096);
\node[gray!55,font=\scriptsize,anchor=east,inner sep=1.2pt] at (0.06,3.096) {120};
\fill[gray!55] (0.245,0) rectangle (0.745,2.975);
\node[font=\tiny,anchor=south,inner sep=1.0pt] at (0.495,2.975) {115.31};
\fill[gray!55] (0.815,0) rectangle (1.315,3.382);
\node[font=\tiny,anchor=south,inner sep=1.0pt] at (1.065,3.382) {131.09};
\node[font=\scriptsize,anchor=north,inner sep=2pt] at (0.780,-0.08) {eager};
\fill[gray!35] (1.845,0) rectangle (2.345,2.720);
\node[font=\tiny,anchor=south,inner sep=1.0pt] at (2.095,2.720) {105.42};
\fill[gray!35] (2.415,0) rectangle (2.915,3.026);
\node[font=\tiny,anchor=south,inner sep=1.0pt] at (2.665,3.026) {117.29};
\node[font=\scriptsize\bfseries,anchor=south] at (2.380,3.286) {$1.09\times$};
\node[font=\scriptsize,anchor=north,inner sep=2pt] at (2.380,-0.08) {compile};
\fill[blue!34] (3.445,0) rectangle (3.945,0.713);
\node[font=\tiny\bfseries,anchor=south,inner sep=1.0pt] at (3.695,0.713) {27.63};
\fill[blue!34] (4.015,0) rectangle (4.515,0.900);
\node[font=\tiny\bfseries,anchor=south,inner sep=1.0pt] at (4.265,0.900) {34.9};
\node[font=\scriptsize\bfseries,anchor=south] at (3.980,1.160) {$3.8$--$4.2\times$};
\node[font=\scriptsize\bfseries,anchor=north,inner sep=2pt] at (3.980,-0.08) {auto};
\fill[blue!68] (5.045,0) rectangle (5.545,0.708);
\node[font=\tiny\bfseries,anchor=south,inner sep=1.0pt] at (5.295,0.708) {27.44};
\fill[blue!68] (5.615,0) rectangle (6.115,0.873);
\node[font=\tiny\bfseries,anchor=south,inner sep=1.0pt] at (5.865,0.873) {33.82};
\node[font=\scriptsize\bfseries,anchor=south] at (5.580,1.133) {$3.9$--$4.2\times$};
\node[font=\scriptsize\bfseries,anchor=north,inner sep=2pt] at (5.580,-0.08) {explicit};
\fill[red!40] (6.645,0) rectangle (7.145,0.611);
\node[font=\tiny\bfseries,anchor=south,inner sep=1.0pt] at (6.895,0.611) {23.7};
\fill[red!40] (7.215,0) rectangle (7.715,0.771);
\node[font=\tiny\bfseries,anchor=south,inner sep=1.0pt] at (7.465,0.771) {29.9};
\node[font=\scriptsize\bfseries,anchor=south] at (7.180,1.031) {$4.4$--$4.9\times$};
\node[font=\scriptsize\bfseries,anchor=north,inner sep=2pt] at (7.180,-0.08) {native};
\draw[gray!65] (0.10,0) -- (7.55,0);
\node[font=\footnotesize\bfseries,anchor=south] at (3.8,4.00) {GR00T N1.7 $\cdot$ Jetson Thor \;\scriptsize(1, 2 cameras)};
\node[gray!70,font=\scriptsize,rotate=90] at (-0.30,1.69) {ms};
\end{scope}
\begin{scope}[xshift=0.00cm,yshift=-5.40cm]
\draw[gray!20] (0.10,0.795) -- (7.55,0.795);
\node[gray!55,font=\scriptsize,anchor=east,inner sep=1.2pt] at (0.06,0.795) {30};
\draw[gray!20] (0.10,1.590) -- (7.55,1.590);
\node[gray!55,font=\scriptsize,anchor=east,inner sep=1.2pt] at (0.06,1.590) {60};
\draw[gray!20] (0.10,2.385) -- (7.55,2.385);
\node[gray!55,font=\scriptsize,anchor=east,inner sep=1.2pt] at (0.06,2.385) {90};
\draw[gray!20] (0.10,3.180) -- (7.55,3.180);
\node[gray!55,font=\scriptsize,anchor=east,inner sep=1.2pt] at (0.06,3.180) {120};
\fill[gray!55] (0.245,0) rectangle (0.745,2.817);
\node[font=\tiny,anchor=south,inner sep=1.0pt] at (0.495,2.817) {106.32};
\fill[gray!55] (0.815,0) rectangle (1.315,3.385);
\node[font=\tiny,anchor=south,inner sep=1.0pt] at (1.065,3.385) {127.75};
\node[font=\scriptsize,anchor=north,inner sep=2pt] at (0.780,-0.08) {eager};
\fill[gray!35] (1.845,0) rectangle (2.345,1.540);
\node[font=\tiny,anchor=south,inner sep=1.0pt] at (2.095,1.540) {58.12};
\fill[gray!35] (2.415,0) rectangle (2.915,1.989);
\node[font=\tiny,anchor=south,inner sep=1.0pt] at (2.665,1.989) {75.05};
\node[font=\scriptsize\bfseries,anchor=south] at (2.380,2.249) {$1.7$--$1.8\times$};
\node[font=\scriptsize,anchor=north,inner sep=2pt] at (2.380,-0.08) {compile};
\fill[blue!34] (3.445,0) rectangle (3.945,0.745);
\node[font=\tiny\bfseries,anchor=south,inner sep=1.0pt] at (3.695,0.745) {28.1};
\fill[blue!34] (4.015,0) rectangle (4.515,0.887);
\node[font=\tiny\bfseries,anchor=south,inner sep=1.0pt] at (4.265,0.887) {33.46};
\node[font=\scriptsize\bfseries,anchor=south] at (3.980,1.147) {$3.78\times$};
\node[font=\scriptsize\bfseries,anchor=north,inner sep=2pt] at (3.980,-0.08) {auto};
\fill[blue!68] (5.045,0) rectangle (5.545,0.743);
\node[font=\tiny\bfseries,anchor=south,inner sep=1.0pt] at (5.295,0.743) {28.02};
\fill[blue!68] (5.615,0) rectangle (6.115,0.887);
\node[font=\tiny\bfseries,anchor=south,inner sep=1.0pt] at (5.865,0.887) {33.47};
\node[font=\scriptsize\bfseries,anchor=south] at (5.580,1.147) {$3.79\times$};
\node[font=\scriptsize\bfseries,anchor=north,inner sep=2pt] at (5.580,-0.08) {explicit};
\fill[red!40] (6.645,0) rectangle (7.145,0.466);
\node[font=\tiny\bfseries,anchor=south,inner sep=1.0pt] at (6.895,0.466) {17.58};
\fill[red!40] (7.215,0) rectangle (7.715,0.530);
\node[font=\tiny\bfseries,anchor=south,inner sep=1.0pt] at (7.465,0.530) {20};
\node[font=\scriptsize\bfseries,anchor=south] at (7.180,0.790) {$6.0$--$6.4\times$};
\node[font=\scriptsize\bfseries,anchor=north,inner sep=2pt] at (7.180,-0.08) {native};
\draw[gray!65] (0.10,0) -- (7.55,0);
\node[font=\footnotesize\bfseries,anchor=south] at (3.8,4.01) {$\pi_{0.5}$ $\cdot$ RTX 5090 \;\scriptsize(2, 3 cameras)};
\node[gray!70,font=\scriptsize,rotate=90] at (-0.30,1.69) {ms};
\end{scope}
\begin{scope}[xshift=8.60cm,yshift=-5.40cm]
\draw[gray!20] (0.10,0.815) -- (7.55,0.815);
\node[gray!55,font=\scriptsize,anchor=east,inner sep=1.2pt] at (0.06,0.815) {100};
\draw[gray!20] (0.10,1.630) -- (7.55,1.630);
\node[gray!55,font=\scriptsize,anchor=east,inner sep=1.2pt] at (0.06,1.630) {200};
\draw[gray!20] (0.10,2.445) -- (7.55,2.445);
\node[gray!55,font=\scriptsize,anchor=east,inner sep=1.2pt] at (0.06,2.445) {300};
\draw[gray!20] (0.10,3.260) -- (7.55,3.260);
\node[gray!55,font=\scriptsize,anchor=east,inner sep=1.2pt] at (0.06,3.260) {400};
\fill[gray!55] (0.245,0) rectangle (0.745,2.711);
\node[font=\tiny,anchor=south,inner sep=1.0pt] at (0.495,2.711) {332.63};
\fill[gray!55] (0.815,0) rectangle (1.315,3.395);
\node[font=\tiny,anchor=south,inner sep=1.0pt] at (1.065,3.395) {416.51};
\node[font=\scriptsize,anchor=north,inner sep=2pt] at (0.780,-0.08) {eager};
\fill[gray!35] (1.845,0) rectangle (2.345,1.869);
\node[font=\tiny,anchor=south,inner sep=1.0pt] at (2.095,1.869) {229.37};
\fill[gray!35] (2.415,0) rectangle (2.915,2.392);
\node[font=\tiny,anchor=south,inner sep=1.0pt] at (2.665,2.392) {293.55};
\node[font=\scriptsize\bfseries,anchor=south] at (2.380,2.652) {$1.42\times$};
\node[font=\scriptsize,anchor=north,inner sep=2pt] at (2.380,-0.08) {compile};
\fill[blue!34] (3.445,0) rectangle (3.945,0.308);
\node[font=\tiny\bfseries,anchor=south,inner sep=1.0pt] at (3.695,0.308) {37.85};
\fill[blue!34] (4.015,0) rectangle (4.515,0.384);
\node[font=\tiny\bfseries,anchor=south,inner sep=1.0pt] at (4.265,0.384) {47.15};
\node[font=\scriptsize\bfseries,anchor=south] at (3.980,0.644) {$8.79\times$};
\node[font=\scriptsize\bfseries,anchor=north,inner sep=2pt] at (3.980,-0.08) {auto};
\fill[blue!68] (5.045,0) rectangle (5.545,0.317);
\node[font=\tiny\bfseries,anchor=south,inner sep=1.0pt] at (5.295,0.317) {38.84};
\fill[blue!68] (5.615,0) rectangle (6.115,0.385);
\node[font=\tiny\bfseries,anchor=south,inner sep=1.0pt] at (5.865,0.385) {47.26};
\node[font=\scriptsize\bfseries,anchor=south] at (5.580,0.645) {$8.6$--$8.8\times$};
\node[font=\scriptsize\bfseries,anchor=north,inner sep=2pt] at (5.580,-0.08) {explicit};
\fill[red!40] (6.645,0) rectangle (7.145,0.221);
\node[font=\tiny\bfseries,anchor=south,inner sep=1.0pt] at (6.895,0.221) {27.17};
\fill[red!40] (7.215,0) rectangle (7.715,0.259);
\node[font=\tiny\bfseries,anchor=south,inner sep=1.0pt] at (7.465,0.259) {31.74};
\node[font=\scriptsize\bfseries,anchor=south] at (7.180,0.519) {$12.2$--$13.1\times$};
\node[font=\scriptsize\bfseries,anchor=north,inner sep=2pt] at (7.180,-0.08) {native};
\draw[gray!65] (0.10,0) -- (7.55,0);
\node[font=\footnotesize\bfseries,anchor=south] at (3.8,4.01) {$\pi_{0.5}$ $\cdot$ Jetson Thor \;\scriptsize(2, 3 cameras)};
\node[gray!70,font=\scriptsize,rotate=90] at (-0.30,1.70) {ms};
\end{scope}
\end{tikzpicture}
\vspace{2pt}
\begin{tikzpicture}[x=1cm,y=1cm,font=\scriptsize]
\foreach \i/\col/\lab in {0/{gray!55}/{host eager}, 1/{gray!35}/{\code{torch.compile}},
  2/{blue!34}/{$+$ structures (\code{auto\_swaps})},
  3/{blue!68}/{explicit recipe}, 4/{red!40}/{FlashRT native}}{
  \fill[\col] (\i*2.72,0) rectangle (\i*2.72+0.26,0.16);
  \node[anchor=west,font=\scriptsize] at (\i*2.72+0.32,0.08) {\lab};}
\end{tikzpicture}
\caption{\textbf{Each policy on each device, arm by arm.} Bars are milliseconds
per step (model side); the number on a bar is that measurement and the bold figure
above a group is its speedup over the eager arm of the same camera count. Within a
group the bars are the camera counts named in the panel title, left to right. The
first two groups are what the host reaches without us; the graph-capture column is
in the tables and left out here to keep the panels readable. The
last group is the FlashRT native pipeline, an upper reference rather than a
product of this layer. Absolutes and
parity are Tables~\ref{tab:vla-groot} and~\ref{tab:vla-pi05}. The comparison that
carries the argument is between panels: the same composition step is worth
$3.0$--$3.4\times$ on the desktop GPU and $3.8$--$4.2\times$ on the edge module
for GR00T, and $3.8$--$4.0\times$ against $8.5$--$8.8\times$ for $\pi_{0.5}$.}
\label{fig:vla-ratio}
\end{figure*}
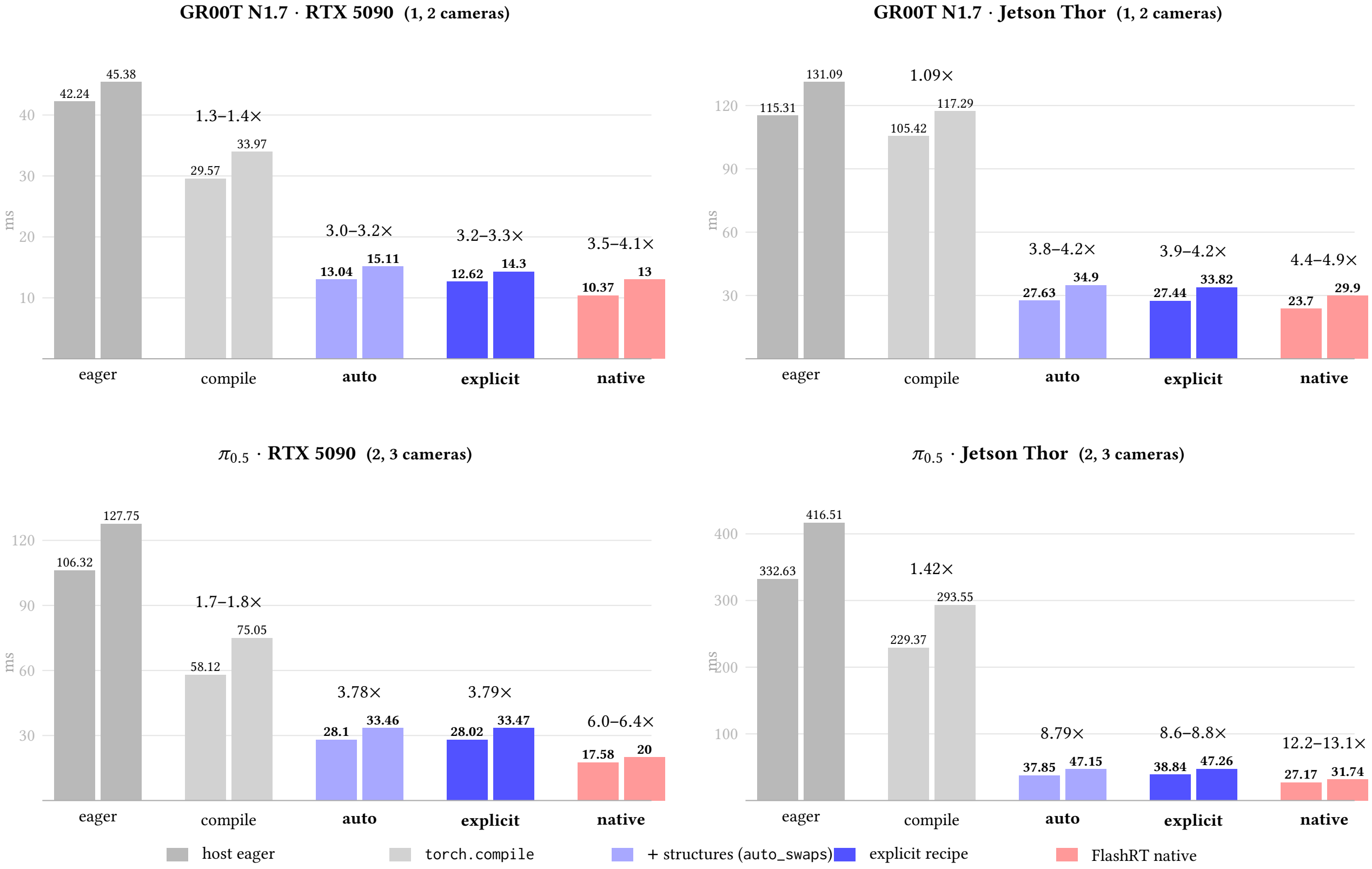

A robot policy is the sharpest version of this paper's problem. Its batch is one
chunk fixed by the robot, its step is a short chain of small operations across a
vision tower, a language trunk and a denoise loop, and it must run on whatever
compute the machine carries. Nothing amortizes: every launch, every boundary
conversion and every intermediate written to HBM is paid once per control step. We
therefore measure two policies --- GR00T~N1.7 and $\pi_{0.5}$ --- on a desktop
RTX~5090 and on a Jetson AGX Thor, in the host implementations their authors
ship, at every camera count those hosts support, and at three levels of control:
the automatic path, one explicit recipe per policy, and our own hand-written
native pipeline. Tables~\ref{tab:vla-groot} and~\ref{tab:vla-pi05} are the matrix;
Figure~\ref{fig:vla-ratio} draws it, one panel per policy and device.

\begin{table*}[!t]
\centering
\caption{\textbf{GR00T~N1.7.} Milliseconds per step, model side (after
preprocessing), medians, all columns measured in the same box and environment.
\emph{eager} is plain PyTorch; \emph{compile} is \code{torch.compile}
max-autotune over the whole model; \emph{stock graph} is that compiled form
captured as one CUDA graph --- the production form a deployment would otherwise
run; \emph{ours} is the same captured form with structures attached. FlashRT
native is our hand-written pipeline, quoted as graph-replay p50, and is an upper
reference rather than a product of this layer. $\star$ marks the vendor-aligned
protocol (LIBERO checkpoint, 1 camera, 4 denoise steps). ``Alt.\ precision'' is
the same explicit recipe resolved to a different precision on that device --- the
lever this section argues is a property of the hardware rather than of the model
--- and $\times$eager follows the fastest of our arms. 2~cam is the DROID
embodiment contract; 1~cam is a latency configuration. Captured parity
$0.9922$--$0.9999$.}
\label{tab:vla-groot}
\footnotesize
\setlength{\tabcolsep}{5pt}
\begin{tabular}{@{}L{3.35cm}rrrrrl@{\hskip 8pt}r@{\hskip 8pt}r@{}}
\toprule
 & \multicolumn{3}{c}{host baselines} & \multicolumn{3}{c}{ours} & FlashRT & \\
\cmidrule(lr){2-4}\cmidrule(lr){5-7}
Device $\times$ host & eager & compile & stock graph & auto & explicit & alt.\ precision & native & $\times$eager \\
\midrule
\multicolumn{9}{@{}l@{}}{\emph{1 camera}}\\
5090 $\times$ Isaac-GR00T & 42.24 & 29.57 & 19.17 & 13.04 & \textbf{12.62} & --- & 10.37 & $3.35\times$ \\
5090 $\times$ LeRobot & 38.29 & 28.89 & --- & 13.07 & \textbf{11.65} & --- & --- & $3.29\times$ \\
5090 $\times$ LIBERO$^{\star}$ & 39.44 & 31.16 & 16.15 & \textbf{10.63} & --- & --- & --- & $3.71\times$ \\
Thor $\times$ Isaac-GR00T & 115.31 & 105.42 & 59.0 & 27.63 & \textbf{27.44} & FP8 36.8 & 23.7 & $4.20\times$ \\
Thor $\times$ LIBERO$^{\star}$ & 111.30 & 104.09 & 55.70 & \textbf{27.28} & --- & --- & --- & $4.08\times$ \\
\addlinespace[3pt]
\multicolumn{9}{@{}l@{}}{\emph{2 cameras}}\\
5090 $\times$ Isaac-GR00T & 45.38 & 33.97 & 23.25 & 15.11 & \textbf{14.30} & --- & 13.0 & $3.17\times$ \\
5090 $\times$ LeRobot & 41.36 & 34.44 & 23.14 & 15.02 & \textbf{14.26} & --- & --- & $2.90\times$ \\
5090 $\times$ LIBERO & 40.97 & 29.31 & 18.31 & \textbf{12.18} & --- & --- & --- & $3.36\times$ \\
Thor $\times$ Isaac-GR00T & 131.09 & 117.29 & 67.3 & 34.90 & \textbf{33.82} & FP8 50.2 & 29.9 & $3.88\times$ \\
\bottomrule
\end{tabular}
\end{table*}

\begin{table*}[!t]
\centering
\caption{\textbf{$\pi_{0.5}$} in the LeRobot host. Milliseconds per step, model
side, same column definitions as Table~\ref{tab:vla-groot}. The Thor 2-camera
automatic cell drifts $\pm 4$~ms across processes and is given as its measured
range. Captured parity $0.993$--$0.9999$. Views scale linearly: $+5.6$~ms per
camera on the 5090, $+7.7$ on Thor.}
\label{tab:vla-pi05}
\footnotesize
\setlength{\tabcolsep}{5pt}
\begin{tabular}{@{}L{3.35cm}rrrrrl@{\hskip 8pt}r@{\hskip 8pt}r@{}}
\toprule
 & \multicolumn{3}{c}{host baselines} & \multicolumn{3}{c}{ours} & FlashRT & \\
\cmidrule(lr){2-4}\cmidrule(lr){5-7}
Device $\times$ cameras & eager & compile & stock graph & auto & explicit & alt.\ precision & native & $\times$eager \\
\midrule
RTX 5090 $\times$ 1 & 89.78 & 42.49 & 31.95 & \textbf{22.32} & --- & --- & 14.48 & $4.02\times$ \\
RTX 5090 $\times$ 2 & 106.32 & 58.12 & 42.74 & \textbf{28.10} & 28.02 & --- & 17.58 & $3.79\times$ \\
RTX 5090 $\times$ 3 & 127.75 & 75.05 & 52.02 & \textbf{33.46} & 33.47 & --- & 20.00 & $3.82\times$ \\
\addlinespace[2pt]
Jetson Thor $\times$ 1 & 272.05 & 173.12 & 123.44 & 31.78 & \textbf{31.96} & --- & 23.01 & $8.51\times$ \\
Jetson Thor $\times$ 2 & 332.63 & 229.37 & 134.63 & 36.6--39.1 & \textbf{38.84} & FP8 44.0 & 27.17 & $8.56\times$ \\
Jetson Thor $\times$ 3 & 416.51 & 293.55 & 156.06 & 47.15 & \textbf{47.26} & --- & 31.74 & $8.81\times$ \\
\bottomrule
\end{tabular}
\end{table*}

\paragraph{The edge is where composition matters most, and the numbers say so.}
The same structures, on the same policy, at the same camera count, are worth
$1.47$--$1.63\times$ on the 5090 and $1.94$--$2.15\times$ on Thor --- against each
device's own stock captured graph, so the compiler and the graph are already held
constant in both. The gap is not a Thor-specific kernel. A control step is a long
chain of small regions, and each seam between two of them is a tensor that must be
written and re-read; the cost of that traffic is set by memory bandwidth, which is
the resource an edge module has least of. Keeping a region's dataflow intact
therefore buys more where bandwidth is scarcer, which is precisely the deployment
target of this class of model. This is the same mechanism as
\S\ref{sec:study-budget} seen from the other end: there we removed the traffic
between correctly-bound kernels and watched $8.84$~ms disappear; here the device
that pays most for that traffic returns the largest multiple.

\paragraph{One code path, two devices, two different plans --- because the
hardware disagrees about precision.} Bandwidth, arithmetic throughput and the
cost of low precision differ between the two devices, so the profitable
quantization strategy differs with them: on Thor the FP4 chain is the form that
pays ($29.9$~ms against $50.2$ for the FP8 form of the same policy, a $1.68\times$
decision made by precision alone), while on the 5090 the same policy settles on
FP8 seats. The composition differs too: the projection family's speed gate admits
$124$ \code{linear\_proj} regions on the 5090 and $4$ on Thor. A deployment that
expressed this as code would be maintaining a matrix of (kernel $\times$
precision $\times$ device $\times$ structure variant). It is expressed instead as
two collaborating registries: Hugging Face Kernels holds the hardware variants of
each kernel behind one package name, and a structure holds the precision schemes
and implementation variants behind one specification. What the deployment writes
is one recipe file per policy; it runs unchanged on both devices, and each device
resolves it to its own plan because the gates are measurements taken there.

\paragraph{The host is not part of the interface either.} GR00T runs in NVIDIA's
Isaac-GR00T stack and in its LeRobot port; $\pi_{0.5}$ runs in LeRobot and in
OpenPI. Across the two GR00T hosts the automatic path lands within $0.09$~ms and
the explicit recipe within $0.04$~ms of itself, with seat counts matching one for
one --- the same structures find the same regions in two independently written
implementations of the same policy. On OpenPI, a host this project had never
attached to before, one call takes the step from $48.49$ to $30.95$~ms
($1.57\times$) at graph \code{cos}~$0.99988$. Generality across hosts is what
\S\ref{sec:eval-reuse} counts in structures; this is what it is worth in
milliseconds.

Two of these three axes --- device and host --- are also what
\S\ref{sec:eval-serving} tests next, in the hardest place available: inside
serving engines that own their own scheduler and their own captured graph.

\paragraph{What the same catalog does for a model nobody worked on.} The
structures in this paper were built while adapting a small set of representative
models: mostly GR00T and $\pi_{0.5}$, plus Qwen3, Qwen3-VL and Qwen3.6 on the
language side. Two of the hosts in Table~\ref{tab:main} received \emph{no work at
all} --- no new structure, no new implementation, no binding written for them ---
and are reported exactly as the automatic path left them. SmolVLA, whose
architecture the catalog was not designed around, runs its tick at
$87.1 \rightarrow 28.8$~ms ($3.03\times$) and its replan step at $12.5$~ms
($6.97\times$) at \code{cos}~$0.999995$; Cosmos3, a 15.2B world model, runs ten
denoise steps at $6.44 \rightarrow 4.22$~s ($1.53\times$) at \code{cos}~$0.99996$.
Neither number is the best this layer could reach on those models --- they are
what a model gets for free once the structures exist, which is the property that
makes the adoption unit worth standardizing.

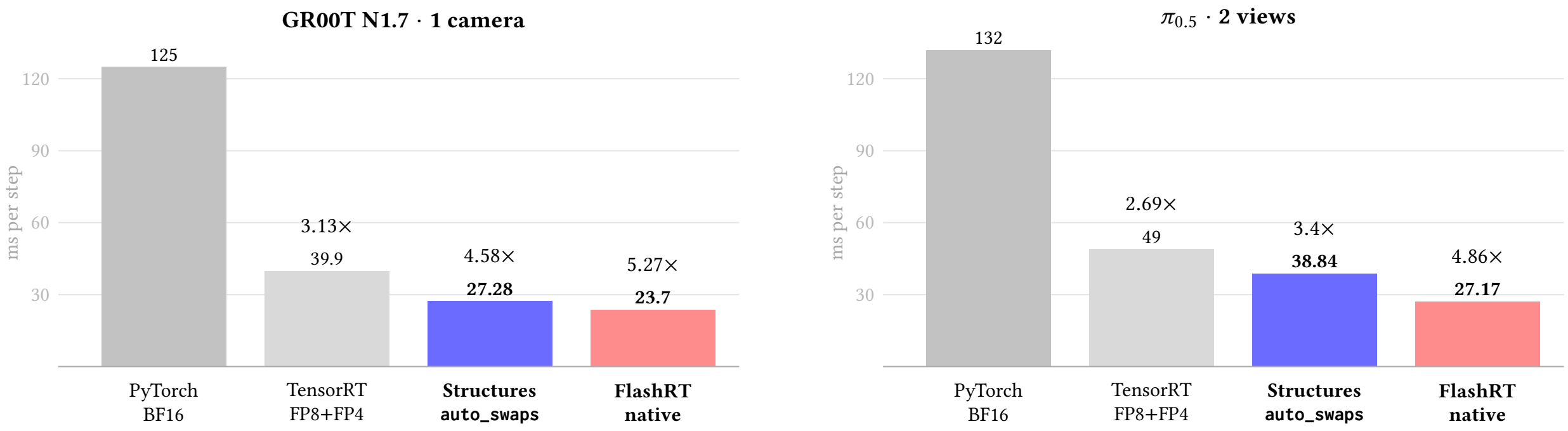
\begin{figure*}[!t]
\centering
\begin{tikzpicture}[x=1cm,y=1cm,font=\footnotesize]
\def\sc{0.0250}
\foreach \xs/\title/\a/\b/\c/\d in {%
  0/{GR00T N1.7 $\cdot$ 1 camera}/125/39.9/27.28/23.7,
  8.60/{$\pi_{0.5}$ $\cdot$ 2 views}/132/49/38.84/27.17}{
\begin{scope}[xshift=\xs cm]
  \foreach \g in {30,60,90,120}{
    \draw[gray!20] (0.10,\g*\sc) -- (7.20,\g*\sc);
    \node[gray!55,font=\scriptsize,anchor=east,inner sep=1.2pt] at (0.06,\g*\sc) {\g};}
  \fill[gray!48] (0.55,0)  rectangle (1.85,\a*\sc);
  \fill[gray!30] (2.25,0)  rectangle (3.55,\b*\sc);
  \fill[blue!58] (3.95,0)  rectangle (5.25,\c*\sc);
  \fill[red!45]  (5.65,0)  rectangle (6.95,\d*\sc);
  \node[font=\scriptsize,anchor=south,inner sep=1.5pt] at (1.20,\a*\sc) {\a};
  \node[font=\scriptsize,anchor=south,inner sep=1.5pt] at (2.90,\b*\sc) {\b};
  \node[font=\scriptsize\bfseries,anchor=south,inner sep=1.5pt] at (4.60,\c*\sc) {\c};
  \node[font=\scriptsize\bfseries,anchor=south,inner sep=1.5pt] at (6.30,\d*\sc) {\d};
  \node[font=\scriptsize\bfseries,anchor=south,inner sep=1.5pt] at (2.90,\b*\sc+0.34) {$\pgfmathparse{\a/\b}\pgfmathprintnumber[fixed,precision=2]{\pgfmathresult}\times$};
  \node[font=\scriptsize\bfseries,anchor=south,inner sep=1.5pt] at (4.60,\c*\sc+0.34) {$\pgfmathparse{\a/\c}\pgfmathprintnumber[fixed,precision=2]{\pgfmathresult}\times$};
  \node[font=\scriptsize\bfseries,anchor=south,inner sep=1.5pt] at (6.30,\d*\sc+0.34) {$\pgfmathparse{\a/\d}\pgfmathprintnumber[fixed,precision=2]{\pgfmathresult}\times$};
  \node[font=\scriptsize,anchor=north,align=center,inner sep=3pt] at (1.20,-0.06) {PyTorch\\ BF16};
  \node[font=\scriptsize,anchor=north,align=center,inner sep=3pt] at (2.90,-0.06) {TensorRT\\ FP8$+$FP4};
  \node[font=\scriptsize\bfseries,anchor=north,align=center,inner sep=3pt] at (4.60,-0.06) {Structures\\ \code{auto\_swaps}};
  \node[font=\scriptsize\bfseries,anchor=north,align=center,inner sep=3pt] at (6.30,-0.06) {FlashRT\\ native};
  \draw[gray!65] (0.10,0) -- (7.20,0);
  \node[font=\footnotesize\bfseries,anchor=south] at (3.7,3.42) {\title};
  \node[gray!70,font=\scriptsize,rotate=90] at (-0.36,1.6) {ms per step};
\end{scope}}
\end{tikzpicture}
\caption{\textbf{Against NVIDIA TensorRT on Jetson AGX~Thor.} The same two robot
policies on the same module (MAXN power mode), each stack at its own best
published or measured configuration, with speedups over the PyTorch~BF16 arm.
TensorRT figures are NVIDIA's published deployment
path~\cite{jetsonlab_groot,jetsonlab_openpi}; the last two bars are this work ---
one \code{auto\_swaps} call on the unmodified PyTorch host, and the FlashRT native
pipeline. The structural form reaches $27.28$ and $38.84$~ms without any
ahead-of-time compilation, and the native pipeline $23.7$ and $27.17$.
\emph{This is not a verdict on TensorRT}: it is a compiler with its own structural
optimizations, the same composition arguments apply to it, and a TensorRT provider
is a direction we intend to explore --- this paper reports the PyTorch form only.}
\label{fig:vendor}
\end{figure*}

\paragraph{An ecosystem reference point, to close.} Figure~\ref{fig:vendor} places
this work beside the deployment path a hardware vendor publishes for the same two
policies on the same module, matched precision by precision. At FP8 the structural
form is $36.8$ against $44$~ms on GR00T and $44.0$ against $54$ on $\pi_{0.5}$; at
4-bit it is $27.3$ against $40$ and $38.8$ against $49$; the native pipeline is
$23.7$ and $27.2$. The point is not the margin. It is that a composition step
expressed in Python, attached to an unmodified host, with kernels fetched from a
public hub, lands in the same regime as a dedicated ahead-of-time compilation
stack --- on the workload class where small-batch structure matters most.

\subsection{End-to-end results}
\label{sec:eval-e2e}

Table~\ref{tab:main} reports one row per host, each against the strongest baseline
we can reproduce for that host --- its production form where it has one, its eager
form where that is what it ships.

\begin{table*}[!t]
\centering
\caption{End-to-end results. Every host is reported against \emph{its own} eager
form and, where the deployment has one, its compiled/captured production form.
Language hosts report \textbf{decode throughput}; prefill is never amortized into
it and is reported separately in the text. \emph{OOM} means \emph{this host} cannot
execute this checkpoint on a 32~GB device, so its runnable baseline is the adopted
host (\S\ref{sec:eval-enable}); the claim is scoped to the named host --- vLLM
serves the same 27B checkpoint at $58.6$~tok/s, which is the third-party baseline
that row should be read against (\S\ref{sec:eval-serving}). ``Prod.\ baseline'' is the
production form the deployment would otherwise use --- \code{torch.compile} and/or
a captured graph, and for the \emph{OOM} rows the adopted host under its own
\code{generate} loop. Eager throughput for the two 8B-class rows is derived from
the receipt's paired arm. The current Wan2.2 form is a W4 band packaged as one
whole-graph ahead-of-time artefact, so it has no separate compiled arm --- the
treated form \emph{is} the compiled form; the earlier FP8 chain, which has both
arms, is kept beneath it. The two VLA policy rows are the automatic arm at
the embodiment-contract camera count; Tables~\ref{tab:vla-groot}
and~\ref{tab:vla-pi05} carry every other cell. $\star$ = machine receipt; $\circ$ =
engineering log.}
\label{tab:main}
\footnotesize
\setlength{\tabcolsep}{4pt}
\begin{tabular}{@{}L{2.55cm}L{2.35cm}L{1.5cm}L{1.65cm}L{1.6cm}r@{\hskip 5pt}r@{\hskip 6pt}L{1.75cm}@{}}
\toprule
Host & Metric & Eager & Prod.\ baseline & Ours & \multicolumn{1}{c}{$\times$eager} & \multicolumn{1}{c}{$\times$prod.} & Fidelity \\
\midrule
\multicolumn{8}{@{}l@{}}{\emph{\textbf{lerobot}} (VLA policies)}\\
$\pi_{0.5}$ (2 cameras) & action chunk, ms & 106.3$^{\star}$ & 42.7$^{\star}$ & 28.1$^{\star}$ & $3.78\times$ & $1.52\times$ & cos 0.9938 \\
SmolVLA & tick, ms & 87.1$^{\star}$ & --- & 28.8$^{\star}$ & $3.03\times$ & --- & cos 0.999995 \\
\quad replan step & ms & 87.1$^{\star}$ & --- & 12.5$^{\star}$ & $6.97\times$ & --- & cos 0.999995 \\
\midrule
\multicolumn{8}{@{}l@{}}{\emph{\textbf{openpi}} (the same policy in a second, independently written host)}\\
$\pi_{0.5}$ (2 cameras) & action chunk, ms & --- & 48.5$^{\star}$ & 31.0$^{\star}$ & --- & $1.57\times$ & cos 0.99988 \\
\midrule
\multicolumn{8}{@{}l@{}}{\emph{\textbf{Isaac-GR00T}} (VLA policies, NVIDIA's own stack)}\\
GR00T N1.6 & forward, ms & 41.0$^{\star}$ & 18.6$^{\star}$ & 12.4$^{\star}$ & $3.31\times$ & $1.50\times$ & cos 0.99966 \\
GR00T N1.7 (2 cameras) & forward, ms & 45.4$^{\star}$ & 23.3$^{\star}$ & 15.1$^{\star}$ & $3.00\times$ & $1.54\times$ & cos 0.99965 \\
\midrule
\multicolumn{8}{@{}l@{}}{\emph{\textbf{diffusers} / \textbf{cosmos-framework}} (video diffusion, world model)}\\
Wan2.2 TI2V-5B~\cite{wan22} & ms / call & 161.3$^{\circ}$ & --- & 44.4$^{\circ}$ & $3.63\times$ & --- & step 0.9983$^{\circ}$ \\
\quad $+$ SageAttention2 & ms / call & 161.3$^{\circ}$ & --- & 42.4$^{\circ}$ & $3.82\times$ & --- & step 0.9983$^{\circ}$ \\
\quad earlier FP8 form & 20 steps, s & 6.58$^{\star}$ & 5.33$^{\star}$ & 2.97$^{\star}$ & $2.22\times$ & $1.80\times$ & step 0.9983 \\
Cosmos3 15.2B~\cite{cosmos} & 10 steps, s & 6.44$^{\star}$ & --- & 4.22$^{\star}$ & $1.53\times$ & --- & cos 0.99996 \\
\midrule
\multicolumn{8}{@{}l@{}}{\emph{\textbf{transformers}} (LLM / VLM / hybrid MoE) --- \emph{decode throughput, tok/s}}\\
Qwen3-8B~\cite{qwen3} & decode & 66.1$^{\star}$ & --- & 171.9$^{\star}$ & $2.60\times$ & --- & tf 1.0 \\
Qwen3-VL-8B & decode & 112.8$^{\star}$ & --- & 288.3$^{\star}$ & $2.56\times$ & --- & tf 1.0 \\
Qwen3.6-27B & decode & \emph{OOM} & 25.5$^{\star}$ & 74.6$^{\circ}$ & --- & $2.93\times$ & same-token 1.0 \\
\quad $+$ MTP, $K{=}6$ & decode & \emph{OOM} & 25.5$^{\star}$ & 156.6$^{\circ}$ & --- & $6.15\times$ & token-identical \\
Qwen3.6-35B-A3B & decode & \emph{OOM} & 53.5$^{\star}$ & 190.8$^{\star}$ & --- & $3.56\times$ & tf 0.979 \\
\quad $+$ MTP, $K{=}4$ & decode & \emph{OOM} & 53.5$^{\star}$ & 256.5$^{\star}$ & --- & $4.79\times$ & token-identical \\
Nex-N2-mini & decode & --- & 54.5$^{\star}$ & 190.8$^{\star}$ & --- & $3.50\times$ & tf 0.957 \\
\bottomrule
\end{tabular}
\end{table*}

Four observations.

\emph{The eager column is the honest starting point, and the compiled column is
the honest comparison.} On the two GR00T rows the production form is already a
single captured CUDA graph of the whole host forward, so $1.41$--$1.50\times$ is
what region structures add \emph{after} the schedule lever has been taken; on the
earlier Wan2.2 form the compiler alone takes $6.58$~s to $5.33$~s and the
structural chain takes it to $2.97$~s. Reporting only against eager would have
flattered every row; the $\times$prod.\ column is the number a deployment actually
feels. The current Wan2.2 form makes the same point from the other side: once the
W4 band and the whole denoise graph are packaged as one ahead-of-time artefact
there is no separate compiled arm left to compare against --- the structural form
has absorbed it, at $161.3 \to 44.4$~ms per call.

\emph{The gains are structural, not kernel-local.} On the mixture-of-experts rows
both arms are the \emph{same treated model}; only the decode schedule differs.
Nothing in the kernel set changes between the ``compiled / captured'' column and
the ``ours'' column there.

\emph{Language hosts are reported as decode throughput.} Prefill is never folded
into these numbers: for Qwen3.6-27B, time-to-first-token is $45.3$~ms on a short
prompt and $231.6$~ms at a 2048-token prompt (the latter measured after the prompt
path moved onto the same fused recurrent kernels), and those figures are reported
next to the decode line rather than amortized into it. For the two checkpoints
marked \emph{OOM} the eager arm does not exist, so their multiplier is quoted
against the adopted host (\S\ref{sec:eval-enable}); against the \emph{enabled}
configuration the 35B row is $16.0\times$ (Table~\ref{tab:ladder}).

\emph{Fidelity is reported in the metric the host deserves, including the
unflattering numbers.} The $\pi_{0.5}$ row sits in the \code{warn} band at
$0.9938$; the 35B and Nex-N2 rows sit at $0.979$ and $0.957$ teacher-forced
agreement, which is the grade of a 4-bit expert bank rather than damage. The
speculative rows are token-identical by construction. None of these is claimed as
``verified correct'' --- they are qualified under the approximation-fidelity policy
of \S\ref{sec:design-gate}.

\begin{figure*}[!t]
\centering
\begin{tikzpicture}[x=1.62cm,y=1cm,font=\footnotesize]
\draw[gray!60] (0,0) -- (0,6.30);
\foreach \g in {1,2,3,4,5,6}{
  \draw[gray!25] (\g,-0.05) -- (\g,6.30);
  \node[font=\scriptsize,gray!60,anchor=south] at (\g,6.34) {$\g\times$};
}
\draw[gray!70,thick] (1,-0.05) -- (1,6.30);
\foreach \i/\name/\pri/\prod/\spec in {
  0/{Nex-N2-mini}/3.50/0/0,
  1/{Qwen3.6-35B}/3.56/0/4.79,
  2/{Qwen3.6-27B}/2.93/0/6.15,
  3/{Qwen3-VL-8B}/2.56/0/0,
  4/{Qwen3-8B}/2.60/0/0,
  5/{Cosmos3}/1.53/0/0,
  6/{Wan2.2 (W4$+$AOT)}/3.63/0/0,
  6.9/{Wan2.2 (FP8$+$comp.)}/2.22/1.80/0,
  7.9/{GR00T N1.7}/3.00/1.54/0,
  8.9/{GR00T N1.6}/3.31/1.50/0,
  9.9/{SmolVLA}/3.03/0/0,
  10.9/{$\pi_{0.5}$}/3.78/1.52/0}{
  \node[anchor=east,font=\scriptsize] at (-0.06,\i*0.52+0.05) {\name};
  \ifdim\spec pt>0pt\relax
    \fill[blue!20] (0,\i*0.52+0.02) rectangle (\spec,\i*0.52+0.24);
    \node[font=\scriptsize,anchor=west] at (\spec+0.04,\i*0.52+0.13) {$\spec\times$ spec};
  \fi
  \fill[blue!62] (0,\i*0.52+0.02) rectangle (\pri,\i*0.52+0.24);
  \ifdim\prod pt>0pt\relax
    \fill[orange!75] (0,\i*0.52-0.18) rectangle (\prod,\i*0.52+0.00);
  \fi
  \node[font=\scriptsize\bfseries,anchor=west] at (\pri+0.06,\i*0.52+0.13) {$\pri\times$};
}

\fill[blue!62] (0.05,-0.42) rectangle (0.26,-0.28);
\node[anchor=west,font=\scriptsize] at (0.30,-0.35) {over the host as shipped (unmodified)};
\fill[orange!75] (0.05,-0.72) rectangle (0.26,-0.58);
\node[anchor=west,font=\scriptsize] at (0.30,-0.65) {over that same host after \code{torch.compile} $+$ capture};
\fill[blue!20] (0.05,-1.02) rectangle (0.26,-0.88);
\node[anchor=west,font=\scriptsize] at (0.30,-0.95) {with the speculative schedule on top};
\end{tikzpicture}
\caption{\textbf{What an unmodified host becomes.} Each row is one host taken as
its authors ship it, then put through the same automatic path --- discover,
calibrate, qualify, attach --- with no edit to the host's source and no per-host
code. Dark bars are the resulting speedup over that stock host (for the two
checkpoints the stock host cannot run at all, the reference is the adopted host
that makes it runnable, \S\ref{sec:eval-enable}). Orange bars, where we also have
the measurement, repeat the comparison against the \emph{same} host after
\code{torch.compile} and graph capture --- the harder reference, and the one a
deployment would actually feel. Pale bars add the speculative schedule on top of
the same configuration. The claim the figure makes is not that any particular
number is large, but that all of them come from the same automatic path.}
\label{fig:speedups}
\end{figure*}
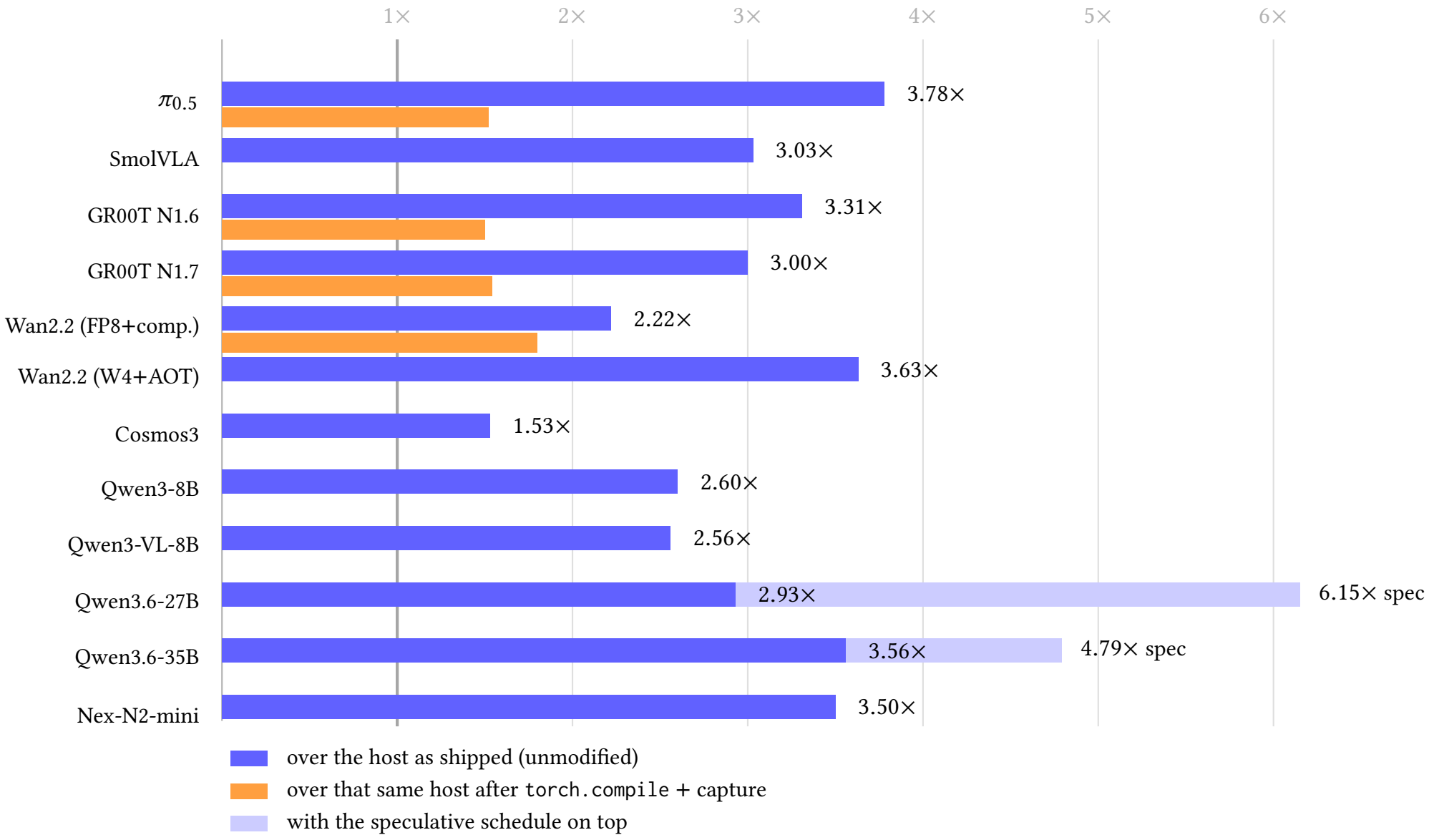

Figure~\ref{fig:speedups} states the same table as one picture: what each host
becomes when it is handed, unmodified, to the automatic path. No row required host
source changes, and no row required code written for that host.

\emph{Against an external published baseline.} NVIDIA reports $29.0$~ms end to end
for GR00T~N1.6 under \code{torch.compile} in its own benchmark table. Recomputing
our number in that table's convention (their median data-processing time plus our
paired complete-model time) gives $14.14$~ms, or $2.05\times$; we report it
separately from Table~\ref{tab:main} because we did not reproduce their arm.

\subsection{Composition ladder}
\label{sec:eval-ladder}

Table~\ref{tab:ladder} is the paper's central claim in one place: holding kernels
and weights fixed, what each composition step contributes.

\begin{table*}[t]
\centering
\caption{Composition ladders. Each block holds kernels, weights and calibration
fixed and adds one composition step; the last column is cumulative against that
block's first row, and the final rung of each block is set in bold. $\dagger$
marks a rung whose own paired baseline differs from the block's first row
(explained below), so its cumulative figure is the composition of two separately
baselined levers rather than one chain.}
\label{tab:ladder}
\footnotesize
\setlength{\tabcolsep}{5pt}
\begin{tabular}{@{}L{3.0cm}L{7.0cm}L{2.2cm}L{2.6cm}@{}}
\toprule
Host & Rung & Measured & cumulative \\
\midrule
decoder FFN, $M{=}512$ & host eager & 88.13 $\mu$s & --- \\
(layer level) & $+$ \code{torch.compile} max-autotune & 84.13 $\mu$s & $1.05\times$ \\
 & $+$ isolated per-operator FP8 kernels & 101.58 $\mu$s & $0.87\times$ \\
 & $+$ region structure (same kernels) & \textbf{61.57 $\mu$s} & $\mathbf{1.43\times}$ \\
\midrule
GR00T N1.6 & official host, eager & 40.97 ms & --- \\
 & $+$ schedule structure (whole-forward capture) & 18.60 ms & $2.20\times$ \\
 & $+$ region structures (9 families) & \textbf{12.39 ms} & $\mathbf{3.31\times}$ \\
\midrule
Qwen3.6-35B-A3B & host cannot load BF16 (67 GB) & --- & --- \\
 & $+$ \code{quantize\_on\_adopt} (FP4 expert banks) & 11.93 tok/s & enabled \\
 & $+$ region structures, fused gated-delta layers & 53.54 tok/s & $4.49\times$ \\
 & $+$ schedule structure (\code{decode\_loop}) & 190.83 tok/s & $16.0\times$ \\
 & $+$ speculative schedule (checkpoint MTP head, $K{=}4$) & \textbf{256.46 tok/s} & $\mathbf{21.5\times}$ \\
\midrule
Qwen3-VL-8B & static-cache host, 32-token decode & 84.9 tok/s & --- \\
 & $+$ W8 decode band (180 seams $+$ head) & 136.6 tok/s & $1.61\times$ \\
 & $+$ schedule structure$^\dagger$ & \textbf{288.3 tok/s} & $\mathbf{2.56\times}^\dagger$ \\
\bottomrule
\end{tabular}
\end{table*}

$\dagger$ The Qwen3-VL block is quoted throughout in tokens per second (the first two rungs
are $376.9$ and $234.3$~ms for 32 tokens); its last rung is measured against the
host's own \code{generate} at $112.8$~tok/s rather than against the static-cache
form, so its $2.56\times$ composes two separately baselined levers instead of
continuing the chain.

The layer-level block is the cleanest statement of the title, and it is worth
reading twice: adding a genuinely faster kernel per operator makes that region
$0.83\times$, while composing the \emph{same} kernels into the structure makes it
$1.65\times$.

\subsection{Enablement: hosts that could not run at all}
\label{sec:eval-enable}

Three checkpoint/host pairs in our set cannot execute on the target device at all.
For these no speedup is meaningful and we report none. The statement is always
scoped to the host: the packed NVFP4 27B checkpoint defeats \code{transformers}
with \code{compressed-tensors} and SGLang~0.5.13, while vLLM~0.22 serves it
(\S\ref{sec:eval-serving}); the BF16 35B checkpoint defeats every stack on a
32~GB card because its weights are 67~GB.

\begin{table*}[!t]
\centering
\caption{Enablement results. ``Enabled'' is not a speedup: the upstream arm does
not run. Fidelity is teacher-forced token agreement against a CPU reference of the
same checkpoint at host precision.}
\label{tab:enable}
\footnotesize
\setlength{\tabcolsep}{5pt}
\begin{tabular}{@{}L{2.6cm}L{4.3cm}L{2.5cm}L{1.3cm}L{1.1cm}L{1.7cm}@{}}
\toprule
Checkpoint & Upstream status, 32 GB device & FlashRT status & Through-put & Mem. & Fidelity \\
\midrule
Qwen3.6-27B, NVFP4 packed & \code{run\_compressed} decom\-presses to full precision at forward time; out of memory & enabled via \code{adopt\_pre\-quantized} & 16.65 tok/s & 25 GiB & tf 1.0 vs.\ CPU ref \\
Qwen3.6-35B-A3B, BF16 & weights are 67 GB; does not load & enabled via \code{quantize\_on\_\-adopt} & 11.93 tok/s & 22 GiB & tf 1.0 vs.\ CPU ref \\
Qwen3.6-27B, FP8 (in SGLang) & 29 GB weights; hybrid state cache short by 1.29 GB & enabled by in-place regrid to NVFP4 & 65.9 tok/s & frees 22.7 GiB & repeat-identical \\
\bottomrule
\end{tabular}
\end{table*}

Enablement is an outcome of the abstraction rather than a separate contribution:
both doors are ordinary provider bindings whose conversion error is recorded per
layer (median relative $L_2$ of $0.1195$ and $0.1273$ respectively), and both are
subject to the same conformance and ledger machinery as any other attachment.

\subsection{Structures inside serving engines}
\label{sec:eval-serving}

\S\ref{sec:eval-vla} carried one specification across two devices and two host
implementations of the same policy. This subsection pushes the same claim to the
hardest host we have: a serving engine owns its own model implementation, its own
memory planner and its own graph capture, and it is exactly the setting where a
composition layer is usually assumed to be redundant. We attached the same catalog into
vLLM~\cite{paged2023} and SGLang~\cite{sglang2024} without forking either, by
installing a load hook that runs after the engine loads weights and before its
first trace, and letting the same structural predicates find the seams in the
engine's own module tree.

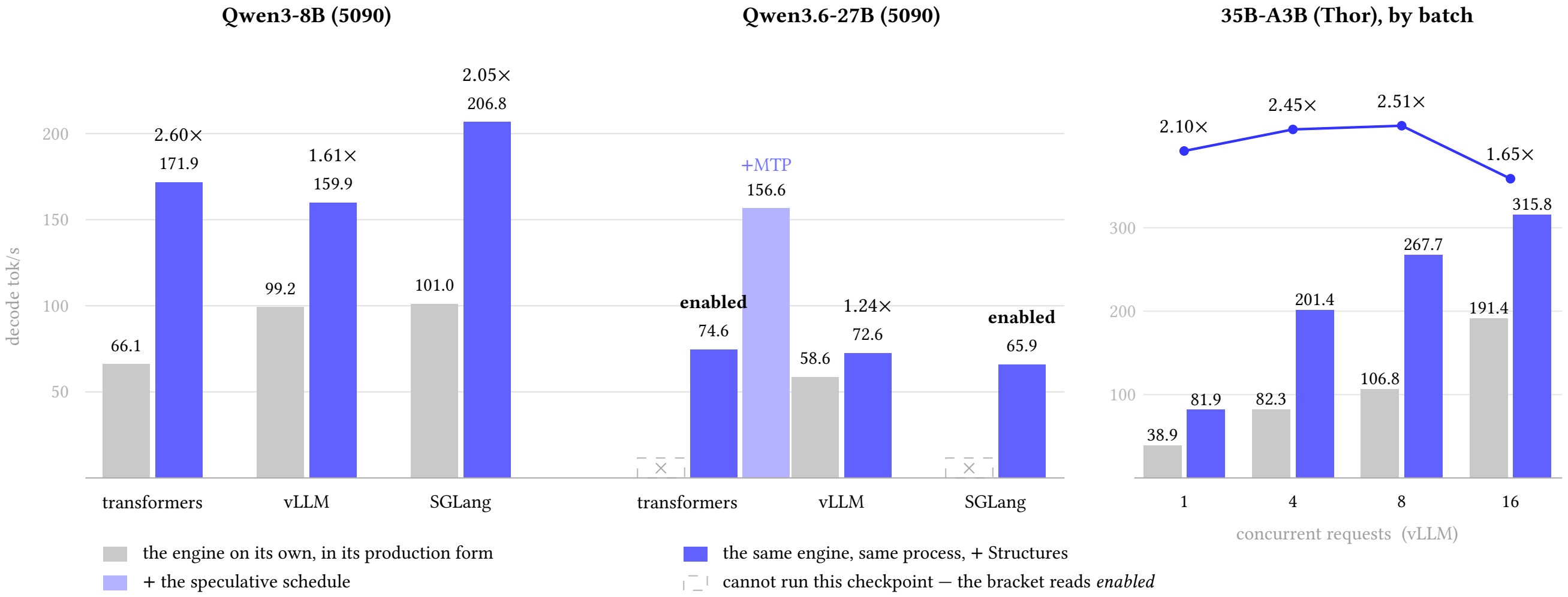
\begin{figure*}[!t]
\centering
\begin{tikzpicture}[x=1cm,y=1cm,font=\footnotesize]
\def\bw{0.52}
\def\sc{0.0190}
\foreach \gy in {50,100,150,200}{
  \draw[gray!22] (-0.05,\gy*\sc) -- (10.75,\gy*\sc);
  \node[gray!60,font=\scriptsize,anchor=east] at (-0.12,\gy*\sc) {\gy};}
\node[gray!75,font=\scriptsize,rotate=90] at (-0.85,2.0) {decode tok/s};
\foreach \x/\v/\col in {0.40/66.1/gray!42, 0.98/171.9/blue!62,
                        2.10/99.2/gray!42, 2.68/159.9/blue!62,
                        3.80/101.0/gray!42, 4.38/206.8/blue!62}{
  \fill[\col] (\x-\bw/2,0) rectangle (\x+\bw/2,\v*\sc);
  \node[font=\scriptsize,anchor=south] at (\x,\v*\sc+0.03) {\v};}
\node[font=\scriptsize\bfseries,anchor=south] at (0.98,171.9*\sc+0.34) {$2.60\times$};
\node[font=\scriptsize\bfseries,anchor=south] at (2.68,159.9*\sc+0.34) {$1.61\times$};
\node[font=\scriptsize\bfseries,anchor=south] at (4.38,206.8*\sc+0.34) {$2.05\times$};
\foreach \x/\lab in {0.69/{transformers}, 2.39/{vLLM}, 4.09/{SGLang}}{
  \node[font=\scriptsize,anchor=north] at (\x,-0.08) {\lab};}
\node[font=\footnotesize\bfseries,anchor=south] at (2.39,4.86) {Qwen3-8B (5090)};
\begin{scope}[xshift=5.90cm]
\draw[gray!55,dashed] (0.40-\bw/2,0) rectangle (0.40+\bw/2,0.22);
\node[font=\scriptsize,gray!70] at (0.40,0.11) {$\times$};
\draw[gray!55,dashed] (3.80-\bw/2,0) rectangle (3.80+\bw/2,0.22);
\node[font=\scriptsize,gray!70] at (3.80,0.11) {$\times$};
\foreach \x/\v/\col in {0.98/74.6/blue!62, 1.56/156.6/blue!30,
                        2.10/58.6/gray!42, 2.68/72.6/blue!62, 4.38/65.9/blue!62}{
  \fill[\col] (\x-\bw/2,0) rectangle (\x+\bw/2,\v*\sc);
  \node[font=\scriptsize,anchor=south] at (\x,\v*\sc+0.03) {\v};}
\node[font=\scriptsize\bfseries,anchor=south] at (0.98,74.6*\sc+0.34) {enabled};
\node[font=\scriptsize\bfseries,anchor=south] at (2.68,72.6*\sc+0.34) {$1.24\times$};
\node[font=\scriptsize\bfseries,anchor=south] at (4.38,65.9*\sc+0.34) {enabled};
\node[font=\scriptsize,anchor=south,blue!55] at (1.56,156.6*\sc+0.30) {$+$MTP};
\foreach \x/\lab in {0.69/{transformers}, 2.39/{vLLM}, 4.09/{SGLang}}{
  \node[font=\scriptsize,anchor=north] at (\x,-0.08) {\lab};}
\node[font=\footnotesize\bfseries,anchor=south] at (2.39,4.86) {Qwen3.6-27B (5090)};
\end{scope}
\begin{scope}[xshift=11.62cm]
\def\sd{0.00920}   
\def\pw{0.42}
\foreach \gy in {100,200,300}{
  \draw[gray!20] (0.00,\gy*\sd) -- (4.62,\gy*\sd);
  \node[gray!55,font=\scriptsize,anchor=east,inner sep=1.5pt] at (-0.02,\gy*\sd) {\gy};}
\foreach \g/\bs/\at in {0.45/38.9/81.9, 1.65/82.3/201.4, 2.85/106.8/267.7,
                        4.05/191.4/315.8}{
  \fill[gray!42] (\g-0.24-\pw/2,0) rectangle (\g-0.24+\pw/2,\bs*\sd);
  \fill[blue!62] (\g+0.24-\pw/2,0) rectangle (\g+0.24+\pw/2,\at*\sd);
  \node[font=\scriptsize,anchor=south,inner sep=1.2pt] at (\g-0.24,\bs*\sd) {\bs};
  \node[font=\scriptsize,anchor=south,inner sep=1.2pt] at (\g+0.24,\at*\sd) {\at};}
\draw[gray!65] (-0.10,0) -- (4.62,0);
\foreach \g/\lab in {0.45/1, 1.65/4, 2.85/8, 4.05/16}{
  \node[font=\scriptsize,anchor=north] at (\g,-0.08) {\lab};}
\node[font=\scriptsize,gray!75,anchor=north] at (2.25,-0.42) {concurrent requests \;(vLLM)};
\def\yr#1{{2.86+(#1-1.0)*0.68}}
\draw[blue!80,thick] (0.45,\yr{2.10}) -- (1.65,\yr{2.45}) -- (2.85,\yr{2.51}) -- (4.05,\yr{1.65});
\foreach \g/\v in {0.45/2.10, 1.65/2.45, 2.85/2.51, 4.05/1.65}{
  \fill[blue!80] (\g,\yr{\v}) circle (1.5pt);
  \node[font=\scriptsize\bfseries,anchor=south,yshift=2.5pt] at (\g,\yr{\v}) {$\v\times$};}
\node[font=\footnotesize\bfseries,anchor=south] at (2.25,4.86) {35B-A3B (Thor), by batch};
\end{scope}
\draw[gray!65] (-0.05,0) -- (10.75,0);
\fill[gray!42] (0.15,-0.92) rectangle (0.41,-0.76);
\node[anchor=west,font=\scriptsize] at (0.47,-0.84) {the engine on its own, in its production form};
\fill[blue!62] (6.55,-0.92) rectangle (6.81,-0.76);
\node[anchor=west,font=\scriptsize] at (6.87,-0.84) {the same engine, same process, $+$ Structures};
\fill[blue!30] (0.15,-1.24) rectangle (0.41,-1.08);
\node[anchor=west,font=\scriptsize] at (0.47,-1.16) {$+$ the speculative schedule};
\draw[gray!55,dashed] (6.55,-1.24) rectangle (6.81,-1.08);
\node[anchor=west,font=\scriptsize] at (6.87,-1.16) {cannot run this checkpoint --- the bracket reads \emph{enabled}};
\end{tikzpicture}
\caption{\textbf{Not a comparison against vLLM or SGLang --- an addition to them.}
Each bar is one engine running its own model implementation, its own memory
planner and its own captured graph; the grey bar is what that engine reaches by
itself and the blue bar beside it is the \emph{same engine in the same process}
with the structure layer attached. Nothing is replaced, forked or reimplemented: the engines keep
their scheduler and their graph, and the layer improves the dataflow inside it, so
the claim is that a state-of-the-art engine gets \emph{stronger at small batch},
not that we outperform it. $\times$ marks an engine that cannot run this
checkpoint at all --- \code{transformers} exhausts memory decompressing the packed
NVFP4 weights and SGLang~0.5.13 cannot parse them (its FP8 sibling does not fit
either) --- so there its whole bar is what the layer enabled. Engine versions:
vLLM~0.22 and SGLang~0.5.13 on the RTX~5090, vLLM~0.26 on Jetson Thor. Every bar
is a receipt with a repeat-identical chain. The first two panels are
single-stream decode. The third repeats the \emph{same} pairing at four
concurrencies --- total decode throughput, engine alone against engine plus
structures, $38.9 \to 81.9$, $82.3 \to 201.4$, $106.8 \to 267.7$, $191.4 \to
315.8$~tok/s --- with the ratio drawn above: $2.10\times$, $2.45\times$,
$2.51\times$, $1.65\times$. Each pair is measured in one process against its own
baseline; totals are not comparable \emph{across} concurrencies, because the
engine's own graph-capture sizes differ, which is why the ratio is the quantity
plotted. The peak sits at batch 8, which is the concurrency vLLM's own Thor
configuration ships with, and the gain is still $1.65\times$ at 16
(\S\ref{sec:limitations}).}
\label{fig:engines}
\end{figure*}

Figure~\ref{fig:engines} and Table~\ref{tab:engines} report the result. Three
things follow from the measurements.

\emph{The engine's production form is not a ceiling.} vLLM and SGLang already
compile and capture their decode step; both were measured in their own default
production configuration, with graphs on. Attaching the catalog gives
$1.61\times$ on vLLM and $2.05\times$ on SGLang for the same model on the same
card, and lowers time-to-first-token in the same run ($12.6 \to 8.3$~ms;
$22.3 \to 14.0$~ms). The engines are not doing anything wrong: they are running
BF16 projections because the checkpoint is BF16, and the layer is what turns
published quantized kernels into seats inside their graph.

\emph{The mechanism transfers to a second engine and a second architecture
without new mechanism.} SGLang's scheduler spawns its workers, so the hook is
installed through \code{sitecustomize} on \code{PYTHONPATH} instead of in the
parent; that is the only difference, and the same seats, the same providers and
the same qualification apply. On Jetson Thor (SM110a) the identical adapter takes
vLLM~0.26 from $38.9$ to $81.9$~tok/s on a 35B mixture-of-experts checkpoint ---
$2.10\times$, the largest single-host gain in this paper, on the device class
where small-batch serving is the normal case rather than a corner.

\emph{Memory is the second axis, and it is what makes enablement possible inside
an engine.} \code{handle.consume()} migrates a replaced module's original weights
out of device memory (to their checkpoint source or to pinned host memory) while
keeping detach alive as a restore-from-store, so a bind can free more than it
costs. That is how a 29~GB FP8 checkpoint that SGLang cannot fit on a 32~GB card
becomes a running 224-seat NVFP4 deployment: relief has to land \emph{during}
binding, in rolling 512~MB groups --- a whole-batch consume seats only 53 of 224.

\begin{table*}[t]
\centering
\caption{Structures attached inside serving engines. All figures are
single-stream decode with the engine in its own production configuration
(compilation and graph capture on), each with a repeat-identical chain of four
generations. ``Enabled'' rows had no runnable baseline on the device.}
\label{tab:engines}
\footnotesize
\setlength{\tabcolsep}{5pt}
\begin{tabular}{@{}L{3.0cm}L{2.3cm}L{2.4cm}L{2.2cm}L{1.5cm}L{2.6cm}@{}}
\toprule
Engine (device) & Checkpoint & Engine alone (tok/s, TTFT) & Engine $+$ Structures attached & Gain & Seats / notes \\
\midrule
vLLM 0.22 (5090) & Qwen3-8B & 99.2, 12.6 ms & 159.9, 8.25 ms & $1.61\times$ & 144 projections $+$ sliced head \\
SGLang 0.5.13 (5090) & Qwen3-8B & 101.0, 22.3 ms & 206.8, 14.0 ms & $2.05\times$ & same seats, hook via \code{sitecustomize} \\
vLLM 0.22 (5090) & Qwen3.6-27B NVFP4 & 58.6, 37.9 ms & 72.6, 38.0 ms & $1.24\times$ & 96 GDN projections, one-way, frees 11.1 GB \\
SGLang 0.5.13 (5090) & Qwen3.6-27B FP8 & \emph{does not fit} & 65.9, 55.7 ms & enabled & 224 seats regridded FP8$\to$NVFP4, frees 22.7 GB \\
vLLM 0.26 (Thor, SM110a) & Qwen3.6-35B-A3B & 38.9, 119.7 ms & 81.9, 119.1 ms & $2.10\times$ & 200 seats: dense $+$ 40 expert banks $+$ head \\
\bottomrule
\end{tabular}
\end{table*}

Two failures belong in the same table's neighbourhood, because they were found by
the same discipline. Post-hoc attachment \emph{after} an engine has compiled is
not merely unsupported but silently wrong: vLLM's ahead-of-time artefacts fetch
parameters by path rather than calling \code{forward}, and its compile cache key
does not include the module tree, so a re-bound model reuses a stale artefact.
This is the engine-side twin of the stale-graph defect in
Table~\ref{tab:defects}, and the repeat-identical chain is what caught both. And
on SGLang the 27B chain broke until the seams were exonerated by holding them
fixed and disabling the radix prefix cache --- the interaction was between that
cache and the hybrid recurrent state, not the attachment.

\emph{A scoping correction this evidence forces.} The claim that the packed NVFP4
27B checkpoint ``cannot run'' is true of \code{transformers} with
\code{compressed-tensors}, and \emph{not} of vLLM, which serves it at
$58.6$~tok/s. Table~\ref{tab:main} and \S\ref{sec:eval-enable} are scoped to the
host they name, and $58.6$~tok/s is the third-party baseline that row should be
read against: the structures form on the same card and checkpoint is $74.6$~tok/s
free-standing and $72.6$~tok/s inside vLLM itself.

\subsection{Reuse across hosts}
\label{sec:eval-reuse}

\begin{table*}[!t]
\centering
\caption{Structure $\times$ host activation, generated from receipts (84 passing of
188 scanned), not from intentions. A cell means a receipt executed that family on
that host; empty means no receipt, not no opinion. The generator reads the family
names used by the current receipt convention, so the VLA and world-model hosts ---
whose receipts predate it --- are not represented here; their cross-host reuse is
reported directly in \S\ref{sec:eval-vla}, where the same structures bind in two
independent implementations of each policy. This table therefore under-states
breadth rather than over-stating it.}
\label{tab:matrix}
\small
\begin{tabular}{@{}lccccc r@{}}
\toprule
structure & Qwen3.5-MoE & Qwen3.5 & Qwen3 & Qwen3-VL & Wan & hosts \\
\midrule
\code{linear\_proj}      & & \checkmark & \checkmark & \checkmark & \checkmark & 4 \\
\code{decode\_loop}      & \checkmark & & \checkmark & \checkmark & & 3 \\
\code{gated\_delta\_core}& \checkmark & \checkmark & & & & 2 \\
\code{decoder\_ffn}      & & & \checkmark & \checkmark & & 2 \\
\code{moe\_experts}      & \checkmark & & & & & 1 \\
\code{qkv\_pack}         & & & & & \checkmark & 1 \\
\code{vision\_ffn}       & & & & & \checkmark & 1 \\
\code{adopt\_prequantized}& & \checkmark & & & & 1 \\
\code{quantize\_on\_adopt}& \checkmark & & & & & 1 \\
\code{mtp}               & \checkmark & & & & & 1 \\
\bottomrule
\end{tabular}
\end{table*}

Table~\ref{tab:matrix} is generated by scanning receipts, so families exercised on
one host say so. It currently under-reports coverage: the VLA and world-model hosts
of Table~\ref{tab:main} predate the family-name convention the generator reads and
are absent from it, although their own receipts record the same structures
(\S\ref{sec:eval-classes}), and \S\ref{sec:eval-vla} reports their cross-host
reuse directly. We show the generated table rather than a hand-filled one, so it
under-states breadth rather than over-stating it.

The strongest reuse evidence is what adaptation costs. \emph{Nex-N2-mini required
zero adaptation}: a different checkpoint on the same architecture family ran the
entire 35B recipe --- format adoption, fused gated-delta layers, gather-form MoE
decode, whole-step capture --- with no new binding, no new adapter and no new
implementation, at $3.50\times$. Likewise \code{decode\_loop} was written for the
27B hybrid stack and then attached unmodified to a dense LLM and to a multimodal
shell. Where adaptation was needed its unit is small: region bindings are 21--29
lines, pipeline bindings 93--131 lines, and adapters 96--295 lines --- against
implementations that are written once and reused by every host that binds the
structure.

\subsection{Reuse across model classes}
\label{sec:eval-classes}

The interesting question per class is not the speedup but \emph{which structures
transfer, which are class-specific, and what is correctly refused}.

\paragraph{VLA policies (\code{lerobot}, Isaac-GR00T).} A fixed-step action loop
over an observation-cadence encoder. \code{decoder\_ffn}, \code{vision\_ffn},
\code{qkv\_pack}, \code{linear\_proj}, \code{norm\_fused}, \code{adaln\_producer},
\code{attention\_core} and \code{cadence\_static} all bind; the schedule structure
is \code{vla\_tick\_pipeline}. The reuse statement inside this class is that
\emph{one} \code{vision\_ffn} definition qualifies both a SigLIP encoder tower and
a DiT action head, on a host stack (Isaac-GR00T) that is neither
\code{transformers} nor \code{lerobot}. GR00T's row-locked structures stay unbound
on variable-length prompts by contract, and the ledger is what separates that from
a broken measurement.

\paragraph{Video diffusion and world models (\code{diffusers},
\code{cosmos-framework}).} A fixed-step denoise loop with conditioning-driven
modulation. Wan2.2 binds $270$ seams automatically (30 \code{vision\_ffn}, 180
\code{qkv\_pack}, 60 \code{linear\_proj}) under one
\code{auto\_swaps(scheme="fp8\_static")} call; Cosmos3 binds $396$ seams across 36
layers with $12{,}672$ guarded calls and zero fallbacks. The judging protocol here
is class-specific and was derived the hard way: stepwise teacher-forced
velocity-field parity is the reliable measure, while the final latent is only
comparable against the natural discretisation floor (compile-versus-eager on the
same host), because a free-running 20-step trajectory is chaotic.

\paragraph{Dense LLMs, VLMs, and hybrid MoE (\code{transformers}).}
\code{decoder\_ffn} and \code{linear\_proj} carry the decode band;
\code{gated\_delta\_core} owns the recurrent boundary of hybrid
decoders~\cite{gateddeltanet2024,mamba2023}; \code{moe\_experts} owns the expert
bank; \code{decode\_loop} and \code{mtp} own the schedule. The same
\code{gated\_delta\_core} specification qualifies two independent hybrid-decoder
families at $H{=}32$ and $H{=}48$.

\paragraph{Correct refusals.} LingBot-VLA-4B passed every fidelity check and was
\emph{refused} by the profitability gate on its own host: the generic seams
available on that checkpoint did not pay. On SmolVLA the FP8 expert region measures
$0.937\times$ and is refused, so the shipped tick form carries no quantized seam
and its fidelity is capture numerics. On Wan2.2 the 4-bit arm is
refused at 20 steps by the stepwise band. On Qwen3-8B a full-union FP8 attachment
measured $1.578\times$ at $0.965$/$0.945$ token agreement and was refused on
fidelity, with the reason recorded, until a shared quantization path landed and the
band was met. Refusals are the system working, and they are in the receipt set.

\subsection{Portability status}
\label{sec:eval-hw}

Portability in this design is a per-cell property, not a global claim: a structure
is \code{certified\_fast} on the (architecture, precision, shape band) cells where
a receipt says so, and \code{unknown} elsewhere (\S\ref{sec:release}). The
mechanism that carries a structure to another architecture --- a provider variant
published through the same distribution substrate, selected by package-declared
eligibility, and qualified under the same specification and reference --- is
implemented and exercised in the loader and the qualification path, and this
project already maintains the same cut topology on a second class of device in its
native pipelines (an RTX form and a Jetson-class Thor form). The hardware axis is
therefore delegated rather than solved here: a structure names a package, the
package carries that package's architecture variants, and the gate decides on the
device in front of it. Extending to a further architecture is packaging and
qualification work, not a change to any specification.

This draft reports two architectures. The RTX~5090 (SM120) cells carry the model
library results of \S\ref{sec:eval-e2e}; the Jetson AGX Thor (SM110a) cells carry
the serving-engine result of \S\ref{sec:eval-serving}, where the same adapter,
specifications and qualification path took vLLM~0.26 from $38.9$ to $81.9$~tok/s on
a 35B mixture-of-experts checkpoint --- with a different provider mix underneath,
because the SM120 block-scaled MoE path does not exist there and the W4A16 member
of the same structure serves instead. That substitution happening below an
unchanged specification, binding and gate is the portability claim in its
operational form. Adding a further architecture cell is packaging and
qualification work at the provider layer; the specification, the binding and the
gate above it do not change.
The cell table is rows of (structure, provider form), columns of architecture
cell, entries of qualification state plus receipt name. We fill it from receipts
only --- an unmeasured cell reads \code{unknown} rather than being inferred from a
neighbouring one, which is the same discipline that keeps distribution from
guessing (R5).

\subsection{Three levels of validation}
\label{sec:eval-levels}

\begin{table*}[t]
\centering
\caption{Three levels of validation, and where this paper reaches.}
\label{tab:levels}

\footnotesize
\begin{tabular}{@{}L{2.2cm}L{6.8cm}L{4.4cm}@{}}
\toprule
Level & What is checked & Status in this paper \\
\midrule
L1 interface & shape, dtype, device, layout, state transition, return convention, bit-exactness for re-partitioning-only structures & every attachment; CPU contract tests \\
L2 fidelity & cosine / max-abs vs.\ reference, teacher-forced token agreement, stepwise velocity parity, held-out evaluation & every row of Tables~\ref{tab:main}--\ref{tab:enable} \\
L3 task & task success rate, perplexity or downstream evaluation, generation-quality metrics (FVD / CLIP / LPIPS) & \emph{out of scope for this paper (\S\ref{sec:limitations})} \\
\bottomrule
\end{tabular}
\end{table*}

L3 is the honest gap in this evaluation. The fidelity bands were chosen so that L2
figures track deployment-relevant behaviour --- and \S\ref{sec:eval-trust} shows one
case where a naive L2 metric does not --- but a fidelity band is a proxy, and for a
low-precision deployment the arbiter should be task-level. Closing it means LIBERO
task success for the VLA hosts, a standard downstream evaluation for the language
hosts, and a generation-quality metric for the video hosts, run at the same cells
as Table~\ref{tab:main}.

\subsection{Does the qualification machinery work?}
\label{sec:eval-trust}

\paragraph{The metric must come from the output type.} Table~\ref{tab:metric} is
the experiment that settled this. Same bindings, same weights, two prompt lengths:
aggregate cosine over all logits \emph{falls} with length while token agreement
\emph{rises}. Aggregated over every position, cosine is dominated by positions that
never drive a decision, so it tracks sequence length more than fidelity. The
generation-relevant quantities --- last position, top-1 agreement, per-token KL ---
hold across lengths and across structure sets.

\begin{table*}[!t]
\centering
\caption{Choosing the fidelity metric for a language host (Qwen3-8B). The two
metrics move in opposite directions with length.}
\label{tab:metric}
\small
\begin{tabular}{@{}llrrrr@{}}
\toprule
Structures bound & Tokens & Cosine over all logits & Top-1 agreement & Last-position cosine & KL/token \\
\midrule
\code{decoder\_ffn} $\times36$ & 15  & 0.9991 & 93.3\% & 0.99973 & 0.011 nats \\
\code{decoder\_ffn} $\times36$ & 360 & \textbf{0.9450} & \textbf{99.4\%} & 0.99975 & 0.007 nats \\
full set (180 seams)           & 15  & 0.9990 & 93.3\% & 0.99935 & 0.011 nats \\
full set (180 seams)           & 360 & \textbf{0.9241} & \textbf{99.2\%} & 0.99951 & 0.007 nats \\
\bottomrule
\end{tabular}
\end{table*}

\paragraph{Fidelity belongs to a workload, and must be held out.} On $\pi_{0.5}$,
calibrated on 8 LIBERO episodes and evaluated on 12 different ones, the in-sample
figure is optimistic by about $0.0026$ cosine ($0.99993$ in-sample versus
$0.99733$ held-out median, $0.99115$ worst). Calibration \emph{size} is settled and
uninteresting --- 1, 8 and 64 samples move the held-out figure by under $0.0001$
--- while calibration \emph{distribution} is decisive: measuring two hosts on a
neighbouring dataset through a hand-assembled input mapping, rather than on their
own inference distribution, cost $0.02$ of cosine and $13$ points of token
agreement with the mechanism unchanged. Those dirty numbers nearly became a
quantization-scheme decision.

\paragraph{Fault injection.} The receipt machinery is attacked directly by a
CPU-only suite: a tampered metric fails verification; a record without a digest
never verifies; environment drift is named rather than silently accepted; a missing
environment lock is itself a finding; and a fabricated cache-progress claim is
detected. These run in CI with the $\sim$176 contract tests.

\paragraph{Defects this discipline actually caught.} Table~\ref{tab:defects} lists
real failures from the campaign, each with the mechanism that caught it. We include
it because a qualification mechanism's value is measured in what it stopped, and
because every entry is a mechanism a benchmark-only methodology does not have.

\begin{table*}[!t]
\centering
\caption{Defects caught during the campaign, and by which mechanism. Each would
have shipped as a plausible speedup or a plausible fidelity number.}
\label{tab:defects}
\footnotesize
\begin{tabular}{@{}L{5.6cm}L{4.2cm}L{4.6cm}@{}}
\toprule
Defect & Caught by & Would have looked like \\
\midrule
Prefill re-pointed a cache slot, stranding the captured graph on a stale tensor & repeat-identical check (second generation differs) & a correct first run; wrong output later \\
Quantization memo keyed on \code{(data\_ptr, shape)} false-hit across forwards (the allocator reuses addresses) & free-running repeat check; invisible under teacher forcing & sporadic wrong tokens in production only \\
Stale attention prefix across observations (packed prefix valid within one observation only) & frozen-window negative control (0.739 worst vs.\ 0.9937 median) & 0.09$\times$ extra speedup and wrong frames \\
Calibration/evaluation on a neighbouring robot dataset through a hand-built mapping & real-distribution rule $+$ bit-exact null check & a quantization scheme judged bad \\
Single-arm timing drift of several percent between runs & paired alternating timing with re-time and drift budget & a $1.05\times$ that is noise \\
Seams silently reverting to the host & ledger (fallback counts, form) & perfect fidelity, missing speedup \\
An eager per-family gate pruning a plan that would be captured & final-form decision rule & a smaller pipeline, reported as the best one \\
\bottomrule
\end{tabular}
\end{table*}

\section{Related Work}
\label{sec:related}

\paragraph{Kernel production and distribution.} Triton~\cite{triton2019} and
CUTLASS~\cite{cutlass} produce kernels; FlashAttention~\cite{flashattention2022,
flashattention2}, FlashInfer~\cite{flashinfer} and Liger~\cite{liger2024} are widely reused
implementations. Hugging Face Kernels~\cite{hfkernels} is the \emph{distribution
substrate this work builds on}: it packages kernels with an ABI contract, build and
architecture variants, versioning, and a model-facing loading path, and
\code{kernelize} adopts them at module granularity. Our boundary is deliberately
adjacent rather than competing --- it standardizes the delivery unit, we
standardize the adoption unit. FlashAttention is also the archetype of the kernel
that \emph{can} be adopted module-locally, and \S\ref{sec:study-when} states the
conditions that make it so.

\paragraph{PyTorch adoption and quantization.} TorchAO~\cite{torchao},
bitsandbytes~\cite{bitsandbytes}, PT2E quantization~\cite{pt2equant},
\code{torch.compile}/TorchInductor~\cite{pytorch2}, custom-op registration, and
pipeline-level configuration in Diffusers~\cite{diffusersquant} and
SDNQ~\cite{sdnq} give hosts increasingly capable module- and model-level
integration points; GPTQ~\cite{gptq2023}, AWQ~\cite{awq2024},
SmoothQuant~\cite{smoothquant2023}, LLM.int8()~\cite{llmint8},
FP8~\cite{fp8formats} and NVFP4~\cite{nvfp4} define how to quantize, and
\code{compressed-tensors}~\cite{compressedtensors} defines a packed checkpoint
format we consume. We invent no quantization algorithm. What this layer adds is
adoption \emph{across} module boundaries: state carried by framework-neutral slot
and checkpoint fingerprint so it is reusable across providers, negotiation between
adjacent units, and a profitability decision per seam, shape and host. An
externally packaged quantized linear is a legal provider for \code{linear\_proj}
and is judged by the same reference.

\paragraph{Compilers and graph runtimes.} TorchInductor~\cite{pytorch2},
TVM/Ansor~\cite{tvm2018,ansor2020}, XLA/StableHLO~\cite{xla}, IREE~\cite{iree},
TensorRT and TensorRT-LLM~\cite{tensorrt}, ONNX Runtime execution
providers~\cite{onnxruntime} and ExecuTorch delegates~\cite{executorch} perform
graph rewriting, pattern matching, fusion, autotuning, quantization, calibration
and schedule optimization --- we do not claim they cannot. FlashRT Structures does
not replace compiler optimization. It addresses adoption under unmodified,
dynamically structured model hosts, especially when an optimization spans
host-visible module boundaries, persistent state, multiple invocations,
workload-specific calibration, or deployment-level profitability policies. Put
differently: a compiler asks how to lower a captured computation efficiently; a
structure additionally specifies which semantic region is being adopted, how it is
located in an existing host, what persistent state it owns, under what measured
contract it may be activated, and how the host falls back when that contract no
longer holds. Empirically the relationship is cooperative:
Table~\ref{tab:perop} measures what remains above max-autotune, and
\S\ref{sec:study-taxonomy} shows a hand-built graph losing to the compiler.

\paragraph{Serving systems.} vLLM~\cite{paged2023}, SGLang~\cite{sglang2024},
TensorRT-LLM~\cite{tensorrt} and llama.cpp/GGML~\cite{llamacpp} optimize within a
particular runtime, serving architecture, or graph representation. Structures
instead define a host-facing adoption contract intended to admit multiple
independently packaged providers without requiring the host to adopt a new
whole-model runtime --- and, as \S\ref{sec:eval-serving} shows, an engine is itself
a host: the same catalog attaches inside vLLM's and SGLang's own compiled decode
paths, keeping their schedulers and memory planners, which is a complementary
relationship rather than a competing one. The closest mechanism to ours is the
\code{transformers}$\times$vLLM backend~\cite{vllmbackend2026}, which uses
\code{torch.fx} analysis and AST rewriting to map \emph{groups} of operators onto
one optimized kernel --- independent confirmation that the adoption unit is often
larger than an operator. The differences are that it rewrites the host's modeling
code while we bind against it as found; that its mapping is
representation-preserving while ours carries quantization state and an activation
decision; and that its setting is one architecture family repeated many times,
where pattern amortization works, while ours is heterogeneous pipelines at
batch~1. llama.cpp/GGML is also the most natural future consumer of the same
specifications, since its ports expose the boundary access qualification needs.

\paragraph{Speculative decoding and library design.} Speculative
decoding~\cite{specdecode2023,medusa2024} is an algorithm we adopt as a schedule
structure rather than a contribution; our claim is only that it composes under the
same qualification discipline. The \code{transformers} library
paper~\cite{transformers2020} argues a design principle and demonstrates generality
through ecosystem adoption; we borrow the first, and since we cannot borrow the
second our generality evidence is the receipt-generated reuse matrix and the
adaptation-cost data of \S\ref{sec:eval-reuse}. This paper is also a companion to
our earlier work on graph-bound execution-state capsules~\cite{capsule2026}: that
paper concerns where execution state lives and how it is frozen; this one concerns
what runs and whether it may be adopted.

\section{Limitations}
\label{sec:limitations}

\emph{Scope.} Inference only: training and autograd, multi-GPU tensor/pipeline
sharding, and continuous batching are out of scope, and one attachment is one
device, one dtype, one stream, \code{eval()} mode. A second thread entering one
seam is refused rather than made safe.

\emph{Batch regime --- the premise these results are read under.} The domain of
this work is small batch: single stream to single-digit concurrency. That is the
normal case for edge devices, for physical-AI control loops whose batch is fixed
by the robot rather than by the server, for latency-bound local deployment, and
for the enablement setting where the alternative is not running at all. We
measured the boundary rather than asserting it (Figure~\ref{fig:engines}, last
panel). On the Jetson-class part, one mixture-of-experts checkpoint, 128-token
generation, paired in-process: the layer gives $2.10\times$ at batch 1,
$2.45\times$ at 4, $2.51\times$ at 8, and $1.65\times$ at 16. \emph{Batches 1 to 8 are where this layer is worth deploying} --- and batch 8 is
the concurrency the engine's own Jetson configuration ships with;
beyond that the curve turns down as the host's own GEMM enters the regime it is
already efficient in, since most of what these structures buy at decode is
weight-read reduction and that benefit is amortized over the batch. The peak is
not at batch 1, and the reason is structural: under top-$k$ routing each token
reads its own experts, so expert weight traffic grows with batch instead of being
shared, and the structure keeps paying further up the range than it would on a
dense host.

The same measurements show that profitability is a property of a kernel's
\emph{position}, not of the kernel. With the identical 4-bit kernels, seating the
160 dense projections at batch 1 was a net loss --- the added launches cost more
than the $0.74$~GiB of weight reads they saved --- while the expert seats were
profitable at every batch we measured. This is the paper's thesis restated at the
concurrency axis, and it is why the boundary is a measured gate rather than a
constant. It is also why leaving the sweet spot is not a cliff: a band outside its
profitable range routes to the host as a declared first-class outcome, so going
past the sweet spot costs the gain and nothing else. That the gain decays is
physics; that nothing degrades is mechanism.

\emph{Where this regime is under-served.} Serving engines do not ignore small
batch --- their shipped tuning grids span batch 1 to thousands --- but the tuning
effort is concentrated on datacenter parts. The engine we attached inside ships
$327$ tuning tables indexed by (expert count, intermediate size, device, dtype),
overwhelmingly for datacenter GPUs, a handful for consumer GPUs, and none for
Jetson-class parts; running our checkpoint there, the engine itself reports that
no tuned configuration was found and that performance may be sub-optimal. This is
a reasonable engineering trade --- a table maintained per (model family $\times$
device $\times$ dtype) cannot chase the tail of silicon --- but it means the tail
stays untuned. Our cross-host results should be read in that light: the layer is
not a better tuning table, it is a way for one host-independent structure to carry
a fast kernel onto hardware nobody tuned for, which is why attaching it makes
engines that were never optimized for this regime measurably stronger in it.

\emph{Hardware coverage.} Two architectures carry receipts (SM120 and SM110a), and
they do not cover the same host set. The distinction drawn in \S\ref{sec:intro}
applies here: a structure's hardware reach is the reach of the kernel packages it
names, and Hugging Face Kernels already resolves per-architecture build variants
behind one package name --- so adding a target is packaging work, not a redesign.
What we can \emph{assert} is narrower than that reach and always will be: a cell
becomes supported when it carries a receipt, and is reported as \code{unknown}
until then.

\emph{Task-level quality.} Validation in this paper is at the interface and
fidelity levels, L1 and L2 (\S\ref{sec:eval-levels}): conformance is exact and
fidelity is held to a declared band against the host's own numerics on real data.
For a low-precision deployment the final arbiter is task-level --- task success
rate, downstream evaluation, generation quality --- and this paper makes no
task-level claim. Every number here should be read as what it is: an
interface-and-fidelity qualified speedup.

\emph{Human effort.} Bindings, adapters and providers are written by people. We
report what that costs (\S\ref{sec:eval-reuse}) rather than claiming it away.

\emph{Bands are declarations, not theorems.} The fidelity bands encode what these
model families tolerated in our measurements; they are defaults a caller overrides
with \code{floors=}. Our defence is that the machinery producing the numbers is
itself tested (\S\ref{sec:eval-trust}), not that the thresholds are derived.

\emph{Artifact coverage.} The generated reuse matrix (Table~\ref{tab:matrix})
covers the hosts whose receipts use the current family-name convention; the VLA
and world-model hosts predate it and are reported in \S\ref{sec:eval-vla} instead,
so that table under-states breadth rather than over-stating it. Two further
results are quoted qualitatively because their receipts are not in the machine
set and are reported as engineering-log figures wherever they appear, marked
$\circ$, and excluded from the abstract and the conclusion.

\section{Future Work}
\label{sec:future}

\paragraph{One curve per structure family.} The batch crossover of
\S\ref{sec:limitations} was measured on one family and does not transfer: a dense
attention stack, a hybrid recurrent stack, a routed mixture of experts and a
multimodal shell read different amounts of weight per token. The next step is a
structure-family $\times$ batch gain matrix, measured rather than modelled, which
also replaces today's single empirical decode-band row count with a calibrated one.

\paragraph{Filling the variant family along $M$.} Our expert implementations are
batch-1 forms; they do not deduplicate across experts and so scale into larger
batches worse than the host does. The gap names two implementations rather than
guessing them: a grouped per-expert aggregation for the mid-$M$ band, and a
large-$M$ tile family. We intend to ship a few forms, not a tuning table ---
shipping the table would reproduce the very mechanism that left the tail untuned.

\paragraph{Past the crossover, the object of the layer changes.} The batch curve
in \S\ref{sec:limitations} turns down, and what lies past that turn looks to us
like a different problem rather than a smaller one. What this layer removes today
is work \emph{between} kernels, and that term is amortized as batch grows; the
term that grows in its place is the management of state --- the KV cache, and the
residency of the buffers a bound region owns. We expect the useful object at
higher concurrency to shift accordingly, from composing computation to composing
state: structured cache residency, batch-aware region variants, and composition
with the paged managers a serving engine already implements rather than in place
of them. We have not done this work; the sweet-zone sweep above is its entry point
rather than its answer.

\paragraph{Let the gate produce the band.} The most useful of the three is the
smallest change. The activation gate already does paired timing and a net-win
decision at attach time; sweeping it along the batch axis makes the profitable
interval a measurement taken on the user's own hardware and written into the
receipt, instead of a constant chosen at publication time. That is the structural
difference this layer offers against shipped tuning tables: a table is a release
artifact that grows with every device $\times$ model combination, while a gate is
an adoption-time measurement that settles on whatever card it lands on.

\paragraph{More backends, more ecosystems.} \S\ref{sec:eval-serving} suggests the
adoption contract survives contact with a runtime that owns its own graph, so the
same layer should be carried to more of them --- further serving engines, a GGML
consumer whose ports already expose the boundary qualification needs, and the
robotics and edge stacks where small-batch inference actually runs. Each one added
is one more place where a published kernel becomes deployable without its adopter
re-deriving where it belongs. Closing L3 (\S\ref{sec:eval-levels}) is the other
open axis.

\section{Conclusion}

Producing and distributing a kernel no longer guarantees that an existing model
host can consume it profitably. With kernels, weights and calibration held fixed,
composition alone spans the range between a $0.53\times$ regression and a
$3.6\times$ speedup, and the deciding factor is frequently a property of the host
--- its bottleneck, its baseline form, its loop --- rather than of the kernel.
FlashRT Structures makes that composition an explicit, qualified, reversible step,
and the same step carries a policy from a desktop GPU to a robot's compute module
and into serving engines that own their own graph. We regard the hosts it refuses
as the same result as the hosts it accelerates: both are the adoption decision
being made by measurement instead of by assumption.

\section*{Acknowledgements}

We thank the Hugging Face Kernels maintainers for building the packaging and
distribution substrate on which this work was developed. Its support for kernel
packaging, build variants, architecture metadata, versioning, and model-facing
loading substantially reduced the engineering cost of delivering FlashRT kernels.
That success also exposed the complementary systems problem studied in this paper:
how distributed kernels should be discovered, composed, qualified, and activated
inside heterogeneous model pipelines.

\bibliographystyle{plain}
\bibliography{refs}

\end{document}